\documentclass[12pt]{article}
 
\pdfoutput=1

 \usepackage{amsmath, amssymb, amscd, amsthm, amsfonts}
 \usepackage{physics}
 \usepackage{graphicx}
 \usepackage{braket}
  \usepackage{bbm}
 \usepackage{subcaption}
 \usepackage{tikz}
 \usetikzlibrary{decorations.pathmorphing,shapes.geometric}
 \usepackage{comment}
 \usepackage{soul}
 \usepackage{multirow}
 \usepackage{booktabs}
 \usetikzlibrary{arrows.meta, decorations.pathreplacing,positioning, calc}
\usepackage[export]{adjustbox}
\usepackage{verbatim}
\usepackage{psfrag}
\usepackage{footmisc}
\usepackage{url}
\usepackage{mathtools}
\usepackage{color}
\usepackage[dvipsnames]{xcolor}
\usepackage{tkz-euclide}
\usetikzlibrary{arrows,patterns}
\usepackage{pgfplots}

\definecolor{darkblue}{rgb}{0.1,0.1,.7}
\definecolor{darkgreen}{rgb}{0.1,0.6,.1}
\definecolor{purple}{rgb}{0.6,0,0.6}
\definecolor{orange}{rgb}{0.9,0.6,0}
\definecolor{lightred}{rgb}{0.85,0.35,0.35}
\usepackage[colorlinks, linkcolor=darkblue, citecolor=darkblue, urlcolor=darkblue, linktocpage]{hyperref} 
\usepackage[square, comma, compress,numbers]{natbib}
\usepackage[]{latexsym}
\usepackage[utf8]{inputenc}
\usepackage{geometry}
\usepackage[all,cmtip]{xy}
\usepackage{mathrsfs}
\usepackage[framemethod=TikZ]{mdframed}
\usepackage[margin=10pt,font=small,labelfont=bf]{caption}
\usepackage{changepage}
\usepackage{setspace}
\usepackage{upgreek}

\numberwithin{equation}{section}
\pgfplotsset{compat=1.18}

\newcommand{\address}[1]{\vbox{\center\em#1}}

\newcommand*{\boxcolor}{black}
\makeatletter
\renewcommand{\boxed}[1]{\textcolor{\boxcolor}{%
\tikz[baseline={([yshift=-1ex]current bounding box.center)}] \node [rectangle, minimum width=1ex,rounded corners,draw] {\normalcolor\m@th$\;\,\displaystyle#1\;\,$};}}
 \makeatother

\begin{document}

\thispagestyle{empty}

\begin{center}
{\LARGE \bf {Probing hairy black hole-soliton transitions via Krylov Complexity }}
\end{center}

\bigskip \noindent

\bigskip

\begin{center}

Aritra Banerjee,${}^{a}$ \,\, Adrita Chakraborty,${}^{b}$ \,\,  Sanjay Pant,${}^{c}$ \,\, Balbeer Singh${}^{d}$

\address{
a) Birla Institute of Technology and Science, Pilani Campus, Pilani, Rajasthan 333031, India, and Asia Pacific Center for Theoretical Physics, Postech, Pohang 37673, Korea.\\\vspace{.3cm}
b)Faculty of Physics and Applied Computer Science, \\AGH University of Krakow, al. A. Mickiewicza 30, 30-059 Krakow, Poland\\\vspace{.3cm}
c)Department of Physics, School of Physical Sciences, DIT University\\ Mussoorie-Diversion Road, Makkawala, Dehradun, Uttarakhand -248009, India\\\vspace{.3cm}
d) Department of Physics, Indian Institute of Technology Kharagpur, Kharagpur - 721302, India\\\vspace{.3cm}
}

\vspace{0.15in}
    
{\tt aritra.banerjee@pilani.bits-pilani.ac.in, adimantapanch95@gmail.com, sanjay.pant@dituniversity.edu.in, curiosity1729@kgpian.iitkgp.ac.in
}

\bigskip

\vspace{1cm}

\end{center}

\begin{abstract}
\noindent
Krylov space operator growth can distinguish discrete thermal measures from continuous ones, leading to sensitivity towards confinement at large $N$. In this work, we test this in a family of Einstein--scalar theories admitting exact hairy black branes and hairy AdS solitons, which exchange dominance at $\beta=L_\theta$ for every value of the hair coupling. We specialise to the transverse stress-tensor component at zero momentum as our probe operator, whose bulk dual decouples exactly from the scalar hair. On the black brane, the associated Lanczos coefficients grow as $\pi n/\beta$ and the complexity grows at the rate $2\pi/\beta$, while on the soliton the tensor glueball modes produce alternating Lanczos coefficients and a complexity that remains bounded over the resolved times. We further show that the size of the resulting jump between the two saddles grows with the glueball spacing, and hence as the geometry becomes balder.
\end{abstract}

\newpage

\section{Introduction}
\label{sec:intro}

Operator growth has emerged over the last few years as an informative
probe of quantum dynamics \cite{Nandy:2024htc,Rabinovici:2025otw}. A
simple operator, evolved in time, spreads over an ever larger portion of
operator space, and the manner in which it does so carries information
about the underlying Hamiltonian. Krylov complexity \cite{Parker:2018yvk}
makes this precise. The Lanczos algorithm constructs an orthonormal basis
adapted to the evolution, the Liouvillian becomes a hopping problem on a
semi-infinite chain, and the mean position of the operator along this
chain defines its complexity
\cite{Barbon:2019wsy,Rabinovici:2020ryf,Caputa:2021sib,Avdoshkin:2022xuw};
its counterpart for states is the spread complexity
\cite{Balasubramanian:2022tpr}. The original motivation was quantum
chaos: in chaotic many-body systems the Lanczos coefficients grow
linearly, and the complexity grows exponentially, at a rate that bounds
the Lyapunov exponent \cite{Parker:2018yvk,Avdoshkin:2019trj,Dymarsky:2019elm}.
Since then, operator growth has been studied in a wide range of settings,
including integrable and chaotic spin chains
\cite{Rabinovici:2022beu,Malik:2025vec,Chattopadhyay:2024pdj,Bhattacharjee:2024yxj,Baggioli:2024wbz,Huh:2024ytz,Das:2026hbw}, the SYK model and JT gravity
\cite{Jian:2020qpp,Chapman:2024pdw,Heller:2024ldz,Ambrosini:2024sre,Fu:2025kkh}, two-dimensional conformal field theories
\cite{Caputa:2021ori,Kundu:2023hbk}, free and interacting quantum field
theories \cite{Dymarsky:2021bjq,Avdoshkin:2022xuw,Camargo:2022rnt}, confining theories\cite{Jiang:2025wpj,Fatemiabhari:2025usn,Aguilar-Gutierrez:2026jjv,Fatemiabhari:2026goj}and
holography \cite{Ambrosini:2025hvo,Aguilar-Gutierrez:2025hol}, where
emergent symmetries \cite{Magan:2020iac} and saddle-dominated scrambling
\cite{Bhattacharjee:2022vlt} have been identified as sources of
exponential growth without chaos.

These developments point to an important feature of the construction.
Everything is encoded in the Lanczos coefficients $b_n$, which are the
recurrence coefficients of the orthogonal polynomials \cite{Muck:2022xfc}
of a single object: the thermal spectral measure of the operator's
two-point function. Krylov complexity is therefore primarily a diagnostic
of the \emph{structure} of that measure. A regular continuous measure with
an exponential thermal tail gives linearly growing coefficients,
$b_n\simeq\pi n/\beta$, and exponential growth of the complexity at the
rate $2\pi/\beta$, even in free and integrable theories at finite
temperature \cite{Dymarsky:2021bjq,Avdoshkin:2022xuw,Camargo:2022rnt}. Discrete spectra can instead produce strong
modulations of the Lanczos coefficients and
oscillatory or recurrent Krylov dynamics, particularly
when a small number of spectral lines dominate the
thermal measure. Krylov complexity should
therefore be sensitive to any change in the structure of the spectrum,
whether or not chaos is involved, but only to the extent that these changes are resolved by the Lanczos data.

A natural place where such a change occurs is the confinement--deconfinement transition \cite{Svetitsky:1982gs,Witten:1998zw,Aharony:2003sx}. In holography
\cite{Maldacena:1997re,Gubser:1998bc,Witten:1998qj}, a large-$N$ gauge
theory on a spatial circle at finite temperature admits two competing gravitational saddles \cite{Hawking:1982dh,Witten:1998zw}:
an AdS soliton \cite{Horowitz:1998ha}, whose compact spatial circle shrinks
smoothly in the interior, and a black brane, whose thermal circle shrinks
at a horizon. Their free energies decide which of them dominates: the
black brane at high temperature, describing the deconfined phase, and the
soliton at low temperature, describing the confined phase, with the
exchange occurring where the two free energies cross\footnote{The `high' and `low' here are relative to some length scale relevant to the saddle exchange.}. The two saddles
differ sharply in their spectra. On the soliton, normal modes of the bulk field realise the ``glueballs'' of the dual theory
\cite{COOT,ConstableMyers,BMT}; on the brane, the horizon absorbs, and the
spectrum is continuous. At large $N$, where single-trace operators are
generalised free fields, the thermal correlator is computed on the
dominant saddle alone, so the spectral measure of a boundary operator
switches from a continuum to a discrete comb at the exchange. This is
precisely the kind of structural change to which Krylov complexity is
sensitive. It has accordingly been proposed that Krylov complexity can
serve as a diagnostic, and potentially, an order parameter for confinement at large $N$
\cite{Anegawa:2024wov}, and signatures of confinement in Krylov dynamics
have since been studied both holographically \cite{Fatemiabhari:2026goj}
and in lattice models \cite{Jiang:2025kcc}. Note that the location of the
exchange is fixed by the free energies, not at all by the Krylov data: what
Krylov complexity provides is a diagnosis of the dominant saddle, a
horizon or a smooth cap, from the data fed by a single real-time correlator, together with
a measure of how different the two sides are.

In this work we examine this proposal in a family of five-dimensional
Einstein--scalar theories, constructed by Anabal\'on, Astefanesei and
Choque (AAC) \cite{Acena:2012mr,Anabalon:2016izw}, that admit \emph{exact}
hairy black branes and hairy AdS solitons. The family is labelled by a
hair coupling $a$, and it has two features that make it a useful
laboratory\footnote{Chaos and
scrambling in the same hairy soliton were studied in
\cite{Chakraborty:2025crb}, and the relation between confining backgrounds
and chaos more generally in \cite{Basu:2013uva}.}. First, the two saddles of each theory are related by the
exchange of the thermal and spatial circles, so that their free energies
cross at exactly $\beta=L_\theta$ for every value of $a$. Second, the hair
reshapes the geometry and the spectrum continuously over many orders of
magnitude in $|a|$, from a strongly deformed interior to the bald AdS
soliton ($|a|\to \infty$) and Schwarzschild--AdS brane. One can therefore ask not only
whether the Krylov data of the dominant saddle change at the exchange, but
also how large the change is, and how it depends on the hair.  Note, however, that the
hairy pair is thermodynamically subdominant to the bald pair for every
value of $a$ we computed. What we study is therefore a restricted
hairy-saddle exchange, and our Krylov observables are saddle-resolved
quantities, characterising the hairy saddles themselves rather than the
equilibrium state of the full theory.

A meaningful answer requires some care, and much of the paper is devoted
to making the appropriate choices. Krylov complexity depends on the seed
operator, so we fix one and keep it throughout: the transverse
stress-tensor component $T_{x_2x_3}$. The stress tensor is present in
every holographic theory and couples universally to its degrees of
freedom, and this particular component probes both saddles in a
physically transparent way. On the brane its low-frequency response is
the shear viscosity \cite{Son:2002sd,PSS,KSS2003}, while on the soliton its normal modes are the tensor glueballs. Its bulk dual, the transverse-traceless graviton, decouples
exactly from the scalar by symmetry, obeys the massless wave equation on
both saddles, and requires no additional quantisation prescription. The
scalar channel of the hair, by contrast, mixes with the metric at linear
order and would require a coupled analysis (see Appendix~\ref{app:delta3}). We
work at zero transverse momentum, since integrating over momenta turns a
discrete glueball spectrum into that of a continuous spectral support, as we
illustrate with a kinematic model. This can produce deconfined-looking
growth even in a confining geometry. Finally, since the Krylov exponent
and the late-time average are defined by infinite-time limits, we base our comparison of the two
saddles on finite-time observables. Our probe is the complexity at a fixed time, $t=\beta$, and its time average up to that time. These are well defined, computed directly, and their discontinuity at the exchange is meaningful without any $t\to\infty$ limit.

Our main results can be summarised as follows. Both spectral problems (soliton and brane) are
solved numerically, each with substantial analytic control. On the soliton, the
tensor glueball spectrum and its residues are obtained by spectral
collocation, checked against an independent shooting method and against
an optical-length analysis of a Schr\"odinger problem. On the black brane,
the spectral function follows from an exact radial flux identity coming from infalling boundary conditions,
evaluated numerically, but with analytical handle from WKB. It is linear in $\omega$ at low frequency, with
slope given by the shear viscosity, and approaches the conformal tail at
high frequency. On the brane, the Lanczos coefficients approach
$\pi n/\beta$, and the complexity grows exponentially over the resolved
interval, at a rate approaching $2\pi/\beta$. On the soliton, the Lanczos
coefficients alternate, and the complexity remains bounded and
quasi-periodic over the times for which convergence is established. At the restricted hairy-saddle exchange, selecting
the lower-free-energy member of the hairy pair
produces a discontinuity in the finite-time Krylov
diagnostic. The hair leaves the location of this jump, and the brane
side of it, essentially unchanged; it controls the size of the jump
through the glueball spacing on the soliton side. The larger this
spacing in units of the temperature, the fewer glueball modes are
thermally populated and the smaller the confined complexity, so that the
jump grows from about one to more than two orders of magnitude as the
geometry becomes balder.

The paper is organised as follows. Section~\ref{sec:setup} introduces the
Einstein--scalar theory and its exact hairy black branes and solitons, and
Sec.~\ref{sec:thermodynamics} discusses their thermodynamics, the
exchange at $\beta=L_\theta$ and its relation to the bald saddles.
Section~\ref{sec:krylov} reviews the Krylov construction, continuous and discrete spectral measures, and our
conventions. Section~\ref{sec:operators} explains the choice of operator
and sets up the radial fluctuation problems. Section~\ref{sec:confined} treats the soliton: its tensor
glueball spectrum, its analytic structure and its Krylov dynamics,
including the effect of transverse momentum. Section~\ref{sec:deconfined}
treats the black brane: its spectral function, its comparison with the
heavy-operator WKB, and its operator growth. Section~\ref{sec:transition}
combines the two saddles across the exchange, defines our diagnostics and
discusses their dependence on the hair. We conclude in
Sec.~\ref{sec:discussion} with a discussion of open questions and
interesting future directions. The appendices contain various discussions and additional computations.

\section{Einstein--scalar theory and hairy geometries}
\label{sec:setup}
Let us start by explaining our set-up. 
We consider five-dimensional Einstein gravity coupled to a real scalar
field,
\begin{equation}
I_{\mathrm{bulk}}
=
\frac{1}{16\pi G_5}
\int d^5x\,\sqrt{-g}
\left[
R-\frac12(\partial\phi)^2-V(\phi)
\right],
\label{eq:action}
\end{equation}
supplemented by the appropriate boundary terms. The equations of motion
are
\begin{equation}
R_{\mu\nu}
=
\frac12\partial_\mu\phi\,\partial_\nu\phi
+\frac13V(\phi)g_{\mu\nu},
\qquad
\Box\phi=V'(\phi).
\label{eq:eom}
\end{equation}

We study the $\nu=5$ member of the Anabal\'on--Astefanesei--Choque
(AAC) family of Einstein--scalar solutions \cite{Acena:2012mr,Anabalon:2016izw}. In this case,  $\phi = l_\nu^{-1} \ln(x), 
\quad
l_\nu^{-1} = \sqrt{\frac{3(\nu^2 - 1)}{2}}$, where $\nu>1$ labels the family. The hair parameter $\alpha$ is a parameter of the potential, so each value of $\alpha$ defines a different theory; the integration constants of the solutions are the scales $\eta$ and $\lambda$ introduced below.

Furthermore, the scalar field $\phi$ and hence the term with $\alpha$ in  $V(\phi)$ vanish at the boundary given by $x=1$. 
The generic expression
for the potential is not illuminating and contains coefficients that become singular at
$\nu=5$, although suitable combinations have a finite limit.
An equivalent construction
of the potential directly from the Einstein equations yields
\begin{equation}
\begin{aligned}
V(\phi)
&=
-\frac{6}{5l^2}
\left(
3e^{2\phi/3}
+e^{-\phi}
+6e^{-\phi/6}
\right)
+\alpha
\bigg[
\frac{e^{3\phi/2}}{37500}
+\frac{3e^{2\phi/3}}{6250}
-\frac{e^{-\phi}}{3750}
-\frac{3e^{-\phi/6}}{12500}
\\
&\qquad
-\frac{\phi}{6}
\left(
\frac{3e^{2\phi/3}}{2500}
+\frac{e^{-\phi}}{2500}
+\frac{3e^{-\phi/6}}{1250}
\right)
\bigg].
\end{aligned}
\label{eq:potential}
\end{equation}The potential has an AdS critical point at $\phi=0$, where
$V(0)=-12/l^2$, $V'(0)=0$, and $V''(0)=-3/l^2$, $l$ being the AdS radius. The hair coupling does not enter $V''(0)$, but it shapes the geometry and the spectrum. A simple expansion around $\phi=0$ further shows that hair couples at order $\phi^6$, so leading-order asymptotics are independent of it. Note that the scalar $\phi$ is dimensionless, and $V$ is measured in units of $1/l^2$. Consequently every physical statement from now on must be expressed in
terms of dimensionless ratios.

\subsection{The hairy black brane}
\label{sec:brane}

The planar black-brane solution, compatible with the potential mentioned, is
\begin{equation}
ds^2
=
\Omega(x)
\left[
-f(x)\,dt^2
+\frac{\eta^2dx^2}{f(x)}
+\frac{d\vec{x}_3^{\,2}}{l^2}
\right],
\qquad
\phi(x)=6\ln x,
\label{eq:brane}
\end{equation}
with conformal factor and the blackening given by
\begin{equation}
\Omega(x)
=
\frac{25x^4}{\eta^2(x^5-1)^2},
\qquad
F(x;a)\equiv l^2f(x)
=
1+\frac{a}{90000}P(x),
\label{eq:metric-functions}
\end{equation}respectively,
where $a=\alpha l^2$ is the dimensionless hair parameter and
\begin{equation}
P(x)
=
x^{10}-6x^5+30\ln x+3+\frac{2}{x^5}.
\label{eq:P}
\end{equation}
Agaib, the hair coupling enters through the dimensionless combination $a=\alpha l^2$. Note that this setup is consistent, as the Einstein equations dictate
$G^t{}_t-G^x{}_x=-\frac12 g^{xx}\phi'^2$ which
is independent of $V$. Substituting the above ansatz gives
$\phi'^2=36/x^2$, which is solved by $\phi=6\ln x$ with
$\phi(1)=0$. This fixes the scalar profile for all $\eta$, $\alpha$,
$l$. The $tt$ component of the Einstein equation then determines
$V$ as a function of $x$, giving exactly \eqref{eq:potential}.
We work on the branch $x>1$, with the conformal boundary at $x=1$.
Near the boundary,
$P(x)=\frac{625}{2}(x-1)^4+O((x-1)^6)$ and hence $F(x)\to1$. The identity
\begin{equation}
P'(x)
=
10\frac{(x^5-1)^3}{x^6}
\label{eq:Pprime}
\end{equation}
shows that $P(x)$ is strictly increasing for $x>1$, which is our regime of inspection.
Since $P(1)=0$ and $P(x)\to\infty$ as $x\to\infty$,
the horizon equation
\begin{equation}
F(x_h;a)=0,
\qquad
P(x_h)=\frac{90000}{|a|}
\label{eq:horizon}
\end{equation}
has a unique solution $x_h$ such that $1<x_h<\infty$ for every $a<0$. 
Moreover, $F'(x_h)<0$, which implies the horizon is nonextremal. The horizon moves towards larger $x_h$ as $|a|$ decreases,
whereas $x_h\to1$ as $|a|\to\infty$. In the latter limit, the properly rescaled geometry approaches the corresponding Schwarzschild--AdS$_5$ black brane, and so does the thermodynamics. This represents the ``bald'' limit of the solution.

\subsection{The hairy AdS soliton}
\label{sec:soliton}

A double Wick rotation \cite{Horowitz:1998ha}, $t\to i\theta$ and $x_1\to i\tau$,
gives the hairy AdS soliton,
\begin{equation}
ds^2
=
\Omega(x)
\left[
-\frac{d\tau^2}{l^2}
+\frac{\lambda^2dx^2}{f(x)}
+f(x)d\theta^2
+\frac{dx_2^2+dx_3^2}{l^2}
\right],
~~\Omega(x)
=
\frac{\widetilde\Omega(x)}{\lambda^2},~
\widetilde\Omega(x)
=
\frac{25x^4}{(x^5-1)^2}.
\label{eq:soliton}
\end{equation}
Although the functional dependence is the same, note that the constant $\eta$ has been renamed $\lambda$ to emphasise that it
now sets the size of the spatial circle rather than the temperature.
The scalar profile and blackening function are unchanged.
Unlike the black brane, the soliton evidently has no horizon: the spatial
$\theta$ circle closes off at the tip given by $x=x_s$.
Regularity fixes the period of this circle. Writing
$v=x_s-x$, the blackening function behaves as
$f(x)=|f'(x_s)|v+O(v^2)$ near $x_s$. The metric in the $(v,\theta)$
plane is then
\begin{equation}
ds^2_{(2)}
\simeq
\Omega_s
\left[
\frac{\lambda^2dv^2}{|f'(x_s)|v}
+|f'(x_s)|v\,d\theta^2
\right].
\end{equation}
With a proper radial coordinate
$\rho=2\sqrt{\Omega_s\lambda^2v/|f'(x_s)|}$,
this becomes
\begin{equation}
ds^2_{(2)}
\simeq
d\rho^2
+\frac{|f'(x_s)|^2}{4\lambda^2}
\rho^2d\theta^2.
\end{equation}
Absence of a conical singularity therefore requires $\theta\sim\theta+L_\theta$, i.e.
\begin{equation}
L_\theta
=
\frac{4\pi\lambda}{|f'(x_s)|}
=
\frac{4\pi\lambda l^2}{|F'(x_s;a)|}.
\label{eq:Ltheta}
\end{equation}
Now note that the corresponding Euclidean regularity condition at the
black-brane horizon gives the Hawking temperature:
\begin{equation}
\beta_H
=
\frac{4\pi\eta l^2}{|F'(x_h;a)|}.
\label{eq:betaH}
\end{equation}
Thus the same function
$s(a)=4\pi/|F'(x_s;a)|$ determines both periods:
for the thermal circle $\beta_H=\eta l^2s(a)$ and for the spatial circle $L_\theta=\lambda l^2s(a)$ with the common root $x_s \equiv x_h$.

At fixed $a$, the parameters $\eta$ and $\lambda$ set the
boundary length scales rather than independent couplings.
Once the boundary metric and
circle periods are fixed, however, these parameters
determine physical temperatures and lengths. Dimensionless
observables are consequently functions of the dimensionless
couplings and ratios of boundary scales, more about which will be mentioned later.

\subsection{Thermodynamics of the black brane and soliton}
\label{sec:thermodynamics}


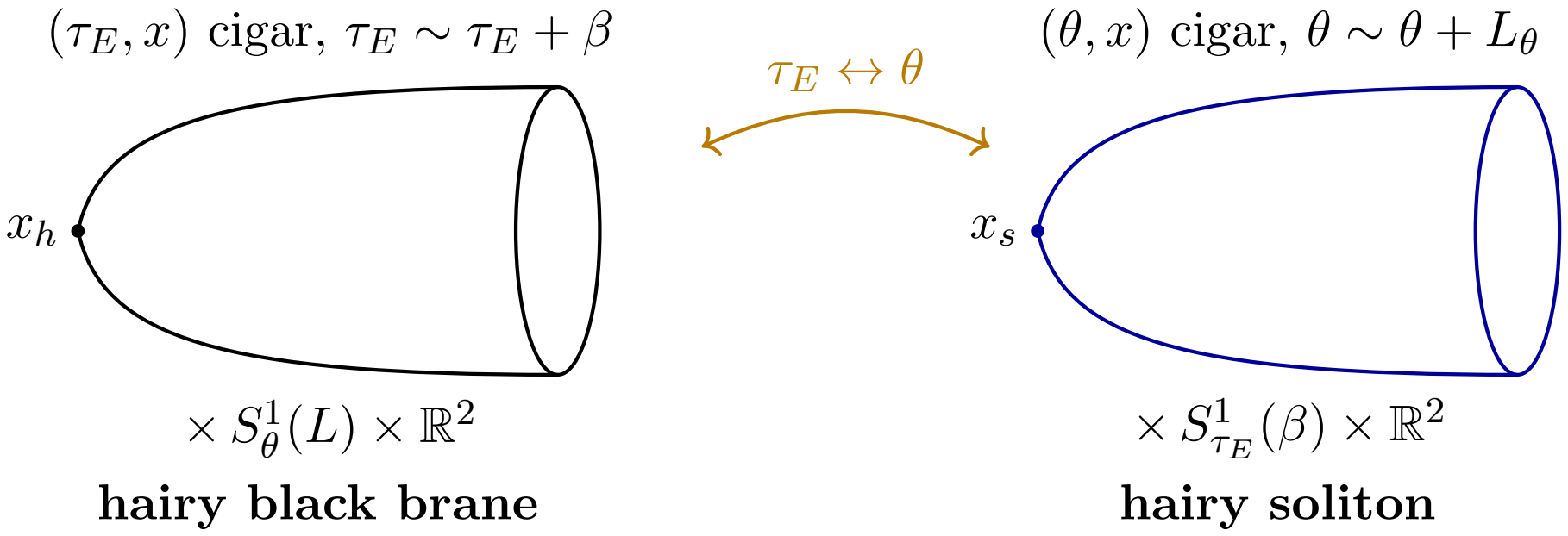
\begin{figure}[t]\centering
\begin{tikzpicture}[scale=0.92]
 \begin{scope}
  \draw[thick] (0,0) .. controls (0.2,0.9) and (1.2,1.2) .. (4,1.2);
  \draw[thick] (0,0) .. controls (0.2,-0.9) and (1.2,-1.2) .. (4,-1.2);
  \draw[thick] (4,0) ellipse (0.35 and 1.2); \fill (0,0) circle (1.6pt);
  \node[left] at (0,0) {\small $x_h$};
  \node at (2.1,1.65) {\small $(\tau_E,x)$ cigar, $\tau_E\sim\tau_E+\beta$};
  \node at (2.1,-1.65) {\small $\times\,S^1_\theta(L)\times\mathbb R^2$};
  \node[font=\bfseries\small] at (2,-2.3) {hairy black brane};
 \end{scope}
 \begin{scope}[xshift=8cm]
  \draw[thick,blue!60!black] (0,0) .. controls (0.2,0.9) and (1.2,1.2) .. (4,1.2);
  \draw[thick,blue!60!black] (0,0) .. controls (0.2,-0.9) and (1.2,-1.2) .. (4,-1.2);
  \draw[thick,blue!60!black] (4,0) ellipse (0.35 and 1.2); \fill[blue!60!black] (0,0) circle (1.6pt);
  \node[left] at (0,0) {\small $x_s$};
  \node at (2.1,1.65) {\small $(\theta,x)$ cigar, $\theta\sim\theta+L_\theta$};
  \node at (2.1,-1.65) {\small $\times\,S^1_{\tau_E}(\beta)\times\mathbb R^2$};
  \node[font=\bfseries\small] at (2,-2.3) {hairy soliton};
 \end{scope}
 \draw[<->,thick,orange!80!black] (5.2,0.7) to[bend left=25] node[above]{\small $\tau_E\leftrightarrow\theta$} (7.6,0.7);
\end{tikzpicture}
\caption{The two Euclidean saddles of a fixed theory are locally related by exchanging the thermal and spatial circles, but differ in which circle is contractible. This exchange alone fixes $\beta_c=L_\theta$.}
\label{fig:saddles}
\end{figure}

We place the boundary theory on
$S^1_\beta\times S^1_L\times\mathbb R^2$,
where $\beta=1/T$ is the thermal period and $L$ is
the circumference of a compact spatial direction.
The Euclidean black brane and AdS soliton, as described before, are locally
related by exchanging these circles (see Fig.~\ref{fig:saddles}).
When the boundary conditions and renormalisation
prescription respect this exchange, the corresponding
renormalised Euclidean actions satisfy
$I_{\mathrm{sol}}(\beta,L)
=
I_{\mathrm{BH}}(L,\beta)$.
Planar scaling then gives the free energies \cite{Anabalon:2016izw}
\begin{equation}
F_{\mathrm{BH}}
=
-c(a)V_\perp\frac{L_\theta}{\beta^4},
\qquad
F_{\mathrm{sol}}
=
-c(a)V_\perp\frac1{L_\theta^3},
\label{eq:free-energies}
\end{equation}
where $V_\perp$ is the transverse area spanned by $x_{2,3}$ and $c(a)>0$
is the common thermodynamic coefficient.
The coefficient can be expressed directly in terms
of the horizon position. Substituting $F'(x)$ in (\ref{eq:betaH}) and using $\widetilde\Omega^{3/2}
=125x^6/(x^5-1)^3$, we obtain the corresponding Hawking temperature as,
\begin{equation}
T
=
\frac{|a|}
{288\pi\eta l^2\widetilde\Omega_s^{3/2}}.
\label{eq:temperature}
\end{equation}

Using the renormalised on-shell action of the AAC
solution \cite{Anabalon:2016izw}, the free-energy coefficient in the
normalisation of \eqref{eq:action} is
\begin{equation}
c(a)
=
\frac{l^3}{16\pi G_5}
\frac{288^3\pi^4\widetilde\Omega_s^6}{|a|^3},
\label{eq:c-a}
\end{equation}
where $x_s=x_s(a)$ is determined by \eqref{eq:horizon}. The free-energy difference between the two saddles is
\begin{equation}
\Delta F
\equiv
F_{\mathrm{BH}}-F_{\mathrm{sol}}
=
c(a)V_\perp
\left(
\frac1{L_\theta^3}-\frac{L_\theta}{\beta^4}
\right).
\label{eq:DeltaF}
\end{equation}
The two branches cross at
\begin{equation}
\beta_c=L_\theta.
\label{eq:critical}
\end{equation}
For $\beta<L_\theta$, the black brane has lower free energy,
whereas the soliton is favoured for $\beta>L_\theta$.
The crossing is independent of $a$ because both saddles
share the same coefficient $c(a)$ and are related by
exchange of the boundary circles. This result describes the competition within the matched
hairy pair. Whether it constitutes the thermodynamic
transition of the full theory depends on the free energies
of all other admissible saddles.

\subsection{Comparison with the bald solutions}
\label{sec:hairy-bald}

For the planar Schwarzschild--AdS$_5$ black brane \cite{Witten:1998zw}, $c_{\mathrm{bald}}
=
\frac{l^3}{16\pi G_5}\pi^4$.
It is proportional to the coefficient governing the planar thermal free energy, which is related to the effective number of degrees of freedom of the dual theory. The hair lowers it due to the scalar backreaction.
The ratio
\begin{equation}
R(a)
=
\frac{c(a)}{c_{\mathrm{bald}}}
=
\frac{288^3\widetilde\Omega_s^6}{|a|^3}
\label{eq:R}
\end{equation}
therefore measures the free-energy coefficient of
the hairy branch relative to its bald counterpart.
The bald limit can be obtained analytically.
As $|a|\to\infty$, the horizon approaches $x=1$.
Using
$P(x_s)\simeq\frac{625}{2}(x_s-1)^4$ and $\widetilde\Omega_s\simeq(x_s-1)^{-2}$
in the horizon equation for our chosen black brane, we find $R(a)\to1$ in the limit $|a|\to\infty$. Away from this limit, $R(a)$ decreases monotonically as $|a|$ decreases, over the range of $a$ we computed. 
For every value of $a$ we computed, $R(a)<1$, so the hairy solutions have a smaller
free-energy coefficient than the corresponding bald
solutions; consequently, the bald black brane and soliton have lower free energy at fixed $\beta$
and $L_\theta$, respectively. The hairy branches are
thermodynamically subdominant, although their
mutual crossing remains fixed at $\beta=L_\theta$. We thus refer to this crossing of subdominant saddles as a \emph{restricted hairy-saddle exchange}.\footnote{Note that thermodynamic subdominance does not by itself establish local metastability, which would require an analysis of admissible fluctuations and ensembles.} The distinction matters conceptually for the interpretation of
the Krylov results, as our investigation concerns the spectral
properties of the hairy geometries and their
exchange.
When the hairy saddles are subdominant, this exchange
should not be identified with the globally preferred
confinement--deconfinement transition. The spectral calculation within each saddle is unaffected by whether that saddle dominates. The thermal correlator of the full theory, however, is evaluated at strict large $N$ on the globally dominant saddle. Our Krylov observables are therefore well-defined saddle-resolved quantities, but not automatically the equilibrium Krylov observables of the full theory. 

\section{Spectral measures and Krylov complexity}
\label{sec:krylov}
Let us quickly introduce the machinery of operator growth in this section. 
Krylov complexity characterises the spreading of
an operator under repeated action of the Liouvillian \cite{Parker:2018yvk, Avdoshkin:2022xuw, Rabinovici:2025otw}.
Its construction is determined by the thermal spectral
measure of the operator's two-point function. For a Hermitian operator $\mathcal O$, we define
$\mathcal L=[H,\cdot]$, so that
$\mathcal O(t)=e^{i\mathcal Lt}\mathcal O$.
The thermally symmetric inner product is
\begin{equation}
(A|B)
=
\operatorname{Tr}
\left(
\rho^{1/2}A^\dagger\rho^{1/2}B
\right),
\qquad
\rho=\frac{e^{-\beta H}}{Z}.
\label{eq:inner-product}
\end{equation}
We normalise the initial operator as
$|\mathcal O_0)
=|\mathcal O)/\sqrt{(\mathcal O|\mathcal O)}$.
Its autocorrelation function is
\begin{equation}
G(t)
=
(\mathcal O_0|\mathcal O_0(t))
=
\int_{\mathbb R}
e^{-i\omega t}\,d\widehat\mu(\omega),
\label{eq:autocorrelation}
\end{equation}
where $d\widehat\mu$ is a positive, normalised
spectral measure. For a Hermitian operator in the
thermally symmetric inner product, this measure
is even in frequency. The Lanczos algorithm \cite{Lanczos:1950zz,ViswanathMuller} constructs an orthonormal
basis $\{|\mathcal O_n)\}$ in which the Liouvillian
is tridiagonal:
\begin{equation}
\mathcal L|\mathcal O_n)
=
b_{n+1}|\mathcal O_{n+1})
+
b_n|\mathcal O_{n-1}),
\qquad
b_0=0.
\label{eq:lanczos}
\end{equation}
The diagonal coefficients vanish because the measure
is even. The $b_n$ are equivalently the recurrence
coefficients of the monic orthogonal polynomials \cite{ViswanathMuller,Gautschi,Muck:2022xfc}
associated with $d\widehat\mu$,
\begin{equation}
P_{n+1}(\omega)
=
\omega P_n(\omega)
-b_n^2P_{n-1}(\omega),
\qquad
b_n^2=\frac{h_n}{h_{n-1}},
\qquad
P_{-1}=0,\quad P_0=1,
\label{eq:recursion}
\end{equation}
where
$h_n=\int P_n(\omega)^2d\widehat\mu(\omega)$. Note that in this form it can be identified with the discrete Schrödinger equation on the Krylov chain, rewritten in the spectral variable $\omega$.
Expanding the time-evolved seed operator as
\begin{equation}
|\mathcal O_0(t))
=
\sum_{n=0}^{\infty}
i^n\phi_n(t)|\mathcal O_n),
\end{equation}
we obtain
\begin{equation}
\dot\phi_n
=
b_n\phi_{n-1}
-b_{n+1}\phi_{n+1},
\qquad
\phi_n(0)=\delta_{n0}.
\label{eq:hopping}
\end{equation}
The Krylov complexity is the mean position along
the resulting semi-infinite chain,
\begin{equation}
K(t)
=
\sum_{n=0}^{\infty}
n|\phi_n(t)|^2.
\label{eq:K}
\end{equation}
At early times,
\begin{equation}
K(t)
=
b_1^2t^2+O(t^4),
\qquad
b_1^2
=
\int_{\mathbb R}
\omega^2d\widehat\mu(\omega).
\label{eq:early-K}
\end{equation}
The initial quadratic growth is therefore determined
by the second moment of the spectral measure.
The subsequent evolution depends on the full sequence
of Lanczos coefficients and hence on the distribution
of spectral weight over frequency.

The event we seek to investigate here is precisely the change from a discrete measure to a continuous one. The Lanczos coefficients are the recurrence coefficients of the orthogonal polynomials of these measures, so they inherit the distinction. 

\subsection{ Continuous and discrete spectral measures}
\label{sec:continuous}

Consider a continuous spectral measure with
large-frequency behaviour
\begin{equation}
d\mu(\omega)
\sim
|\omega|^\gamma
e^{-\beta|\omega|/2}\,d\omega.
\label{eq:thermal-tail}
\end{equation}
For a conformal operator of dimension $\Delta$, the
zero-momentum ultraviolet behaviour is fixed by conformal
invariance \cite{Dymarsky:2021bjq,Avdoshkin:2022xuw}. Although the
renormalised correlator contains logarithms in four boundary
dimensions, their timelike discontinuity gives the leading
power-law spectral density
$\rho_{\mathrm{spec}}(\omega)\propto
\omega^{2\Delta-4}$, so that $\gamma=2\Delta-4$. In terms of the Bessel index, $\nu=\Delta-2$.\footnote{This governs the radial problems of Secs.~\ref{sec:operators} and~\ref{sec:deconfined}, where $\gamma=2\nu$; and for $T_{x_2x_3}$, $\gamma=4$.}
The exponential suppression in
\eqref{eq:thermal-tail} follows from the
thermally symmetric Wightman prescription \cite{Parker:2018yvk,Maldacena:2001kr}, i.e., the
measure is even in $\omega$, has support on the whole real line,
and decays exponentially with a rate fixed by the temperature. For sufficiently regular measures of this form,
the Lanczos coefficients grow asymptotically as \cite{Parker:2018yvk,Avdoshkin:2019trj}
\begin{equation}
b_n\sim\frac{\pi}{\beta}n.
\label{eq:linear-b}
\end{equation}
The associated Krylov dynamics can exhibit
exponential growth with characteristic exponent
$2\pi/\beta$\footnote{The polynomial prefactor $|\omega|^{2\Delta-4}$ changes only the
subleading terms: it shifts the intercept, but leaves the slope untouched. For regular measures of this form, the slope therefore does not depend on $\Delta$.}. 
The continuum is robust in any regular absorbing horizon with infalling boundary conditions. 
Since the Wightman measure is 
\begin{equation}
G_{12}(\omega)
=
\frac{\rho_{\mathrm{spec}}(\omega)}
{\sinh(\beta\omega/2)},
\label{eq:KMS}
\end{equation}
in the Lanczos implementation, this is discretized on a grid with proper weights. One needs to extend this grid to large $\omega$ to capture the right asymptotics. 

\label{sec:discrete}

In a horizonless soliton-like confining geometry, the
zero-momentum single-trace spectrum can consist
of isolated normal modes. In this case the spectral problem is often that of a self-adjoint Sturm–Liouville operator on a finite interval. The corresponding
spectral measure is the sum over real poles at the normal-mode frequencies 
\begin{equation}
d\mu(\omega)
=
\sum_nw_n
\left[
\delta(\omega-\omega_n)
+\delta(\omega+\omega_n)
\right]d\omega,
\label{eq:comb}
\end{equation}
with positive weights $w_n$ due to self-adjointness of the operator. For a summable pure-point measure, the
autocorrelation function is almost periodic.
If the measure has finitely many support points,
the Krylov chain terminates and its complexity
is bounded. A single pair of frequencies
$\pm\omega_1$, for example, gives
$b_1=\omega_1$, $b_2=0$, and complexity is purely sinusoidal
\begin{equation}
K(t)=\sin^2(\omega_1t),
\qquad
\overline K=\frac12.
\label{eq:single-level}
\end{equation}

An infinite discrete spectrum need not produce
a finite Krylov chain, and discreteness alone
does not guarantee bounded complexity at
arbitrarily late times. Nevertheless, when
the thermal weights are concentrated in a
small number of well-separated modes, the
dynamics can display pronounced oscillations
and long-lived plateau-like behaviour. Two spectra
with the same frequencies but different weights
can have substantially different Lanczos
coefficients and Krylov evolution.

At leading order in the large-$N$ expansion, let $G_R(\omega)$ be the retarded Green's function,
and define the spectral density by $\rho_{\mathrm{spec}}(\omega)
=
-\operatorname{Im}G_R(\omega)$.
For a Hermitian operator, this density is odd
in frequency. The thermally symmetric Wightman
spectral function entering the Krylov construction
is even and nonnegative. For a discrete normal-mode spectrum, the retarded
correlator admits the representation
\begin{equation}
G_R(\omega)
=
\sum_n
\frac{Z_n}
{(\omega+i0)^2-\omega_n^2}
+\text{contact terms},
\label{eq:GR-poles}
\end{equation}
so that $\rho_{\mathrm{spec}}(\omega)=\sum_n\frac{\pi Z_n}{2\omega_n}\big[\delta(\omega-\omega_n)-\delta(\omega+\omega_n)\big]$.
The thermally symmetric measure is therefore a discrete comb
\begin{equation}
G_{12}(\omega)
=
\sum_n
\frac{\pi Z_n}
{2\omega_n\sinh(\beta\omega_n/2)}
\left[
\delta(\omega-\omega_n)
+\delta(\omega+\omega_n)
\right].
\label{eq:discrete-measure}
\end{equation}

Both the frequencies $\omega_n$ and residues $Z_n$
enter the Lanczos construction, where this is fed in as a finite list of nodes at $\pm \omega_n$.

\subsection{The distinction: need for zero momentum } 
\label{sec:zero-momentum}
 The distinction between Krylov signals purely dominated by either the soliton or the black brane is clearest at zero spatial
momentum. In a confining geometry, an isolated
normal mode of frequency $\omega_n$ acquires
the dispersion
$\omega^2=\omega_n^2+\vec k^{\,2}$
when transverse momentum is included.
Integrating over the noncompact transverse
plane converts each mode into a continuum
above the threshold $|\omega|=\omega_n$. In kinematic models with
relativistic dispersion and mass shells retaining  zero-momentum residue, the local spectral function (for operators with no momentum projection) takes the form
\begin{equation}
G_{12}^{\mathrm{local}}(\omega)
\propto
\frac{
\sum_nZ_n\Theta(|\omega|-\omega_n)
}{
\sinh(\beta|\omega|/2)
},
\label{eq:staircase}
\end{equation}
up to normalisation factors. Its numerator stays constant between successive thresholds. The resulting
staircase is continuous even though the
zero-momentum mass spectrum is discrete.
This kinematic continuum can obscure the
distinction between the soliton and black-brane
spectral measures, and consequently in the K-complexity. We therefore work with
the zero-momentum projection of operators
\begin{equation}
\mathcal O_{\vec k=0}
=
\frac1{\sqrt{V_\perp}}
\int_{V_\perp}d^2x\,\mathcal O(x),
\label{eq:zero-mode}
\end{equation}
defined initially in a finite transverse volume.
An alternative, proposed in \cite{Anegawa:2024wov}, is to compactify the transverse directions and
suppress nonzero momentum modes thermally. This necessitates putting the transverse plane in a box small enough that the additional energy of the lowest nonzero-momentum excitations, set by $2\pi/L_\perp$, is well above the temperature, so that these excitations are thermally suppressed. We discuss this alternative, and its limitations, in Sec.~\ref{sec:confined-krylov}.

Furthermore, the  dimensionless spacing
$\beta\delta\omega$, where $\delta\omega$ is the asymptotic spacing of the normal-mode frequencies defined in \eqref{eq:WKB-spacing}, 
provides a useful measure of spectral
resolution. For $\beta\delta\omega\gg1$,
successive levels are strongly separated on
the thermal scale, while for
$\beta\delta\omega\ll1$ many levels may
contribute appreciably and hence discrete measure can resemble a continuum
over times shorter than the inverse level
spacing. One has to be careful in reading off the 
correct thermal window where the resolution actually makes sense. 


For the rest of the paper, we use $\hbar=c=k_B=1$ and set $16\pi G=1$ to fix the normalisation of the stress tensor. The AdS radius $l$ is set to $l=1$ in all numerics.
On the soliton one
defines
$\mu=\lambda l^2\omega,
~
\omega L_\theta=s(a)\,\mu$,
and on the brane
$\widehat\omega=\eta l^2\omega,~
\omega\beta=s(a)\,\widehat\omega$.
The eigenvalues $\mu$ and $\widehat\omega$ are independent of $\lambda$ and
$\eta$; all physical frequencies enter only through the function $s(a)=4\pi/|F'(x_s)|$. The combinations $\omega L_\theta$ and
$\omega\beta$ are therefore the physical dimensionless frequencies,
while $\mu$ and $\widehat\omega$ are the convenient internal variables of the
Sturm--Liouville and scattering problems.

The spectral functions are normalised by their conformal
tails: dividing $\rho(\omega)$ by $\omega^{2\Delta-4}$ removes the
ultraviolet power law and isolates the hair corrections. Finally, we work with strict $N=\infty$: single-trace operators are generalised free fields, and their thermal correlators are computed on a single saddle (see Sec.~\ref{sec:transition}).

\section{Operators and their bulk duals}
\label{sec:operators}

Krylov complexity depends on the choice of seed operator. Its use as a diagnostic of the black-brane/soliton exchange
therefore requires a channel whose thermal spectral measure
can be determined consistently in both geometries. A natural
candidate is the scalar glueball channel associated with
$\operatorname{Tr}F_{\mu\nu}F^{\mu\nu}$ and a massless dilaton  in suitable
top-down constructions.
The present Einstein--scalar model, however, does not contain
an independent massless dilaton. Fluctuations of
this scalar mix with scalar-type metric perturbations at
linear order, since $\phi_0'(x)\neq0$. Setting the metric
fluctuations to zero does not, in general, satisfy the
linearised Einstein constraints (see Appendix~\ref{app:delta3}). The physical scalar channel
must instead be formulated using gauge-invariant combinations
of scalar and metric perturbations, together with the
appropriate holographic boundary conditions. We leave this
coupled fluctuation problem for separate discussion.

We therefore choose the transverse stress-tensor component
$T_{x_2x_3}$ as the seed operator. Its bulk dual is the
off-diagonal metric perturbation $h^{x_2}{}_{x_3}$, which
belongs to the helicity-two sector under rotations in the
$(x_2,x_3)$ plane. Rotational symmetry prevents this sector
from mixing with scalar-type perturbations, and its
gauge-invariant amplitude obeys exactly the minimally
coupled massless wave equation. The dual operator has
dimension $\Delta=4$, and its normal modes on the soliton
constitute the tensor glueball spectrum. On the black brane,
the same channel determines the shear response through
$\eta_{\mathrm{shear}}
=\lim_{\omega\to0}\rho(\omega)/\omega$.
It probes the scalar
hair through its exact backreaction on the geometry,
providing a controlled comparison of the same stress-tensor
channel across temperatures, saddles, and values of the
hair coupling.\footnote{A decoupled spectator scalar, dual to a postulated $\Delta=3$ operator that is not part of the original theory, provides an alternative probe; we discuss it in Appendix~\ref{app:delta3}. We also do not use the large-$\Delta$ (heavy-operator) WKB of~\cite{Anegawa:2024wov}. Its relation to the directly computed spectral functions is discussed in Sec.~\ref{sec:FL}.}

More interestingly, the exchange we are after is one of the (sub-)dominant saddles happening at large $N$, and a useful diagnostic is an observable with specific spectral behaviour whose value differs robustly between the two saddles. Krylov complexity probes real-time operator evolution in each equilibrium saddle; it does not describe the nonequilibrium process by which the system moves between saddles. The change from a self-adjoint Sturm–Liouville problem on a finite interval with a smooth cap to a non-self-adjoint quasinormal-mode problem, defined by the retarded (infalling) boundary condition at the horizon, is driven by this exchange, and so is the complexity growth.


\subsection{Tensor perturbations and radial fluctuation equations}
\label{sec:TT-graviton}
The black-brane and soliton backgrounds are homogeneous and
isotropic in the $(x_2,x_3)$ plane. At zero spatial momentum,
we consider the off-diagonal metric perturbation
\begin{equation}
\delta g_{x_2x_3}
=
C(x)H(t,x),
\qquad
C(x)=g_{x_2x_2}=g_{x_3x_3}.
\label{eq:TT-perturbation}
\end{equation}
The field $H=h^{x_2}{}_{x_3}$ belongs to the helicity-two
sector under transverse rotations.\footnote{The real off-diagonal component is a superposition of helicities $\pm2$, rather than itself a definite-helicity eigenstate.} Since the background
scalar depends only on the radial coordinate, this sector
is gauge invariant and decouples from scalar-type and
vector-type perturbations at linear order. 

The decoupling can be established directly from the
trace-reversed Einstein equations. For the warped,
diagonal backgrounds considered here, 
 the tensor amplitude obeys the equation of a
minimally coupled massless scalar, \eqref{eq:tensor-wave}. The scalar potential
does not appear explicitly, although its effect is
retained through the backreacted background metric. More details on this can be found in Appendix~\ref{app:tt}.



A minimally coupled bulk field of mass $m$ obeys $(\Box-m^2)\Psi=0$.
Throughout this work we set $n=0$ and $\vec{k}_\perp=0$,
including along the compact circle of the soliton. This reduces a generic Fourier decomposed soliton fluctuation
\begin{equation}
\Psi(\tau,x,\theta,\vec{x}_\perp)
=
e^{-i\omega\tau}
e^{ik_\theta\theta}
e^{i\vec{k}_\perp\cdot\vec{x}_\perp}
\psi(x),
\qquad
k_\theta=\frac{2\pi n}{L_\theta},
\quad n\in\mathbb Z.
\label{eq:general-Fourier}
\end{equation}
into $\Psi=e^{-i\omega\tau}\psi(x)$ on the soliton.
This resembles the corresponding black-brane perturbation with vanishing spatial
momentum. 
For the soliton metric in \eqref{eq:soliton}, the equation of motion reduces to
\begin{equation}
-(p(x)\psi'(x))'+q(x)\psi(x)=\mu^2w(x)\psi(x),
\label{eq:soliton-SL}
\end{equation}
with
\begin{equation}
p(x)=\widetilde\Omega^{3/2}(x)F(x),
\qquad
q(x)=l^2m^2\widetilde\Omega^{5/2}(x),
\qquad
w(x)=\widetilde\Omega^{3/2}(x).
\label{eq:SL-coefficients}
\end{equation}
The coefficients depend on the hair coupling $a$ but not
on $\lambda$. The dimensionless eigenvalues $\mu_n$ are
therefore functions of $a$ and of the chosen fluctuation
channel, while the physical frequencies scale as
$\omega_n=\mu_n/(\lambda l^2)$. The soliton radial operator has singular endpoints at
the AdS boundary $x=1$ and the smooth tip $x=x_s$.
The source-free AdS condition and regularity at the tip
define a self-adjoint realisation with a discrete real
spectrum. For the black brane, the corresponding radial equation is
\begin{equation}
\frac{1}{\widetilde\Omega^{5/2}}
\left(
\widetilde\Omega^{3/2}F\psi'
\right)'
+
\left(
\frac{\widehat\omega^2}{\widetilde\Omega F}
-l^2m^2
\right)\psi
=0,
\qquad
\widehat\omega=\eta l^2\omega.
\label{eq:brane-radial}
\end{equation}
Although the radial derivative operator is identical to that of
the soliton, the distinction lies in the frequency term,
which contains an extra factor of $F^{-1}$ on the brane.

The tensor amplitude $H=h^{x_2}{}_{x_3}$ is the massless
scenario, i.e., $m=0$. Its dual operator is
$T_{x_2x_3}$, with $\Delta=4$, and the source-free
boundary condition is $\psi\sim(x-1)^4$ as $x\to1$.
With $q=0$, integration by parts on the soliton gives
\begin{equation}
\mu_n^2
\int_1^{x_s}w|\psi_n|^2\,dx
=
\int_1^{x_s}p|\psi_n'|^2\,dx
\geq0
\label{eq:tensor-positivity}
\end{equation}
for admissible modes, so the tensor sector has no
eigenvalues with $\omega_n^2<0$\footnote{Eigenfunctions with distinct eigenvalues are
orthogonal under the Sturm--Liouville inner
product,
\begin{equation}
\int_1^{x_s}w(x)\,
\psi_m^*(x)\psi_n(x)\,dx=0,
\qquad m\neq n.
\label{eq:confined-orthogonality}
\end{equation}
The frequencies $\omega_n$ determine the normal-mode poles of the
zero-momentum stress-tensor correlator in
the soliton saddle. At leading order in the
classical large-$N$ approximation, these real
poles describe nondissipative tensor-channel
bound states of the compactified dual theory.
}. For $m^2<0$, the same
immediate positivity argument is unavailable and
stability must be read off from the full eigenvalue
problem. The infrared distinction between the two geometries is
sharpest near $x=x_s\equiv x_h$. For the massless tensor on the
soliton, $F\simeq q_s(x_s-x)$ with $q_s=|F'(x_s)|$ yields
the leading tip equation
\begin{equation}
\frac{d}{dv}
\left(v\frac{d\psi}{dv}\right)
+\frac{\mu^2}{q_s}\psi=0,
\qquad
v=x_s-x.
\label{eq:soliton-tip-equation}
\end{equation}
which is the Bessel equation of order zero and its regular solution is
\begin{equation}
\psi(v)
\propto
J_0\left(2\mu\sqrt{\frac{v}{q_s}}\right)
=
1-\frac{\mu^2}{q_s}v+O(v^2),
\label{eq:soliton-tip-regular}
\end{equation}
while the independent $Y_0$ branch diverges
logarithmically and is excluded by smoothness of the
$(\rho,\theta)$ plane.

On the black brane the same surface is a horizon.
The two local solutions behave as\footnote{One similarly expands the massless radial equation near \(x_h\), where \(F\simeq q_h(x_h-x)\) with \(q_h=|F'(x_h)|\), to get \((y\psi_y)_y+\frac{\widetilde\omega^2}{q_h^2y}\psi=0\), i.e. \(y\psi_{yy}+\psi_y+\frac{\widetilde\omega^2}{q_h^2y}\psi=0\), an Euler equation. This leads to local exponents \(\psi\sim (x_h-x)^{\pm i\widetilde{\omega}/q_h}\).
With \(e^{-i\omega t}\) the retarded infalling branch is \(\psi_{\mathrm{in}}\sim (x_h-x)^{-i\widetilde{\omega}/q_h}\). For numerical purposes one initialises at \(x_h-\delta\) with this form and integrates inward to the boundary.}
\begin{equation}
\psi(x)
\sim
(x_h-x)^{\pm i\widehat\omega/q_h},
\qquad q_h=|F'(x_h)|.
\label{eq:brane-horizon-branches}
\end{equation}
For the convention $e^{-i\omega t}$, the retarded
prescription \cite{Son:2002sd} selects the infalling branch
\begin{equation}
\psi_{\mathrm{in}}(x)
\sim
(x_h-x)^{-i\widehat\omega/q_h}.
\label{eq:brane-infalling}
\end{equation}
Unlike regularity at the soliton tip, this is an
absorbing condition. The infalling condition together with the AdS boundary
data determines the black-brane retarded Green's
function. Its analytic continuation has complex
quasinormal poles \cite{Kovtun:2005ev}, while its spectral density is
continuous on the real-frequency axis. The soliton
instead has isolated real normal-mode poles.
These are the distinct measures used to construct the
corresponding Krylov dynamics, and consequently, the main qualifiers in our numerical pipelines (see Appendix~\ref{app:numerics} for details).

\subsection{Asymptotic behaviour and boundary conditions}
\label{sec:boundary}

The radial equations derived above must be supplemented by
appropriate ultraviolet and infrared boundary conditions.
Near the conformal boundary, both the black-brane and soliton
geometries approach AdS$_5$ and hence the leading asymptotic behaviour
of a minimally coupled field is determined by its bulk mass.
We introduce a Fefferman--Graham coordinate $z$ in which
the metric takes the form
\begin{equation}
ds^2
=
\frac{l^2}{z^2}
\left[
dz^2+g_{ij}(z)\,dx^i dx^j
\right].
\label{eq:FG-metric}
\end{equation}
The boundary is at $z=0$, and $g_{ij}(0)$ is the boundary metric.
For the black brane, the radial transformation satisfies
\begin{equation}
\frac{dz}{z}
=
\frac{\sqrt{\widetilde\Omega(x)}}{\sqrt{F(x;a)}}\,dx
=
\frac{5x^2}
{(x^5-1)\sqrt{F(x;a)}}\,dx.
\label{eq:FG}
\end{equation}
Writing $y=x-1$ and fixing the boundary metric to be
Minkowski gives
\begin{equation}
\frac{z}{\eta l^2}
=
y-\frac12y^3+\frac13y^4+O(y^5).
\label{eq:z-expansion}
\end{equation}
The soliton has the same expansion with
$\eta$ replaced by $\lambda$. Since
$F(x;a)=1+O(y^4)$, these coefficients are
independent of the hair coupling $a$.
The background scalar nevertheless contributes to the
subleading metric coefficients. Introducing
$\kappa=\eta l^2$ for the black brane and
$\kappa=\lambda l^2$ for the soliton, the
Fefferman--Graham metric has the expansion
\begin{equation}
g_{ij}(z)
=
\left(
1-\frac{3z^2}{\kappa^2}
+\frac{8z^3}{3\kappa^3}
\right)\eta_{ij}
+O(z^4).
\label{eq:FG-background-expansion}
\end{equation}
For a minimally coupled field of constant mass $m$,
the leading radial equation at zero spatial momentum is
\begin{equation}
\psi''(z)
-\frac3z\psi'(z)
+
\left(
\omega^2-\frac{m^2l^2}{z^2}
\right)\psi(z)
=0.
\label{eq:asymptotic-KG}
\end{equation}
Its characteristic solutions behave as
\begin{equation}
\psi(z)
\sim
A z^{4-\Delta}
+B z^\Delta,
\qquad
\Delta(\Delta-4)=m^2l^2.
\label{eq:general-asymptotics}
\end{equation}
These exponents determine the source and response
branches in standard quantisation, although
subleading terms can include logarithms and
contributions fixed locally by the sources.
For the transverse-traceless graviton, $m=0$
and $\Delta=4$. The leading equation becomes
\begin{equation}
\psi''(z)
-\frac3z\psi'(z)
+\omega^2\psi(z)=0,
\label{eq:TT-asymptotic-eq}
\end{equation}
whose pure-AdS solutions are
\begin{equation}
\psi(z)
=
z^2
\left[
c_1J_2(\omega z)
+c_2Y_2(\omega z)
\right].
\label{eq:TT-Bessel}
\end{equation}
The characteristic falloffs are therefore
$z^0$ and $z^4$, corresponding to the
boundary metric source and the normalisable
stress-tensor response, respectively.

For the hairy background, the subleading
Fefferman--Graham coefficients modify the
source branch. Solving the asymptotic tensor
equation through fourth order gives
\begin{equation}
\begin{aligned}
\psi(z)
={}&
H^{(0)}
\bigg[
1+\frac{\omega^2z^2}{4}
+
\left(
\frac{3\omega^2}{4\kappa^2}
-\frac{\omega^4}{16}
\right)
z^4\log\left(\frac{z}{l}\right)
+\cdots
\bigg]
+
H^{(4)}z^4+\cdots.
\end{aligned}
\label{eq:TT-asymptotics}
\end{equation}
The logarithmic coefficient is fixed by the
near-boundary equations and is not independent
boundary data.
The coefficient $H^{(0)}$ specifies the source
for the boundary stress tensor. The coefficient
$H^{(4)}$ contains the nonlocal response, while
the renormalised expectation value also includes
local contributions determined by the sources
and holographic counterterms. For the soliton normal-mode problem, the boundary
metric is held fixed and no external tensor
source is applied. We therefore impose
\begin{equation}
H^{(0)}=0.
\label{eq:TT-Dirichlet}
\end{equation}
The source-dependent terms, including the logarithm,
then vanish, leaving
\begin{equation}
\psi(z)
\sim
H^{(4)}z^4,
\qquad z\to0.
\label{eq:TT-normalisable}
\end{equation}
Together with regularity at the smooth soliton
tip, this defines the self-adjoint tensor
normal-mode problem and determines a discrete
set of real frequencies.

For the black brane, the ultraviolet expansion
is unchanged, but the infrared condition is
replaced by an infalling wave at the horizon.
The resulting solution is used to compute the
retarded stress-tensor correlator. Schematically,
\begin{equation}
G_R(\omega)
=
\mathcal N
\frac{H^{(4)}(\omega)}
{H^{(0)}(\omega)}
+
G_{\mathrm{local}}(\omega),
\label{eq:TT-retarded}
\end{equation}
where $\mathcal N$ is fixed by the gravitational
normalisation and $G_{\mathrm{local}}$ collects
the local terms arising in holographic
renormalisation.
At real frequency, these local terms do not
contribute to the dissipative spectral density
$\rho(\omega)=-\operatorname{Im}G_R(\omega)$.
The quasinormal frequencies are obtained by
requiring the infalling solution to satisfy
$H^{(0)}=0$ at complex $\omega$.


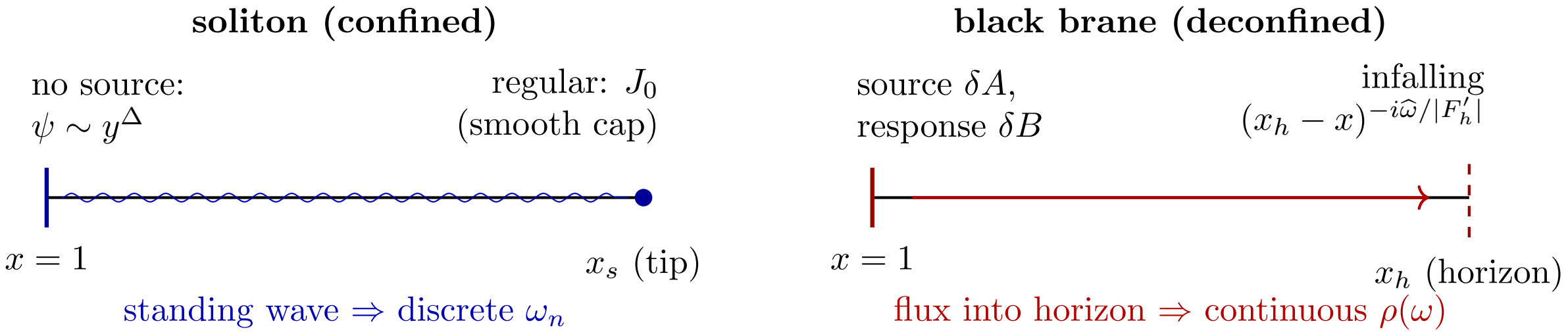
\begin{figure}[t]\centering
\begin{tikzpicture}[font=\footnotesize]
\begin{scope}
\draw[thick] (0,0)--(6,0); \node at (3,1.75) {\bfseries soliton (confined)};
\draw[very thick,blue!60!black] (0,-0.3)--(0,0.3); \node[below] at (0,-0.35) {$x=1$};
\fill[blue!60!black] (6,0) circle (2.5pt); \node[below] at (6,-0.35) {$x_s$ (tip)};
\node[align=left,anchor=south west] at (-0.3,0.4) {no source:\\ $\psi\sim y^\Delta$};
\node[align=right,anchor=south east] at (6.3,0.4) {regular: $J_0$\\ (smooth cap)};
\draw[decorate,decoration={snake,amplitude=1.2pt,segment length=9pt},blue!70!black] (0.15,0)--(5.85,0);
\node[blue!70!black] at (3,-1.15) {standing wave $\Rightarrow$ discrete $\omega_n$};
\end{scope}
\begin{scope}[xshift=8.3cm]
\draw[thick] (0,0)--(6,0); \node at (3,1.75) {\bfseries black brane (deconfined)};
\draw[very thick,red!60!black] (0,-0.3)--(0,0.3); \node[below] at (0,-0.35) {$x=1$};
\draw[red!60!black,thick,dashed] (6,-0.4)--(6,0.4); \node[below] at (6,-0.45) {$x_h$ (horizon)};
\node[align=left,anchor=south west] at (-0.3,0.4) {source $\delta A$,\\ response $\delta B$};
\node[align=right,anchor=south east] at (6.3,0.45) {infalling\\ $(x_h-x)^{-i\widehat\omega/|F'_h|}$};
\draw[->,thick,red!70!black] (0.4,0)--(5.6,0); \node[red!70!black] at (3,-1.15) {flux into horizon $\Rightarrow$ continuous $\rho(\omega)$};
\end{scope}
\end{tikzpicture}
\caption{Heuristic description of the radial problems on the two saddles. On the soliton, regularity at the tip together with normalisability at the boundary quantises the frequency. On the brane, the wave falls through the horizon and every frequency is allowed. The flux it carries is the spectral function.}
\label{fig:radial}
\end{figure}

\section{The confined phase: tensor modes of the hairy soliton}
\label{sec:confined}
The hairy AdS soliton has a smooth infrared endpoint at
$x=x_s$, where the compact spatial circle contracts to zero
size. 
Regularity at the tip and the absence of a source at the AdS
boundary determine a normal-mode eigenvalue problem with a
discrete spectrum (Fig.~\ref{fig:radial}).
The equation of motion (\ref{eq:soliton-SL}) for solitonic normal modes acquire a Sturm-Liouville form
\begin{equation}
-\bigl(p(x)\psi'(x)\bigr)'
=\mu^2w(x)\psi(x),
\qquad
\mu=\lambda l^2\omega\,,
\label{eq:confined-radial}
\end{equation}for massless case.
On the physical interval $1<x<x_s$, both $p(x)$ and $w(x)$
are positive, while $F(x_s)=0$.
For the normal-mode problem, the boundary metric is
held fixed and the nonnormalisable coefficient is set
to zero. 
Imposing $H^{(0)}=0$ selects
\begin{equation}
\psi = H^{(4)}(x-1)^4\big[1+O\big((x-1)^2\big)\big],
\end{equation}
where the normalisation of $H^{(4)}$ relative to the FG coefficient is irrelevant for the eigenvalues.

At the soliton tip, we use the local analysis of
Sec.~\ref{sec:TT-graviton}. With $v=x_s-x$ and
$q_s=|F'(x_s)|$, the Bessel
equation \eqref{eq:soliton-tip-equation} of order zero admits a regular Frobenius solution, analytic in $x_s-x$, which implies 
\begin{equation}
\psi'(x_s)=\frac{\mu^2}{q_s}\psi(x_s).
\label{eq:confined-tip-regularity}
\end{equation}
This condition selects the solution analytic in
$\rho^2$ and replaces an artificial Dirichlet
condition at the tip. Thus, in numerical shooting, $\psi(x)=\psi_s
\left[
1-\frac{\mu^2}{q_s}(x_s-x)
+O\bigl((x_s-x)^2\bigr)
\right]$ supplies
initial data at $x=x_s-\epsilon$, with convergence
checked as $\epsilon$ is reduced. Further details
are given in Appendix~\ref{app:collocation}, and a comparison with a
Dirichlet-type condition at the tip in Appendix~\ref{app:ain}.

\subsection{Analytic structure of the tensor spectrum}
\label{sec:analytic-spectrum}

The tensor Sturm--Liouville problem admits a Schr\"odinger
representation that provides analytic control over the
high-frequency normal-mode spectrum. Introducing the
dimensionless optical coordinate
\begin{equation}
r_*(x)=\int_1^x\frac{du}{\sqrt{F(u)}},
\qquad
0\leq r_*\leq R,
\qquad
R=\int_1^{x_s}\frac{dx}{\sqrt{F(x)}},
\label{eq:optical-coordinate}
\end{equation}
and the rescaled wavefunction
\begin{equation}
\chi(r_*)=S(x)\psi(x),
\qquad
S(x)=[p(x)w(x)]^{1/4}
=\widetilde\Omega^{3/4}F^{1/4},
\label{eq:Liouville-transform}
\end{equation}
the radial equation becomes
\begin{equation}
-\frac{d^2\chi}{dr_*^2}
+V_{\mathrm{eff}}(r_*)\chi
=\mu^2\chi,
\qquad
V_{\mathrm{eff}}(r_*)
=\frac{1}{S}\frac{d^2S}{dr_*^2}.
\label{eq:Schrodinger-tensor}
\end{equation}
The optical interval is finite because
$F(x)\sim |F'(x_s)|(x_s-x)$ near the smooth
soliton tip. The effective potential has inverse-square
singularities at both endpoints, whose coefficients
determine the asymptotic phase shifts of the normal modes.
Near the AdS boundary, setting $y=x-1$, the exact conformal factor and blackening function satisfy
\begin{equation}
\widetilde\Omega
=\frac{1}{y^2}
\left(1-2y^2+2y^3+O(y^4)\right),
\qquad
F=1+\frac{a}{288}y^4+O(y^6).
\label{eq:optical-UV-expansion}
\end{equation}
Since $r_*=y+O(y^5)$, the effective potential becomes
\begin{equation}
V_{\mathrm{eff}}(r_*)
=
\frac{15}{4r_*^2}
+6-\frac92r_*+O(r_*^2),
\qquad r_*\to0.
\label{eq:V-boundary}
\end{equation}
The leading coefficient has the standard form
$\nu^2-\frac14$, with $\nu=\Delta-2=2$ for the
dimension-four stress-tensor operator. The absence
of a $1/r_*$ term follows from the cancellation of
the linear corrections in the asymptotic conformal
factor.\footnote{Writing $\widetilde\Omega y^2=1+\gamma y+\dots$, the coefficient of $1/r_*$ would be $-\frac94\gamma$, and $\gamma=0$ for every member of the AAC family.} 

At the soliton tip, let $y=x_s-x$ and
$q_s=|F'(x_s)|$. Using $F=q_sy+O(y^2)$,
the optical coordinate satisfies
\begin{equation}
R-r_*
=
2\sqrt{\frac{y}{q_s}}+O(y^{3/2}).
\label{eq:optical-tip}
\end{equation}
Since $\widetilde\Omega\to\widetilde\Omega_s$,
we have $S\propto(R-r_*)^{1/2}$, giving
\begin{equation}
V_{\mathrm{eff}}(r_*)
=
-\frac{1}{4(R-r_*)^2}+O(1),
\qquad r_*\to R.
\label{eq:V-tip}
\end{equation}
This critical inverse-square potential corresponds
to the zero-angular-momentum sector near the origin
of a smooth two-dimensional polar geometry. 
The endpoint asymptotics determine the leading
large-frequency quantisation condition. For the transverse-traceless tensor channel with
$\nu=2$, matching
the oscillatory Bessel solutions at the two ends
of the optical interval gives
\begin{equation}
\mu_nR
=
\pi\left(n+\frac32\right)
+O(n^{-1}).
\end{equation}
where the phase offset incorporates the regular
zero-angular-momentum condition at the soliton tip.
The endpoint indices fix the leading phase offset,
while the optical length determines the asymptotic
level spacing,
\begin{equation}
\lim_{n\to\infty}
(\mu_{n+1}-\mu_n)=\frac{\pi}{R}.
\label{eq:WKB-mu-spacing}
\end{equation}
The detailed form of $V_{\mathrm{eff}}$ controls
the subleading corrections and the low-lying
eigenvalues. Fluctuation channels sharing the
same optical geometry consequently have the
same leading high-frequency spacing, although
their endpoint indices and finite-level spectra
need not coincide.

Using $\omega_n=\mu_n/(\lambda l^2)$ and the
regularity condition
$L_\theta=4\pi\lambda l^2/q_s$, the asymptotic
spacing in units of the boundary circle
circumference is
\begin{equation}
\delta\omega\,L_\theta
\equiv
\lim_{n\to\infty}
(\omega_{n+1}-\omega_n)L_\theta
=
\frac{4\pi^2}
{q_s\displaystyle\int_1^{x_s}dx/\sqrt{F(x)}}.
\label{eq:WKB-spacing}
\end{equation}
This dimensionless quantity depends on the scalar
hair through the background function $F(x)$.
It provides a geometric prediction for the
high-frequency density of tensor normal modes,
independent of their individual spectral residues.

The asymptotic level spacing of the
planar AdS soliton in the bald limit $|a|\to\infty$ is $\delta\omega\,L_\theta \simeq 7.53$.
It provides a
parameter-independent benchmark for the
numerical tensor spectrum and its convergence
to the established bald-soliton results
\cite{COOT,ConstableMyers,BMT}. The ultraviolet behaviour of the dual
stress-tensor correlator also constrains the
normal-mode residues. 
 The soliton spectral density consists of isolated normal-mode poles, 
\begin{equation}
\rho(\omega)
=
\sum_n\frac{\pi Z_n}{2\omega_n}
\delta(\omega-\omega_n),
\qquad \omega>0,
\label{eq:confined-rho}
\end{equation}At leading order in the classical
large-$N$ limit, the coarse-grained spectral density over a frequency window containing many neighbouring levels gives 
$\overline{\rho}(\omega)
\simeq
\frac{\pi Z(\omega)}
{2\omega\,\delta\omega}$,
where $Z(\omega)$ is the coarse-grained form of the positive residues $Z_n$.
Matching $\overline{\rho}(\omega)$ to the conformal UV
spectral density asymptote $\rho_{\mathrm{UV}}(\omega)
\sim\omega^4,$ determines the leading
high-frequency residue growth,
\begin{equation}
Z_n
\sim
\,\delta\omega\,\omega_n^{2\Delta-3},
\qquad n\to\infty.
\label{eq:Z-asymptotic}
\end{equation} for an operator with boundary dimensions $\Delta=4$. 
This
asymptotic relation does not determine the
residues of individual low-lying modes,
which remain sensitive to the full radial
geometry.

For the thermally symmetric Wightman measure,
each normal mode contributes a pair of
frequencies $\pm\omega_n$ with equal positive
weight. Up to an overall normalisation, the
weight assigned to either member of the pair is
\begin{equation}
w_n=
\frac{Z_n}
{\omega_n\sinh(\beta\omega_n/2)}.
\label{eq:thermal-mode-weight}
\end{equation}
Combining this expression with
\eqref{eq:Z-asymptotic} gives the
high-frequency envelope
\begin{equation}
w_n\propto
\omega_n^4e^{-\beta\omega_n/2},
\qquad
\beta\omega_n\gg1.
\label{eq:thermal-envelope}
\end{equation}

The thermal distribution is controlled jointly
by the dimensionless spacing
$\beta\delta\omega$ and the relative residues.
At the hairy black-brane/soliton saddle
crossing, $\beta=L_\theta$, so the asymptotic
spacing is given directly by \eqref{eq:WKB-spacing}. 
The optical formulation therefore supplies
analytic constraints on the high-frequency
normal-mode distribution and the ultraviolet
growth of its residues. The low-lying
frequencies and spectral weights, which can
dominate the thermal measure, must be obtained
from the full radial fluctuation problem.

\begin{figure}[htb]
\centering

\begin{subfigure}[t]{0.48\textwidth}
    \centering
    \includegraphics[width=\linewidth]{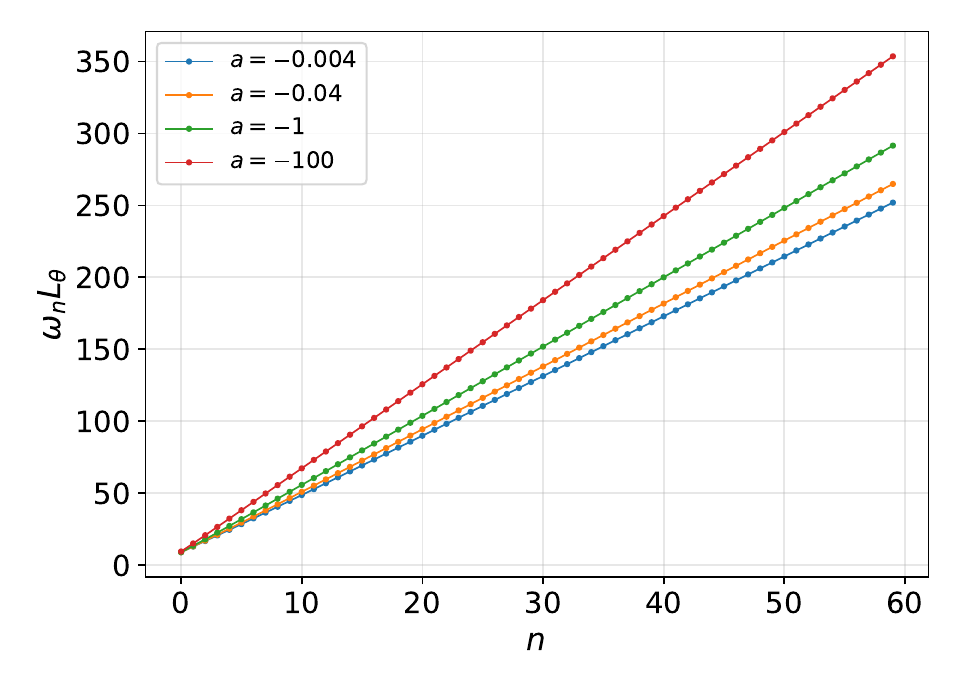}
    \caption{Soliton normal-mode levels $\omega_n L_\theta$ against $n$ for several theories $a$.}
    \label{fig:levels}
\end{subfigure}
\hfill
\begin{subfigure}[t]{0.48\textwidth}
    \centering
    \includegraphics[width=\linewidth]{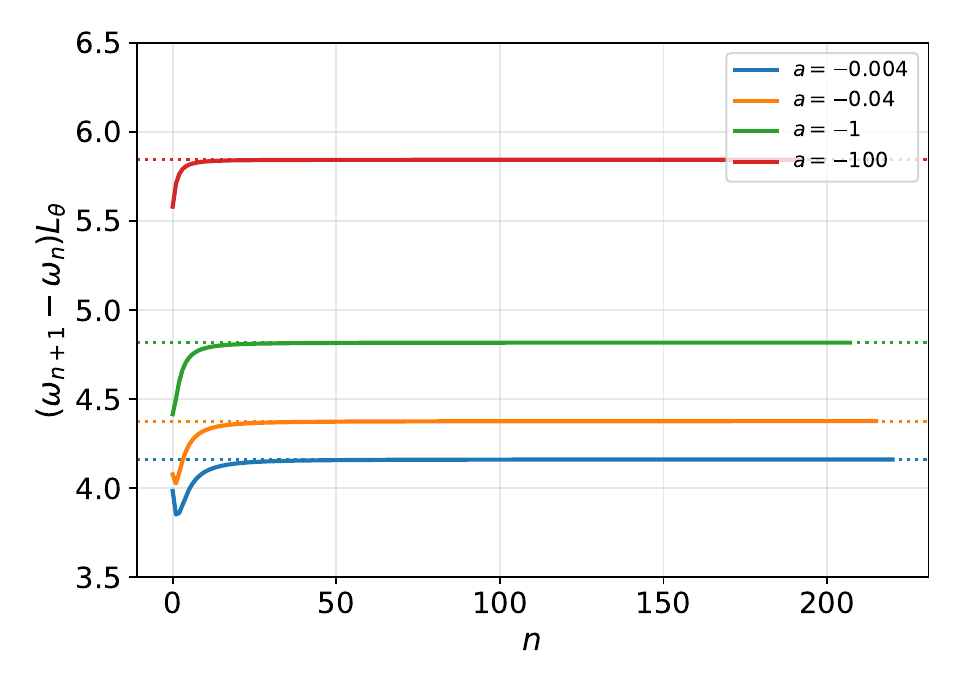}
    \caption{Level spacing $(\omega_{n+1}-\omega_n)L_\theta$. Dotted lines: WKB prediction.}
    \label{fig:spacing}
\end{subfigure}

\vspace{0.6cm}

\begin{subfigure}[t]{0.48\textwidth}
    \centering
    \includegraphics[width=\linewidth]{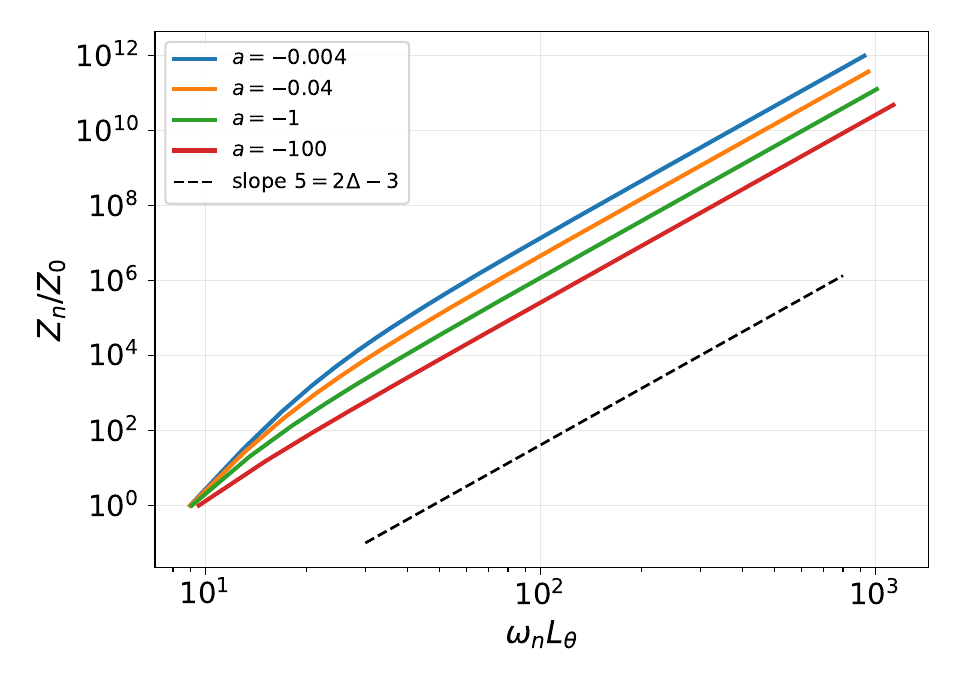}
    \caption{Raw residues $Z_n$ on a log-log axis. The asymptotic slope is $2\Delta-3$.}
    \label{fig:rawresidues}
\end{subfigure}
\hfill
\begin{subfigure}[t]{0.48\textwidth}
    \centering
    \includegraphics[width=\linewidth]{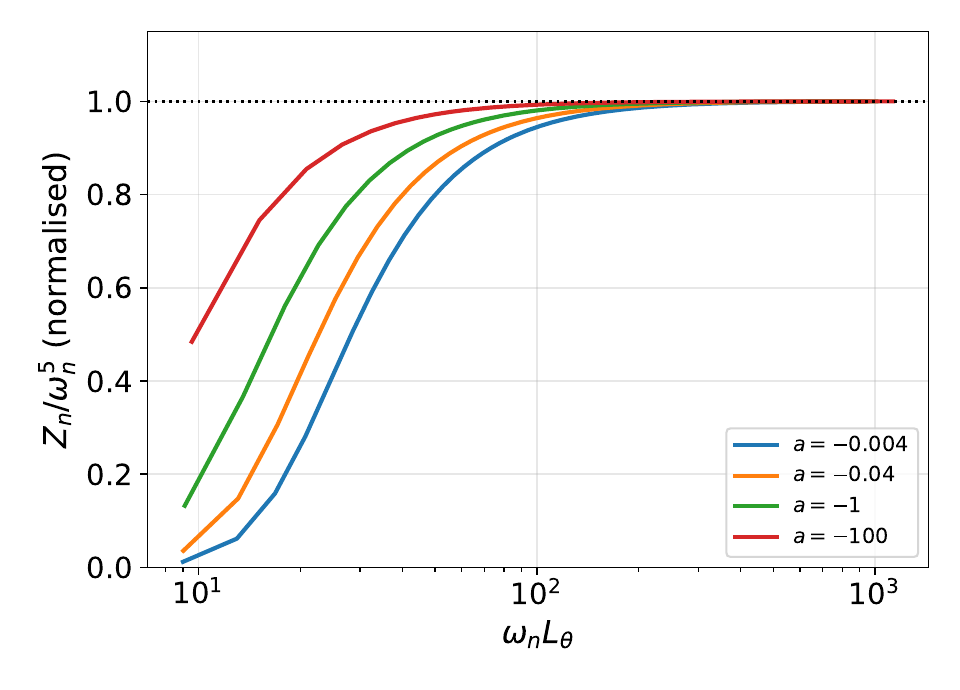}
    \caption{Residues normalised by $\omega_n^{2\Delta-3}$ and by their last value, showing the approach to a constant.}
    \label{fig:residues}
\end{subfigure}

\caption{Soliton spectrum for different values of $a$. Top row: level distribution and spacing. Bottom row: raw and normalised residues.}
\label{fig:soliton-panel}
\end{figure}

\subsection{Numerical tensor spectrum and spectral residues}
\label{sec:numerical-spectrum}

We determine the tensor normal-mode frequencies and
spectral residues by solving the soliton
Sturm--Liouville problem using Chebyshev spectral
collocation \cite{Boyd,BerrutTrefethen} (see Appendix~\ref{app:numerics} for details).
To factor out the normalisable boundary behaviour,
we write
\begin{equation}
\psi(x)=(x-1)^4\chi(x).
\label{eq:tensor-regularised-field}
\end{equation}
The physical branch is finite at $x=1$, whereas
the nonnormalisable solution diverges as
$(x-1)^{-4}$ in $\chi$. Substitution into
the radial equation gives the regular limiting
boundary condition
\begin{equation}
\chi'(1)=0,
\label{eq:tensor-numerical-boundary}
\end{equation}
which follows because neither $\widetilde\Omega\,(x-1)^2$ nor $F$ has a term linear in $x-1$.
At the soliton tip, the regular Frobenius condition
\eqref{eq:confined-tip-regularity} becomes
\begin{equation}
\chi'(x_s)=
\left[
\frac{\mu^2}{|F'(x_s)|}
-\frac{4}{x_s-1}
\right]\chi(x_s).
\label{eq:tensor-numerical-tip}
\end{equation}
These conditions select the admissible solution
at both singular endpoints.

We discretise the transformed equation by Chebyshev collocation on
first-kind nodes, and solve the
resulting generalised eigenvalue problem for $\mu^2$. We use interior Chebyshev nodes to avoid
direct evaluation of the singular endpoint
coefficients. The physical endpoint
realisation is selected by requiring
convergence to solutions satisfying the
regular Frobenius conditions.  The
positive eigenvalues are ordered as $0<\mu_0<\mu_1<\cdots$, and only
the levels that are stable under refinement of the grid are retained.
As an independent check, we also solve the problem by two-sided shooting, which imposes \eqref{eq:tensor-numerical-boundary} and \eqref{eq:tensor-numerical-tip} explicitly. The two methods agree to $1.5\times10^{-11}$ for the lowest levels
(see Appendix~\ref{app:numerics} and Fig.~\ref{fig:colloc-vs-shooting}).

Figure~\ref{fig:soliton-panel} compares the numerical
frequencies with the optical-length prediction
of Sec.~\ref{sec:analytic-spectrum}. To quantify
the asymptotic phase offset, we define
\begin{equation}
\gamma_n
=
\frac{\omega_n}{\delta\omega}-n,
\label{eq:gamma-n}
\end{equation}
where $\delta\omega$ is given by
\eqref{eq:WKB-spacing}.
For the dimension-four tensor channel, the
endpoint analysis predicts
$\gamma_n\to3/2$ as $n\to\infty$.
The numerical spectrum approaches this limit 
while the lowest modes exhibit larger deviations
because they probe the full effective potential
rather than only its endpoint asymptotics.

The spectral residues require the normalisation
of the radial eigenfunctions in addition to their
eigenvalues. Writing the source-free boundary
expansion as \eqref{eq:TT-normalisable},
we introduce the Sturm--Liouville norm
\begin{equation}
\mathcal I_n
=
\int_1^{x_s}
w(x)|\psi_n(x)|^2\,dx.
\label{eq:numerical-mode-norm}
\end{equation}
The pole strength is proportional to the
normalisation-independent combination
$|A_n|^2/\mathcal I_n$, with the overall
factor fixed by the quadratic gravitational
action and the conversion to physical
frequency. In the collocation variables, the response is $\chi_n(1)$. We use the residue convention
of \eqref{eq:confined-rho} throughout.
The lower panels of Fig.~\ref{fig:soliton-panel}
display the resulting residues. Their
high-frequency behaviour is compared with
the ultraviolet prediction
derived in (\ref{eq:Z-asymptotic}). The normalised residues approach a constant for $\omega_nL_\theta\gtrsim100$, from below.
The low-lying residues are not fixed by this
asymptotic relation and retain significant
dependence on the hairy geometry. They are
particularly important for the thermally
weighted spectral measure entering the
confined-phase Krylov construction.

In the bald-soliton limit, the first four
dimensionless squared eigenvalues, in the conventional normalisation, are
approximately
$M_j^2\simeq
11.59,\;34.53,\;68.98,\;114.9,
~ j=1,\ldots,4,$ which are
consistent with the established
AdS-soliton spectrum
\cite{COOT,ConstableMyers,BMT}.
For the standard AdS$_5$ soliton,
$L_\theta=\pi z_0$, where $z_0$ is the
radial position of the tip. Thus
$M_j^2=(\omega_{j-1}z_0)^2$ and
$\omega_0L_\theta
\longrightarrow
\pi\sqrt{M_1^2}
\simeq10.69$.
For large $|a|$, where the geometry is nearly bald, such as $a=-10^{10}$, we find $\omega_0L_\theta=10.693$ and the squared-frequency ratios $1:2.979:5.952:9.916$, in agreement with the bald-soliton values. The bald levels $10.69,\,18.46,\,26.09,\,33.67$ also show the spacing decreasing towards the benchmark given before.


\begin{figure}[htbp]
  \centering
  \includegraphics[width=0.99\textwidth]{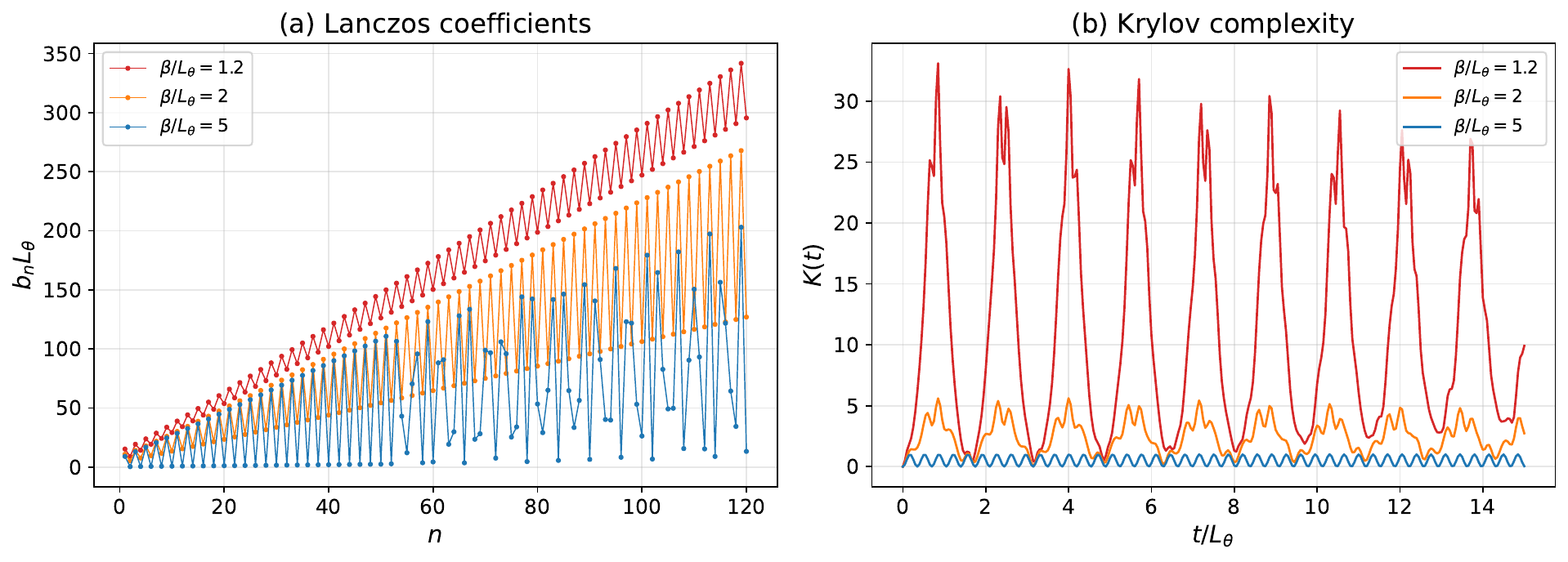}
  \caption{(a) Lanczos coefficients and (b) Krylov complexity $K(t)$ of the zero-momentum stress-tensor component
  $T_{x_2x_3}$ in the hairy AdS$_5$ soliton at $a = -0.004$, for three
  values of the inverse temperature, $\beta/L_\theta = 1.2,\,2,\,5$. Lanczos depth 400 with 222 normal modes; $K(t)$ at depths 300 and 400 agrees to $10^{-13}$ for $t\le60\,L_\theta$. The Lanczos coefficients $b_n$ carry the dimension of frequency.
Since
$c=1$, $b_n$ has dimension of inverse length, and multiplication by the
thermal circumference $\beta$ or by the spatial circumference
$L_\theta$ gives a dimensionless number. $t/L_{\theta}$ is the dimensionless time scale in the arguments of $K(t)$.}
  \label{fig:soliton_krylov}
\end{figure}

\subsection{Krylov dynamics of the tensor glueball spectrum}
\label{sec:confined-krylov}

We construct the Krylov dynamics from the tensor
frequencies and residues obtained above, using
the discrete thermal measure
\eqref{eq:discrete-measure}, normalised so that
its total weight is unity $2\sum_nw_n=1$. The recurrence coefficients are computed using the
Stieltjes procedure for discrete orthogonal polynomials
\cite{Gautschi}. Because the thermal weights span a
large dynamic range, we employ arbitrary-precision
arithmetic, typically 40--60 decimal digits
\cite{mpmath}. The Krylov amplitudes are evolved
using the resulting tridiagonal Jacobi matrix.
For a finite spectral measure, the evolution can
be evaluated by direct diagonalisation.

We validate the recursion and time evolution against
the exactly solvable measure of
Sec.~\ref{sec:continuous}, whose Lanczos coefficients and complexity are known in closed form. Convergence of the soliton
results is assessed independently by varying the
number of included normal modes, arithmetic precision,
and Krylov-chain dimension. In particular, the
finite-time evolution is checked for stability under
increasing spectral truncation. The structure of the confined Lanczos coefficients
can be illustrated by a measure containing two
positive frequencies $\omega_1<\omega_2$ and their
negative-frequency partners. Let the relative weights
satisfy $w_2/w_1=\varepsilon$. The corresponding
four-dimensional Krylov space has the exact
coefficients
\begin{equation}
\begin{aligned}
b_1^2
&=
\frac{\omega_1^2+\varepsilon\omega_2^2}
{1+\varepsilon},
~b_2^2
=
\frac{\varepsilon(\omega_2^2-\omega_1^2)^2}
{(1+\varepsilon)
(\omega_1^2+\varepsilon\omega_2^2)},
~b_3^2
=
\frac{(1+\varepsilon)\omega_1^2\omega_2^2}
{\omega_1^2+\varepsilon\omega_2^2},
 ~b_4=0.
\end{aligned}
\label{eq:two-level-exact}
\end{equation}
These follow from the moments of the measure. One can see $b_1^2b_3^2=\omega_1^2\omega_2^2$, as required by the characteristic polynomial of the $4\times4$ Jacobi matrix.
For $\varepsilon\ll1$, these reduce to
\begin{equation}
b_1=\omega_1+O(\varepsilon),
\qquad
b_2=
\sqrt{\varepsilon}\,
\frac{\omega_2^2-\omega_1^2}{\omega_1}
+O(\varepsilon^{3/2}),
\qquad
b_3=\omega_2+O(\varepsilon).
\label{eq:two-level}
\end{equation}
The suppressed coefficient $b_2$ acts as a weak
link in the Krylov chain. At fixed time,
the dynamics approaches that of a single
frequency pair,
\begin{equation}
K(t)\longrightarrow\sin^2(\omega_1t),
\qquad \varepsilon\to0.
\label{eq:single-mode-K}
\end{equation}
This limit is nonuniform at arbitrarily late
times: for every $\varepsilon>0$ the chain
contains four sites, whereas at $\varepsilon=0$
it terminates after two. Consequently, the
infinite-time average need not be continuous
in $\varepsilon$.

The example demonstrates how strongly unequal
spectral weights can generate alternating large
and small Lanczos coefficients. Similar structures
may occur when a few well-separated tensor
normal modes dominate the thermal measure,
although no universal odd--even pattern follows
for a general multimode spectrum.

At low temperature, higher-frequency modes are
exponentially suppressed relative to the lightest
tensor excitation. The Krylov dynamics then
approaches the nearly periodic behaviour of
a single frequency pair. Increasing the
temperature reduces this suppression and allows
additional modes to contribute, producing more
complicated interference patterns. The individual
Lanczos coefficients and the amplitude of
$K(t)$ need not vary monotonically with temperature.
Figure~\ref{fig:soliton_krylov} shows the resulting
finite-time evolution. At $\beta/L_\theta=5$,
the complexity is dominated by an approximately
single-frequency oscillation, with a late-time average close to the single-mode value $\frac12$. At
$\beta/L_\theta=1.2$, additional tensor modes
modify
the amplitude and temporal structure of the
oscillations. These features depend jointly on
the frequency spacing and the relative residues.

For a numerical measure containing $N$ distinct
positive-frequency modes, the Krylov chain has
$2N$ sites and terminates at $b_{2N}=0$. Its
complexity therefore satisfies
\begin{equation}
0\leq K(t)\leq2N-1.
\label{eq:finite-K-bound}
\end{equation}
The full soliton spectrum contains infinitely
many modes, so this finite-dimensional bound
does not extend automatically to the complete
theory. Although the discrete spectral measure
gives an almost-periodic autocorrelation function
under the usual summability conditions, it does
not by itself imply uniformly bounded Krylov
complexity. We therefore interpret the numerical
oscillations over the time interval for which
convergence with respect to the spectral cutoff
has been established.

\begin{figure}[t]
\centering
\includegraphics[width=0.98\linewidth]{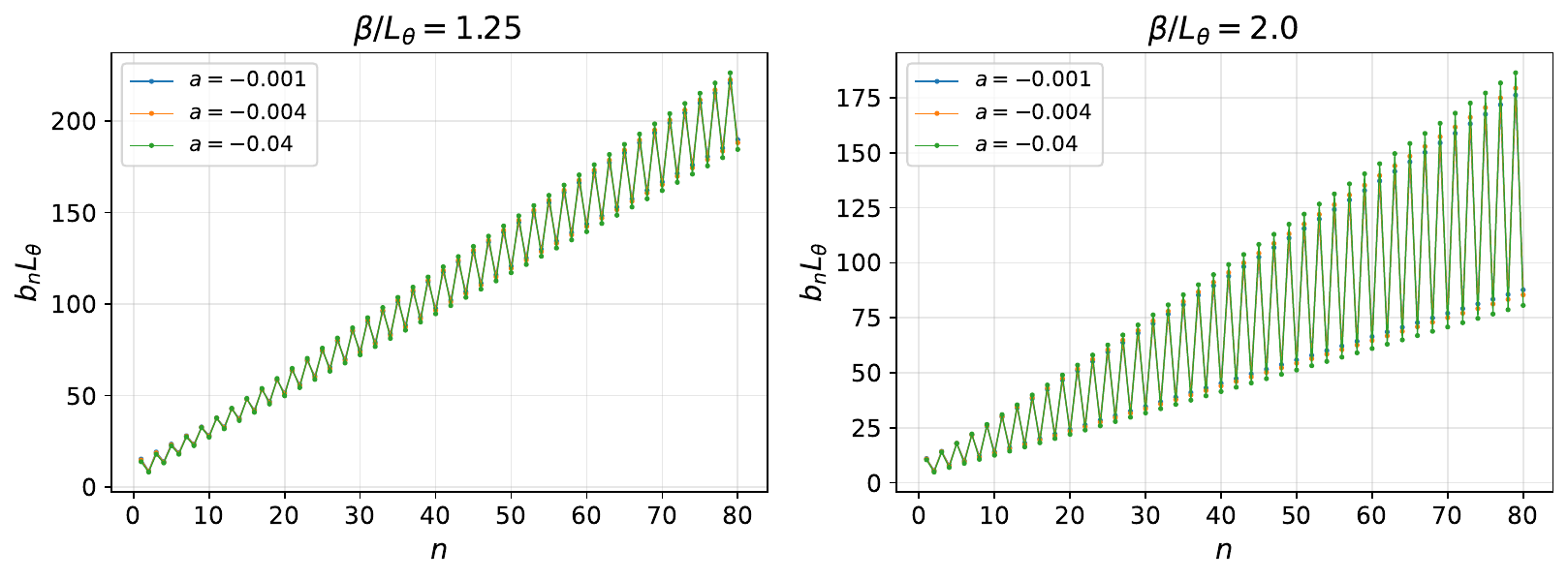}
\caption{Lanczos coefficients of the zero-momentum
tensor operator $T_{x_2x_3}$ in three hairy-soliton
backgrounds, compared at fixed $\beta/L_\theta$.
The differences reflect changes in the
geometry-dependent normal-mode frequencies
and spectral residues.}
\label{fig:theory}
\end{figure}

The dependence on the hair coupling enters through
the tensor spectral measure. As illustrated in
Fig.~\ref{fig:theory}, nearby values of $a$ can
produce similar dimensionless Lanczos coefficients
at fixed $\beta/L_\theta$. Larger variations
modify the normal-mode spacing and the low-energy
residues, with corresponding effects on Krylov
evolution. A more detailed comparison is given
in Sec.~\ref{sec:hair}.

\begin{figure}[t]\centering
\includegraphics[width=0.99\linewidth]{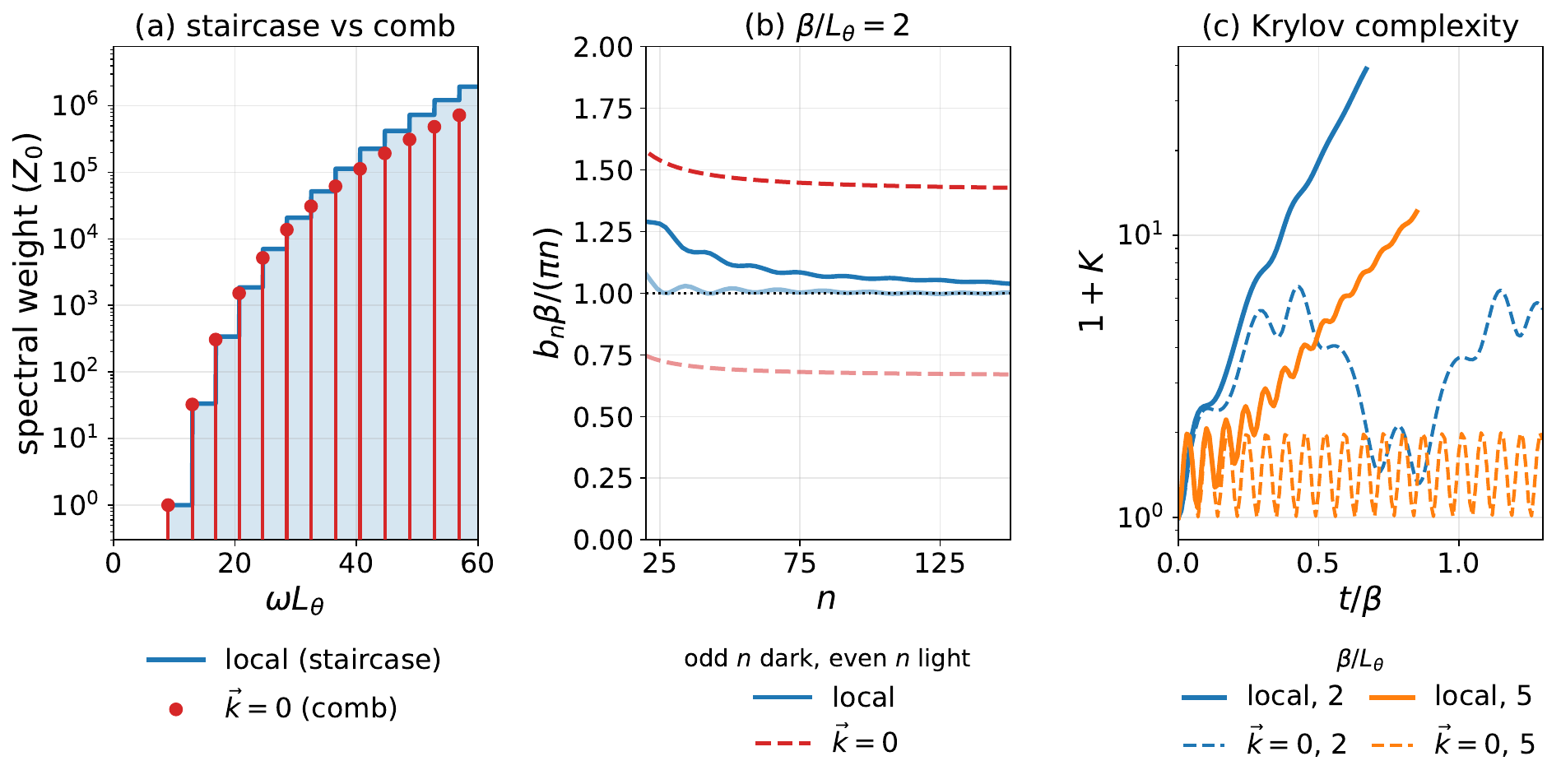}
\caption{The confined soliton probed by a kinematic model of the local operator $T_{x_2x_3}(\vec x)$ in noncompact $\mathbb R^2$, against the zero-momentum operator ($a=-0.004$). (a) Spectral weight before the thermal factor: the local-operator model gives the staircase $\sum_nZ_n\Theta(\omega-\omega_n)$ of \eqref{eq:staircase}, whereas the zero-momentum operator sees only the comb of weights $Z_n$ at $\omega_n$ (dots). (b) Lanczos coefficients normalised by the continuum law, $b_n\beta/(\pi n)$, at $\beta/L_\theta=2$ and for $n\geq20$, with odd and even $n$ drawn as separate lines. For the local-operator model (solid) the two branches merge onto $1$, as for the regular continuous measures with a thermal tail studied here; the steps of (a) leave no step-like pattern. At zero momentum (dashed) the branches remain apart on either side of $1$, the signature of the discrete comb. (c) Krylov complexity at $\beta/L_\theta=2$ and $5$: the momentum continuum alone can produce deconfined-looking growth. The local-operator curves use 450 Lanczos coefficients and are shown only where depths 300 and 450 agree to $10^{-3}$.}
\label{fig:continuum}
\end{figure}

The soliton preserves Lorentz
invariance in the noncompact
$(\tau,x_2,x_3)$ directions. 
For a local operator, integration over the
noncompact transverse momenta converts each
isolated mass shell into continuous spectral
support above its threshold. 
Assigning each mass shell its zero-momentum residue, as in the kinematic
model of Sec.~\ref{sec:zero-momentum}, this produces the staircase
\eqref{eq:staircase}. A consistent calculation of the local correlator
would require the momentum-dependent tensor channel, in which
$h_{x_2x_3}$ mixes with other metric components, together with the
corresponding polarisation factors. We do not attempt it here, since the continuous support from momentum integration
does not depend on it. For the staircase model, we find
$b_n\beta\simeq\pi n$ to within $1\%$
over $100\leq n\leq200$, consistent with
the thermal asymptotics discussed in
Sec.~\ref{sec:continuous}.
The corresponding finite-time growth is shown
in Fig.~\ref{fig:continuum}.

\begin{figure}[t]\centering
\includegraphics[width=0.99\linewidth]{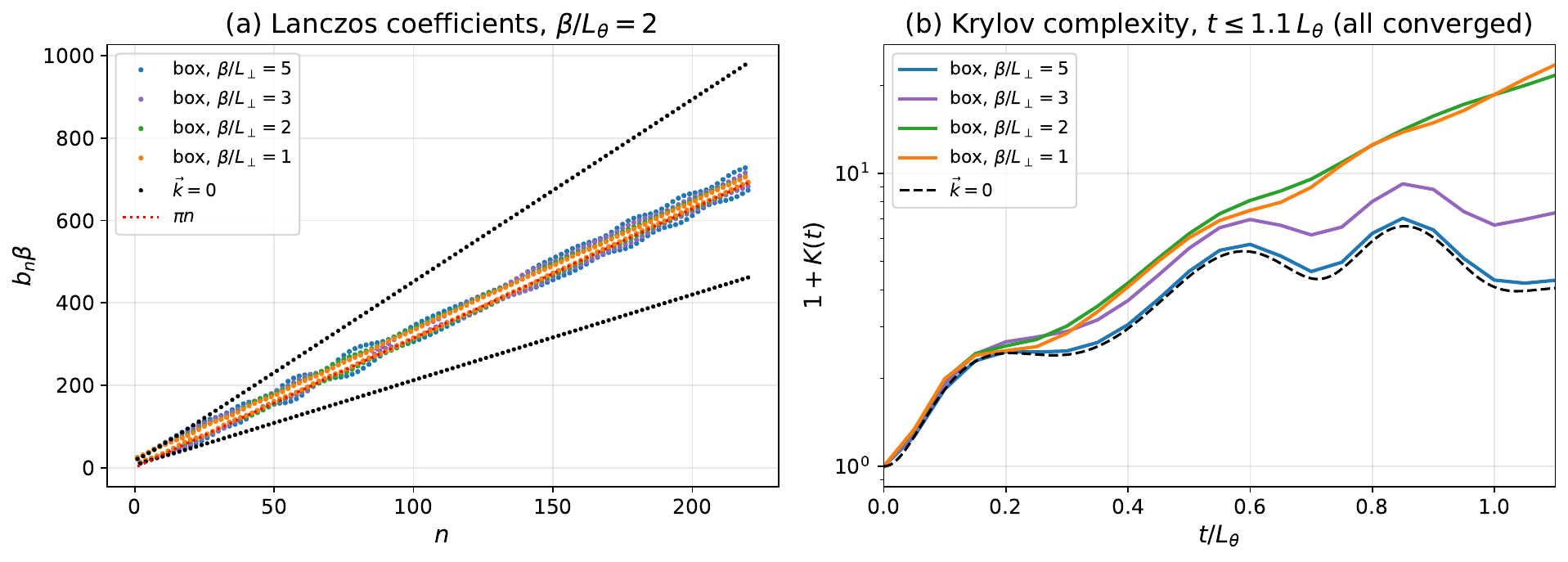}
\caption{Transverse box of size $L_\perp$, within the kinematic model of Sec.~\ref{sec:zero-momentum} at $\beta/L_\theta=2$ ($a=-0.004$), against zero momentum. (a) Lanczos coefficients: the zero-momentum comb has two branches, while in the box the dense Kaluza--Klein tower makes the deeper coefficients grow approximately as $\pi n/\beta$ at the accessible depths. (b) $1+K(t)$ for $\beta/L_\perp=1,2,3,5$, on the common window $t\le1.1L_\theta$ where Lanczos depths 160 and 220 agree to $10^{-3}$. Kaluza--Klein frequencies are kept up to $915/L_\theta$ and binned at resolution $0.02/L_\theta$.}
\label{fig:lperp}
\end{figure}

The distinction can also be examined in a finite transverse box of linear size $L_\perp$, as proposed in \cite{Anegawa:2024wov}. We do so within the same kinematic model, assigning each Kaluza--Klein mode the zero-momentum residue of its tower.
A sufficiently small box can suppress the additional excitation exchanges, while an explicit zero-momentum
projection isolates the discrete tensor spectrum
independently of the box size. The corresponding
crossover is illustrated in Fig.~\ref{fig:lperp}. For $\beta/L_\perp=1$ and $2$ the Kaluza--Klein modes carry appreciable thermal weight and $K(t)$ grows rapidly; $\beta/L_\perp=3$ is intermediate; and for $\beta/L_\perp=5$ the box is indistinguishable from the zero-momentum result over the resolved times. 
At finite $L_\perp$, the spectrum remains
pure point, although the increasing density
of momentum states can make its Lanczos
coefficients resemble those of the continuum
over a substantial range of indices.
Our numerical results exhibit approximately
linear growth at the accessible depths.
They do not establish the strict large-$n$
asymptotics at fixed box size, and the late-time behaviour lies beyond the Krylov depths we can reach.

\section{The deconfined phase: the hairy black brane}
\label{sec:deconfined}

We now turn to the transverse-traceless tensor response
in the hairy black-brane saddle. Although the radial
operator is closely related to its soliton counterpart,
the zero of $F$ is now an event horizon. The regularity
condition at the soliton tip is replaced by the infalling
boundary condition, and the discrete normal-mode problem
becomes a retarded boundary-value problem. The relevant
quantity is therefore the continuous spectral density
of $T_{x_2x_3}$. Its infrared and ultraviolet limits
admit analytic treatment, while its full frequency
dependence can be obtained directly from the conserved
radial flux.

\subsection{The radial flux and the spectral density}
\label{sec:flux}

For the tensor channel, the black-brane fluctuation
equation reads
\begin{equation}
\bigl(p\psi'\bigr)'
+\frac{\widehat\omega^2w}{F}\psi=0,
\qquad
p=\widetilde\Omega^{3/2}F,
\qquad
w=\widetilde\Omega^{3/2},
\qquad
\widehat\omega=\eta l^2\omega.
\label{eq:brane-SL}
\end{equation}
At real frequency, the coefficients are real and the
Wronskian current
$J=\operatorname{Im}
\left(p\psi^*\psi'\right)$
is radially conserved. Writing
$q_h=|F'(x_h)|$, we normalise the infalling
solution near the horizon as
$\psi\sim(x_h-x)^{-i\widehat\omega/q_h}$.
Its conserved flux is
$J=\widetilde\Omega_h^{3/2}\widehat\omega$. Near the AdS boundary, the same solution has
the source--response expansion
$\psi=A(\widehat\omega)[1+\cdots]
+B(\widehat\omega)(x-1)^4+\cdots$,
including the source-dependent logarithmic terms
discussed previously. The latter have real
coefficients at real frequency and do not
contribute to the conserved current. Since
$p\sim(x-1)^{-3}$, the Wronskian of the two branches equals $4$, and flux conservation gives
$4\operatorname{Im}(A^*B)
=
\widetilde\Omega_h^{3/2}\widehat\omega$.
The retarded spectral density, using \eqref{eq:TT-retarded}, consequently takes
the exact form
\begin{equation}
\rho(\omega)
=
\mathcal N\,
\frac{\widetilde\Omega_h^{3/2}\widehat\omega}
{|A(\widehat\omega)|^2},
\label{eq:flux}
\end{equation}within linearised classical gravity \cite{Son:2002sd,KSS2003}.
 $\mathcal N$ fixed by the correlator
normalisation. Real local counterterms do not
affect this expression. 
The spectral density is obtained by integrating
the infalling solution to the boundary and
extracting its source coefficient, without
locating individual quasinormal poles.
The conserved flux measures absorption by
the horizon.

\subsection{Infrared and ultraviolet limits}
\label{sec:IR-UV}

The low-frequency response follows immediately.
At $\widehat\omega=0$, the horizon-regular
solution is constant, implying
$A(\widehat\omega)\to1$ as
$\widehat\omega\to0$. The spectral density
therefore behaves as
\begin{equation}
\rho(\omega)
=
\eta_{\mathrm{shear}}\omega
+O(\omega^3),
\qquad
\eta_{\mathrm{shear}}
=\frac{s}{4\pi}
=\pi^3R(a)T^3.
\label{eq:rhoIR}
\end{equation}
This reproduces the universal shear-viscosity
ratio $\eta_{\mathrm{shear}}/s=1/(4\pi)$
of isotropic two-derivative Einstein gravity
\cite{PSS,KSS2003,KSS}. The scalar hair enters
through the entropy density, governed by the
same function $R(a)$ that controls the
black-brane free energy. The analytic
infrared slope provides a direct check of
the numerical flux calculation, which reproduces the ratio of the infrared slope to the ultraviolet coefficient below to five digits.

The ultraviolet response is controlled by the
near-boundary Schr\"odinger potential. Introducing
the black-brane tortoise coordinate
$dr=dx/F(x)$ and the rescaled field
$\chi=\widetilde\Omega^{3/4}\psi$, the radial
equation becomes
\begin{equation}
-\frac{d^2\chi}{dr^2}
+U(r)\chi
=\widehat\omega^2\chi,
\qquad
U(r)=
\frac{1}{\widetilde\Omega^{3/4}}
\frac{d^2\widetilde\Omega^{3/4}}{dr^2}.
\label{eq:brane-Schrodinger}
\end{equation}
Unlike the soliton transformation \eqref{eq:Liouville-transform}, no factor $F^{1/4}$ appears, because the frequency term on the brane carries $1/F$.
The AdS boundary lies at $r=0$, while the
horizon is at infinite tortoise distance.
Expanding the exact AAC background gives
\begin{equation}
U(r)
=
\frac{15}{4r^2}
+6-\frac92r+O(r^2),
\qquad r\to0.
\label{eq:U-brane}
\end{equation}
The displayed coefficients are independent
of $a$ and coincide with those of the soliton potential \eqref{eq:V-boundary} whereas the hair first enters at $O(r^2)$. The leading inverse-square term
corresponds to the Bessel index
$\nu=\Delta-2=2$, while the constant
term $u_0=6$ fixes the first correction
to the conformal ultraviolet response.

One can see the origin of this correction by retaining
the constant term in the ultraviolet potential.
The local Schr\"odinger equation then has
the leading Bessel form
and the remaining terms in $U(r)$ generate
higher-order corrections. Matching the
ultraviolet solution\footnote{Take \(\chi_{\rm UV}(r)=\sqrt{r}\,[\alpha H_\nu^{(1)}(kr)+\beta H_\nu^{(2)}(kr)]\) with \(k^2=\widehat\omega^2-u_0\); near \(r=0\), \(\sqrt{r}H_\nu^{(1)}(kr)\sim -\frac{i}{\pi}\Gamma(\nu)(2/kr)^\nu r^{1/2}+\cdots\), so the two branches give \(\chi\sim r^{1/2\mp\nu}\), and multiplying by \(\widetilde\Omega^{-3/4}\sim r^{3/2}\) yields \(\psi\sim r^{2\mp\nu}\), i.e. the source \(r^0\) and response \(r^4\) for \(\nu=2\). For the pure conformal potential \(U=(\nu^2-\tfrac14)/r^2\), the infalling solution is \(\chi=\sqrt{r}H_\nu^{(1)}(\widehat\omega r)\), giving \(\frac{B}{A}=\frac{i\pi}{\Gamma(\nu)\Gamma(\nu+1)}\big(\frac{\widehat\omega}{2}\big)^{2\nu}\) and hence \(\rho_{\rm exact}=\mathcal{N}C_\nu\widehat\omega^{2\nu}\) with \(C_\nu=\frac{\pi}{2^{2\nu-1}\Gamma(\nu)^2}\).} to the infalling
interior solution yields the asymptotic
spectral expansion
\begin{equation}
\rho(\widehat\omega)
=
C_\nu\widehat\omega^{2\nu}
\left[
1-\frac{\nu u_0}{\widehat\omega^2}
+\frac{d_\nu u_1}{\widehat\omega^3}
+\cdots
\right],
\qquad
C_\nu=
\frac{\pi}
{2^{2\nu-1}\Gamma(\nu)^2},
\label{eq:rhoUV}
\end{equation}
where $u_k$ is the coefficient of $r^k$
in the regular part of $U(r)$ and $d_\nu$
is a dimensionless matching coefficient.
For the physical tensor channel,
$\nu=2$ and $u_0=6$, giving
\begin{equation}
\rho(\widehat\omega)
=
\frac{\pi}{8}\widehat\omega^4
\left[
1-\frac{12}{\widehat\omega^2}
+O(\widehat\omega^{-3})
\right].
\label{eq:rhoUV-tensor}
\end{equation}
We refer to the truncation of this series after its first correction,
$\rho\simeq\frac{\pi}{8}\widehat\omega^4\big(1-12/\widehat\omega^2\big)$,
as the two-term WKB expression. It is uniform in the sense that it
follows from matching the near-boundary Bessel solution to the interior
WKB solution, rather than from a large-$\nu$ limit, and it is shown as
the dash-dotted curve in Fig.~\ref{fig:fl}. The leading ultraviolet coefficient is
conformal and independent of the hair,
while the first correction approaches
the conformal tail from below. Fitting
the numerical flux to this expansion
gives $\nu u_0=11.999$, in agreement
with the analytic value $12$.
The corresponding comparison is shown
in Fig.~\ref{fig:bh_krylov}(a).

\subsection{Comparison with the heavy-operator WKB}
\label{sec:FL}

Let us now compare the numerically computed spectral function with a widely used
approximation. For operators of large dimension, the radial problem
contains a large parameter, $\nu=\Delta-2\gg1$, and the spectral
function can be obtained from a WKB analysis in which $\nu$ plays the
role of $1/\hbar$
\cite{Festuccia:2005pi}. The same was used for heavy operators in
\cite{Anegawa:2024wov}. Since our operator has only $\nu=2$, it is
natural to ask how well the approximation performs at a physical
dimension, and what its errors imply for Krylov complexity.

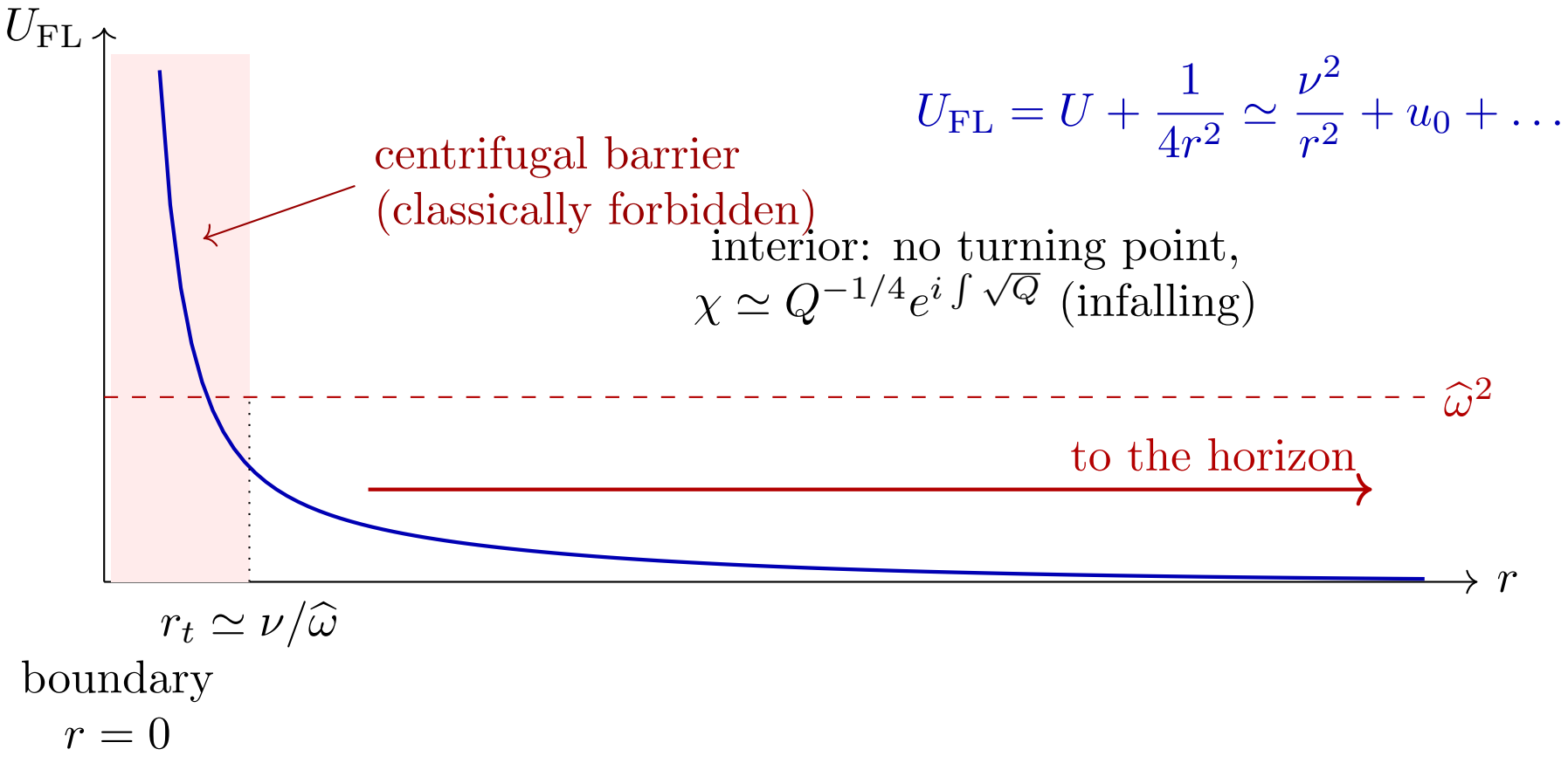
\begin{figure}[t]\centering
\begin{tikzpicture}[font=\footnotesize,scale=1.0]
\draw[->] (0,0)--(10.4,0) node[right]{$r$}; \draw[->] (0,0)--(0,4.2) node[left]{$U_{\mathrm{FL}}$};
\fill[red!8] (0.05,0) rectangle (1.1,4.0);
\draw[thick,blue!70!black,domain=0.42:10,samples=120] plot (\x,{min(4.0,0.6/(\x*\x)+0.55*exp(-0.35*\x))});
\draw[dashed,red!70!black] (0,1.4)--(10,1.4) node[right]{$\widehat\omega^2$};
\draw[dotted] (1.1,0)--(1.1,1.4); \node[below] at (1.1,0) {$r_t\simeq\nu/\widehat\omega$};
\node[align=left,red!60!black,anchor=west] (cb) at (1.9,3.0) {centrifugal barrier\\ (classically forbidden)}; \draw[->,red!60!black] (cb.west)--(0.75,2.6);
\node[align=center] at (6.6,2.3) {interior: no turning point,\\ $\chi\simeq Q^{-1/4}e^{i\int\sqrt Q}$ (infalling)};
\draw[->,thick,red!70!black] (2.0,0.7)--(9.6,0.7); \node[red!70!black,above] at (8.4,0.7) {to the horizon};
\node[below,align=center] at (0.1,-0.45) {boundary\\ $r=0$};
\node[blue!70!black,anchor=west] at (6.0,3.6) {$U_{\mathrm{FL}}=U+\dfrac{1}{4r^2}\simeq\dfrac{\nu^2}{r^2}+u_0+\dots$};
\end{tikzpicture}
\caption{The brane radial problem \eqref{eq:brane-Schrodinger} at large frequency, in the tortoise coordinate. The curve is the Langer-modified potential $U_{\mathrm{FL}}=U+1/(4r^2)$ of App.~\ref{app:FL-wkb}, which defines the turning point through $U_{\mathrm{FL}}(r_t)=\widehat\omega^2$; it differs from the potential $U$ of \eqref{eq:brane-Schrodinger} only in the coefficient of $1/r^2$. The only classically forbidden region is the centrifugal barrier adjacent to the boundary, $r<r_t$; beyond the turning point the wave propagates freely to the horizon, where it is absorbed. Here $Q=\widehat\omega^2-U_{\mathrm{FL}}$.}
\label{fig:barrier}
\end{figure}

\begin{figure}[t]
\centering
\includegraphics[width=0.95\linewidth]{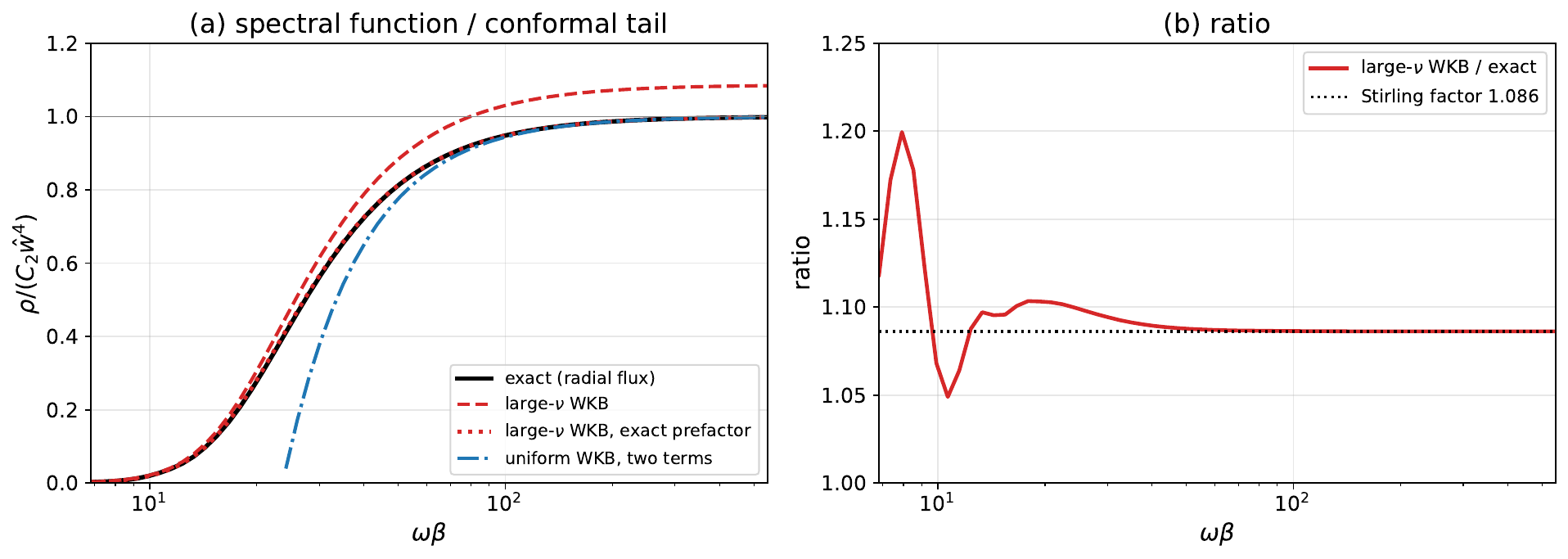}
\caption{Comparison of the numerically computed tensor spectral
function with the large-$\nu$ Festuccia--Liu
approximation for the hairy black brane
($\nu=2$, $a=-0.004$).
(a) Spectral functions divided by the conformal
tail $C_2\widehat\omega^4$: numerical flux result (solid),
large-$\nu$ WKB (dashed), WKB with corrected
ultraviolet normalisation (dotted), and the
two-term WKB expression \eqref{eq:rhoUV-tensor}, i.e.\ the
ultraviolet series truncated after its $1/\widehat\omega^2$ correction
(dash-dotted).
(b) Ratio of the large-$\nu$ approximation
to the numerical result, approaching unity.
}
\label{fig:fl}
\end{figure}

The construction proceeds as follows (see Appendix~\ref{app:FL} for
details). At large $\nu$, 
 one works with the Langer-modified potential \cite{Langer:1937qr}
$U_{\mathrm{FL}}=U+1/(4r^2)$. At zero momentum and real frequency, the
only classically forbidden region is the barrier adjacent to the
boundary, $r<r_t$, where $U_{\mathrm{FL}}(r_t)=\widehat\omega^2$.
Beyond the turning point the wave propagates freely towards the
horizon and is absorbed there. The spectral weight is therefore set by
the probability of tunnelling through the barrier,
\begin{equation}
\rho_{\mathrm{FL}}(\omega)=\mathcal N\,\nu\,e^{-2S_{\mathrm{reg}}(\widehat\omega)},
\qquad
S_{\mathrm{reg}}
=\lim_{\epsilon\to0}
\Big[\int_\epsilon^{r_t}\sqrt{U_{\mathrm{FL}}-\widehat\omega^2}\,dr
+\nu\ln\epsilon\Big],
\label{eq:rhoFL-main}
\end{equation}
where the logarithmic divergence of the tunnelling action near the
boundary has been subtracted. At high
frequency the barrier becomes thin, $r_t\simeq\nu/\widehat\omega$, and
the spectral weight grows as a power of $\widehat\omega$; at low
frequency the barrier extends deep into the bulk, where the hairy
geometry modifies it. This structure is sketched in Fig.~\ref{fig:barrier}.
This approximation reproduces the frequency dependence of the exact
tail \eqref{eq:rhoUV}. In particular, a constant term in the
potential can be absorbed into the suitable frequency shift so that the correction
$-\nu u_0/\widehat\omega^2$ is captured as well. 
For $\nu=2$, the spectral weight in
\eqref{eq:rhoFL-main} approaches the exact conformal tail, consequently the ratio between the two approaching unity (see fig. \ref{fig:fl}).
At lower frequencies, the barrier probes the interior of the hairy geometry, where
the large-$\nu$ treatment of the potential is no longer accurate, and
the two spectral functions differ by up to about $12\%$ down to
$\omega\beta\simeq7$.

The two kinds of error have different consequences for Krylov
complexity. An overall rescaling of the complete spectral measure
leaves every Lanczos coefficient unchanged, since the coefficients are
ratios of moments. The constant ratio is therefore invisible
to the Krylov construction, and in particular does not affect the
asymptotic slope $b_n\simeq\pi n/\beta$. The frequency-dependent
discrepancy at low $\omega\beta$, on the other hand, alters the lower
moments of the measure, and hence the first Lanczos coefficients and
the finite-time complexity. 

\subsection{Operator growth and the Krylov wall}
\label{sec:brane-krylov}

We now turn to Krylov dynamics. The thermally
symmetric spectral measure is proportional to $G_{12}(\omega)
=
\frac{\rho(\omega)}
{\sinh(\beta\omega/2)}$.
Because $\rho(\omega)$ is odd,
$G_{12}(\omega)$ is even and nonnegative.
Its ultraviolet tail follows from
\eqref{eq:rhoUV-tensor},
\begin{equation}
G_{12}(\omega)
\propto
|\omega|^4e^{-\beta|\omega|/2},
\qquad
\beta|\omega|\gg1.
\label{eq:brane-thermal-tail}
\end{equation}
As discussed in Sec.~\ref{sec:continuous}, a
sufficiently regular measure with this tail is
expected to give the linear growth
\eqref{eq:linear-b}. For the tensor measures
considered here, this leading slope is
insensitive to the scalar hair, whereas the
finite-order coefficients depend on the full
spectral function.

The significance of linear Lanczos growth
can be seen from the exactly solvable chain \cite{Parker:2018yvk,Caputa:2021sib}
$b_n=\alpha n$, with $b_0=0$.
Starting from the zeroth Krylov site,
its probability distribution is
\begin{equation}
|\phi_n(t)|^2
=
\frac{\tanh^{2n}(\alpha t)}
{\cosh^2(\alpha t)},
\label{eq:linear-chain-probability}
\end{equation}
which gives
\begin{equation}
K(t)
=
\sum_{n=0}^{\infty}
n|\phi_n(t)|^2
=
\sinh^2(\alpha t).
\label{eq:linear-chain-K}
\end{equation}
Thus an exactly linear chain grows as
$K(t)\sim e^{2\alpha t}/4$ at late times.
For $\alpha=\pi/\beta$, the corresponding
exponent is $2\pi/\beta$. The black-brane
Lanczos coefficients are not exactly linear
at finite $n$, so this result provides an
analytic approximation rather than an exact
expression for their Krylov complexity.

\begin{figure}[t]
\centering
\includegraphics[width=0.99\linewidth]{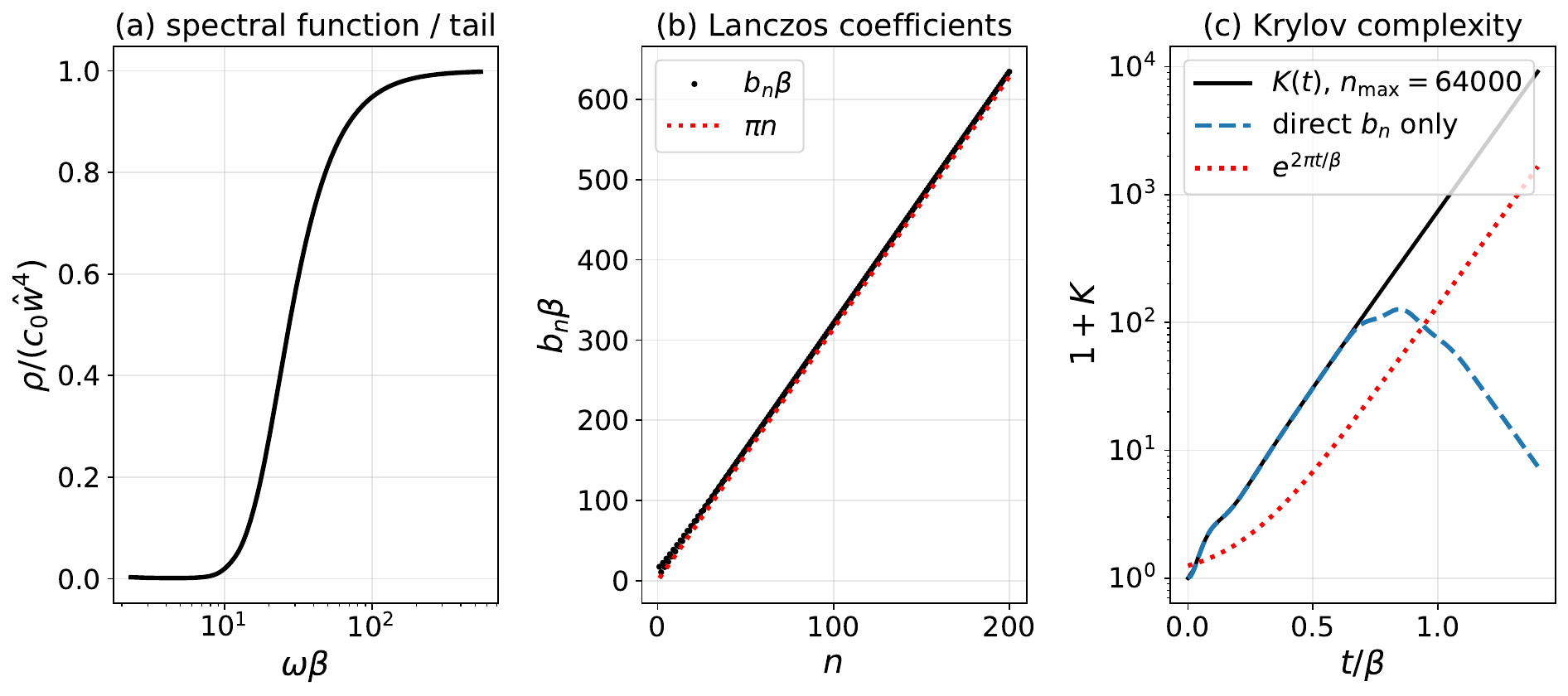}
\caption{Tensor spectral response and Krylov
dynamics of the hairy black brane
($a=-0.004$).
(a) Spectral density divided by its conformal
ultraviolet tail, approaching unity from below.
(b) Dimensionless Lanczos coefficients
$b_n\beta$ compared with $\pi n$.
(c) Krylov complexity obtained from a chain
of $64000$ sites (solid), converged with
respect to chain length to $3\times10^{-4}$
up to $t=1.4\beta$. The dashed curve
uses only the directly computed Lanczos
coefficients and exhibits the artificial
finite-chain saturation. In the deconfined phase the only dimensionful scale at zero transverse
momentum is the temperature, so we use $b_n\beta$ and $t/\beta$; this
removes the arbitrary normalisation of the temperature from the
Lanczos coefficients and the complexity.}
\label{fig:bh_krylov}
\end{figure}

Numerically, we evaluate the flux on a
frequency grid, match the resulting spectral
function to its ultraviolet expansion,
and construct the Lanczos coefficients
using the Stieltjes recursion in 50-digit
arithmetic. Approximately 200 coefficients
are computed directly. The higher-order
coefficients required for longer-time
evolution are continued using their
asymptotically linear behaviour.
The numerical sequence approaches
$b_n\beta=\pi n$, with a fitted slope
agreeing with $\pi$ to $0.04\%$,
as shown in Fig.~\ref{fig:bh_krylov}(b). The resulting Krylov complexity exhibits
 approximately exponential growth over
the resolved time interval. A fit over
$0.6\leq t/\beta\leq1.1$ gives the
finite-time effective exponent
$\beta\lambda_K=6.35$, close to
$2\pi\simeq6.283$. The difference reflects
the finite fitting interval and the
nonasymptotic Lanczos coefficients; it
does not establish a distinct late-time
exponent. 
At $t=\beta$, the computed
complexity is $K\simeq737$.

\begin{figure}[htb]
\centering
\includegraphics[width=0.99\linewidth]{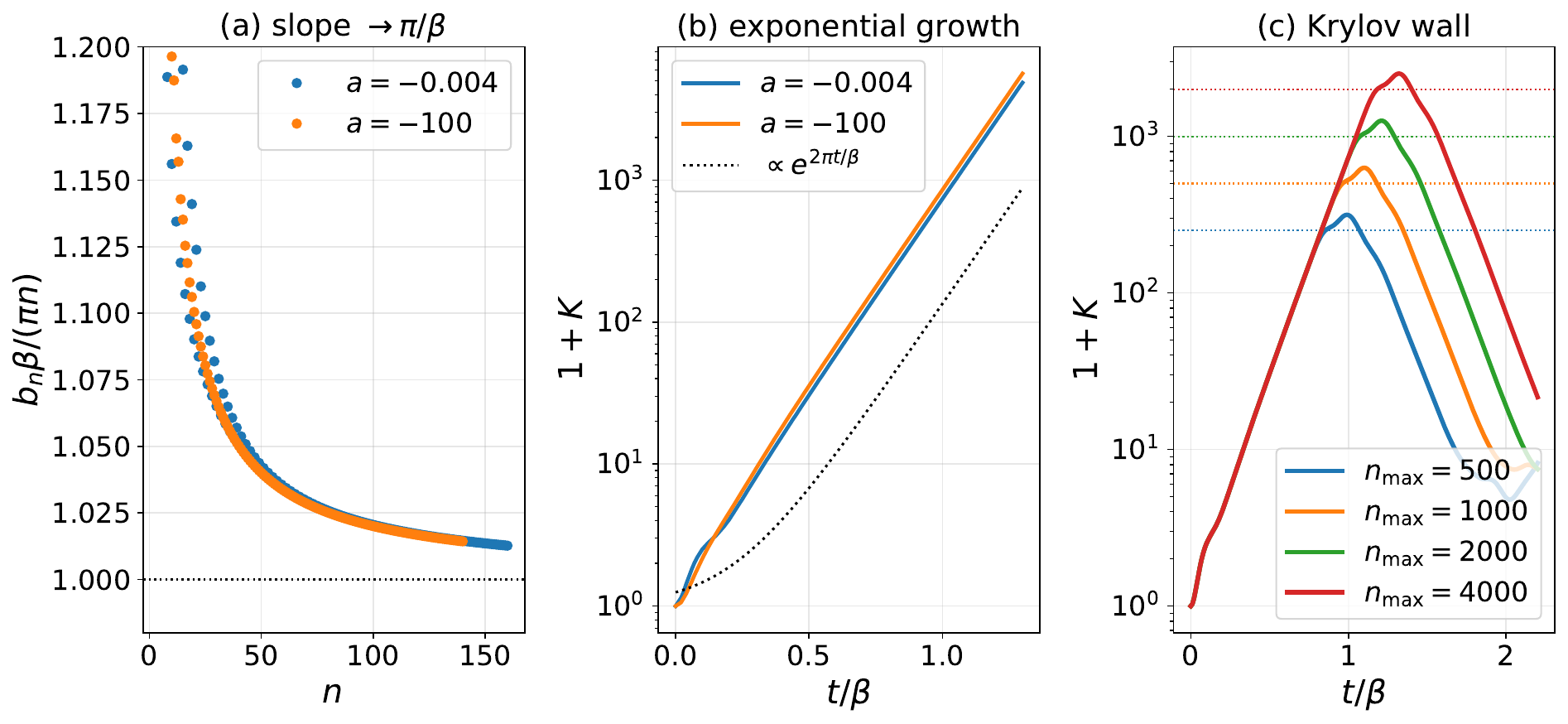}
\caption{Dependence of black-brane Krylov
dynamics on the hair parameter.
(a) The ratios $b_n\beta/(\pi n)$ approach
unity for $a=-0.004$ and $a=-100$.
(b) Krylov complexity for both backgrounds,
computed with chains of $64000$ and
$32000$ sites and converged with respect
to chain length to $10^{-3}$ for
$t\leq1.3\beta$.
(c) Finite-chain truncation effects:
the apparent plateaus near $K\simeq N_K/2$
are numerical Krylov walls rather than
physical saturation.}
\label{fig:bh_more}
\end{figure}

The leading Lanczos behaviour is shared
by the hairy black branes studied here.
Figure~\ref{fig:bh_more} compares
$a=-0.004$ and $a=-100$, whose
asymptotic coefficients approach the
same thermal slope despite their
different geometries. Their finite-order
coefficients and finite-time complexity
remain sensitive to the hair-dependent
spectral function. The common ultraviolet
tail therefore constrains the large-order
operator growth without making the full
Krylov dynamics identical across the family.

A practical limitation arises when
exponentially spreading Krylov amplitudes
are evolved on a finite chain. Truncating
the Jacobi matrix to $N_K$ sites imposes
the artificial bound
\begin{equation}
0\leq K(t)\leq N_K-1.
\label{eq:brane-finite-chain-bound}
\end{equation}
Once the wavefunction reaches the endpoint,
reflections and finite-dimensional recurrences
can produce apparent saturation. We refer
to this truncation artifact as the
\emph{Krylov wall}. For the chains considered
here, the artificial plateaus occur near
$K\simeq N_K/2$; with $N_K=4000$,
finite-chain effects become visible around
$t\simeq1.1\beta$. See also Fig.~\ref{fig:bh_more}.

To extend the reliable evolution, we
propagate the tridiagonal chain equation
using sparse matrix exponentiation with
$32000$ and $64000$ sites. At $N_K=4000$, this reproduces exact diagonalisation to $10^{-14}$. The displayed
curves are restricted to time intervals
for which increasing the chain length
changes $K(t)$ by less than $10^{-3}$.
This follows the growth to $t=1.4\beta$,
where $K\simeq9\times10^3$, without
evidence of saturation over the resolved
interval. Convergence with chain length
does not independently establish the
accuracy of the extrapolated Lanczos
coefficients, whose asymptotic continuation
must be checked separately. We find that varying the window used to fit the linear continuation changes $K(t)$ by less than $3\times10^{-4}$ over the same interval.

\section{The saddle exchange as seen by Krylov complexity}
\label{sec:transition}
In this section, we will  combine the two saddles. At $N=\infty$, the thermal
two-point function of the zero-momentum operator $T_{x_2x_3}$,
and therefore its entire Krylov data, is computed on a single
saddle. 
Throughout this
section, ``dominant saddle'' refers to the dominant member of the
hairy pair, and all Krylov observables are saddle-resolved in the
sense of Sec.~\ref{sec:hairy-bald}.\footnote{The Krylov data of each saddle remain defined where that saddle is subdominant. The brane measure is the same continuum at every temperature, in units of $\beta$, so its Lanczos coefficients grow as $\pi n/\beta$ also for $\beta>L_\theta$, without any two-branch structure. The soliton measure remains a discrete comb for $\beta<L_\theta$, but its spacing in units of the temperature, $\beta\delta\omega$, decreases as $\beta$ is lowered, so that many modes are thermally populated. Its Lanczos coefficients are then only weakly staggered and resemble those of a continuum at the depths we can reach. Since the measure is discrete, the alternation should reappear at sufficiently large $n$, beyond the accessible depths (Appendix~\ref{app:lanczos-cert}).} The
question is then which Krylov quantities distinguish the two
sides robustly, and by how much.

\subsection{Diagnostics of the exchange}
\label{sec:order}

The analysis of the previous two sections suggests three
candidates. The first is the Krylov exponent, defined as the asymptotic
growth rate
\begin{equation}
\lambda_K=\limsup_{t\to\infty}\frac1t\log K(t).
\label{eq:lambdaK}
\end{equation}
For exponential growth this reduces to $\lim_{t\to\infty}d\log K/dt$.
Unlike the latter, however, it remains well defined when $K(t)$ is
oscillatory, in which case $d\log K/dt$ has no limit and is singular
wherever $K$ vanishes: for any $K(t)$ that remains bounded, and does
not decay to zero, \eqref{eq:lambdaK} gives $\lambda_K=0$. The exponent
is $2\pi/\beta$ on the brane, as inferred from the asymptotically
linear Lanczos coefficients, and zero on the soliton over the
resolved time interval. In practice we estimate it from the computed
$K(t)$ by the finite-time exponent $\lambda_{\mathrm{eff}}$ of
Sec.~\ref{sec:from-data}.

Since the exponent is an asymptotic quantity, we take as our primary
diagnostics two finite-time observables, which are mathematically well
defined and directly computed. The first is the complexity at a fixed
dimensionless time, $K(t_*)$, and the second is the finite-time average
\begin{equation}
\overline K_{t_*}=\frac{1}{t_*}\int_0^{t_*}K(t)\,dt,
\label{eq:Kbar-finite}
\end{equation}
both evaluated on the dominant saddle. We choose $t_*=\beta$ throughout.
A discontinuity of such a finite-time observable, evaluated on the
selected saddle, is meaningful at the restricted saddle crossing and
does not require taking $t\to\infty$.
A natural asymptotic counterpart is the late-time average, or, more conveniently, its inverse,
\begin{equation}
\overline K
=
\lim_{T\to\infty}\frac1T\int_0^TK(t)\,dt,\qquad \Phi=\frac{1}{\overline K}\,.
\label{eq:Kbar}
\end{equation}
The asymptotically linear Lanczos coefficients suggest a diverging
$\overline K$ on the brane, so that $\Phi$ vanishes there. On
the soliton, the complexity remains bounded over the resolved times, and
deep in the confined regime, where only the lightest tensor mode is
appreciably populated, \eqref{eq:single-mode-K} gives
$\overline K\to\frac12$ and hence $\Phi\to2$. However, as noted in
Sec.~\ref{sec:confined-krylov}, an infinite pure-point measure does not
by itself guarantee uniformly bounded complexity, and our calculation of
the brane follows the growth only over a finite interval. 

A third diagnostic is the alternation of the Lanczos coefficients,
which we quantify by the staggering, following the two-family structure
observed in \cite{Camargo:2022rnt},
\begin{equation}
\mathcal S
=
\left\langle
\frac{|b_{n+1}-b_n|}{b_{n+1}+b_n}
\right\rangle_{20\leq n\leq100}.
\label{eq:staggering}
\end{equation}
For the smooth brane continuum $\mathcal S\simeq0.009$,
whereas for the soliton comb it grows to order one deep
in the confined regime. Like $K(t_*)$, it is computed directly from a
finite number of coefficients.

\begin{figure}[t]\centering
\includegraphics[width=\linewidth]{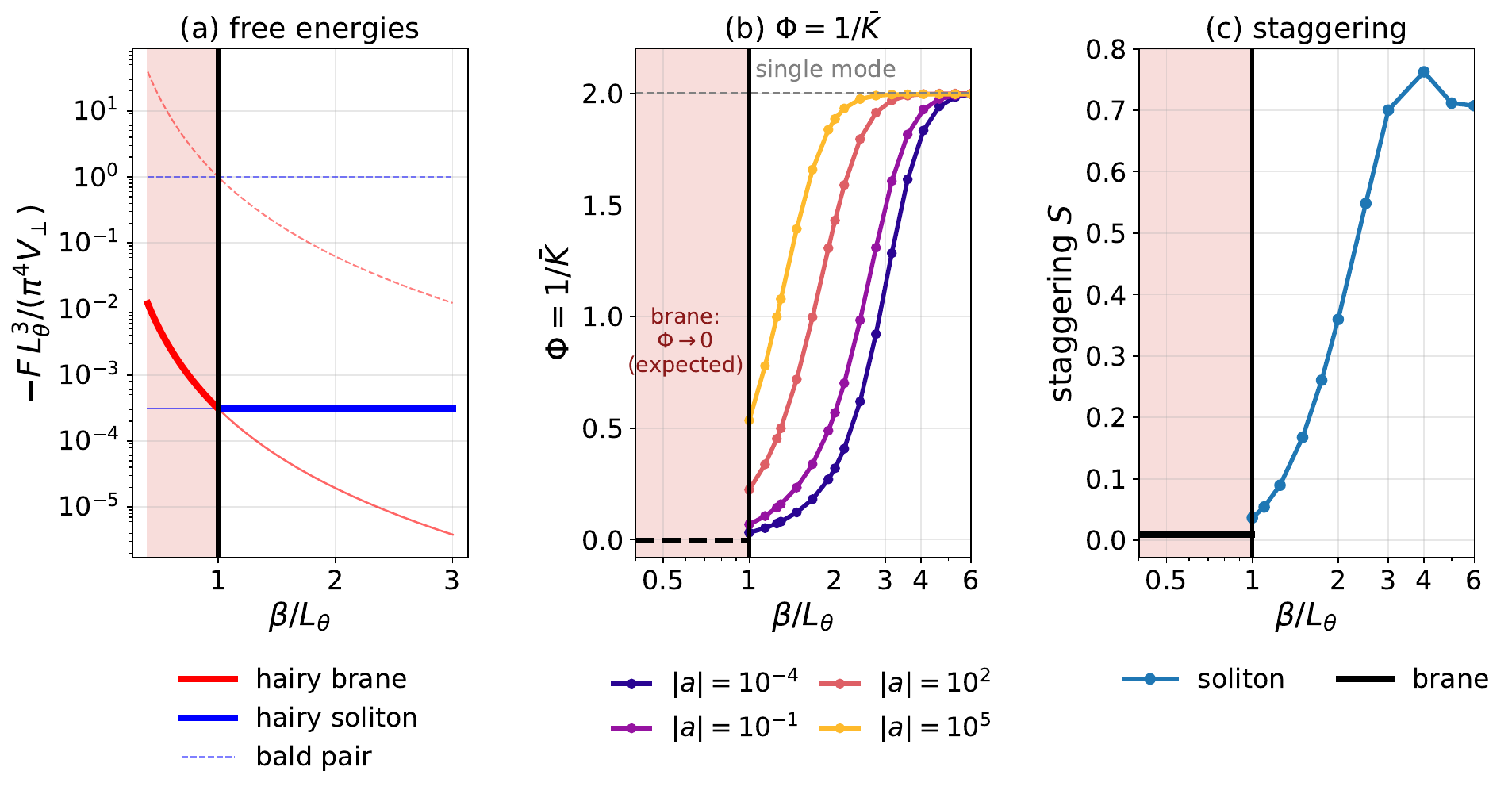}
\caption{The saddle exchange for $T_{x_2x_3}$; shading marks
the brane-dominated region. (a) Free energies, with the
dominant saddle drawn thick; the hairy pair crosses at
$\beta=L_\theta$, as does the bald pair (dashed). (b) The asymptotic diagnostic $\Phi=1/\overline K$ for four
theories. On the soliton side it is computed from the late-time average
over the resolved window; it is finite at $\beta=L_\theta$ and
approaches the single-mode value $2$ at lower temperature. On the brane side it is drawn at zero (dashed), its expected asymptotic value, which our
finite-time calculations do not by themselves establish. (c) The Lanczos staggering $\mathcal S$ for $a=-0.004$, computed directly from a finite number of coefficients. Soliton values use Lanczos depth 300
(500 for the weakest-hair theories at $\beta=L_\theta$) and
are certified to $0.3\%$ (Appendix~\ref{app:numerics}).}
\label{fig:order}
\end{figure}

The saddle exchange is located at $\beta=L_\theta$. It is therefore natural
to use $\beta/L_\theta$ as the thermodynamic coordinate and to plot all
diagnostics against it. 
Figure~\ref{fig:order} displays the free energies and $\Phi$ for four
theories, with the soliton late-time average evaluated over the
resolved window and certified as described in Appendix~\ref{app:numerics}.
On the soliton side, $\Phi$ is finite at $\beta=L_\theta$ and increases
towards the single-mode value $2$ at lower temperature; for
$a=-0.004$, the converged value at the crossing is $\overline K=22.05$.
The staggering increases from $0.037$ at $\beta=L_\theta$ to $0.71$ at
$\beta=5L_\theta$. The size of the jump at the crossing depends on the
hair coupling.

\begin{figure}[t]\centering
\includegraphics[width=0.92\linewidth]{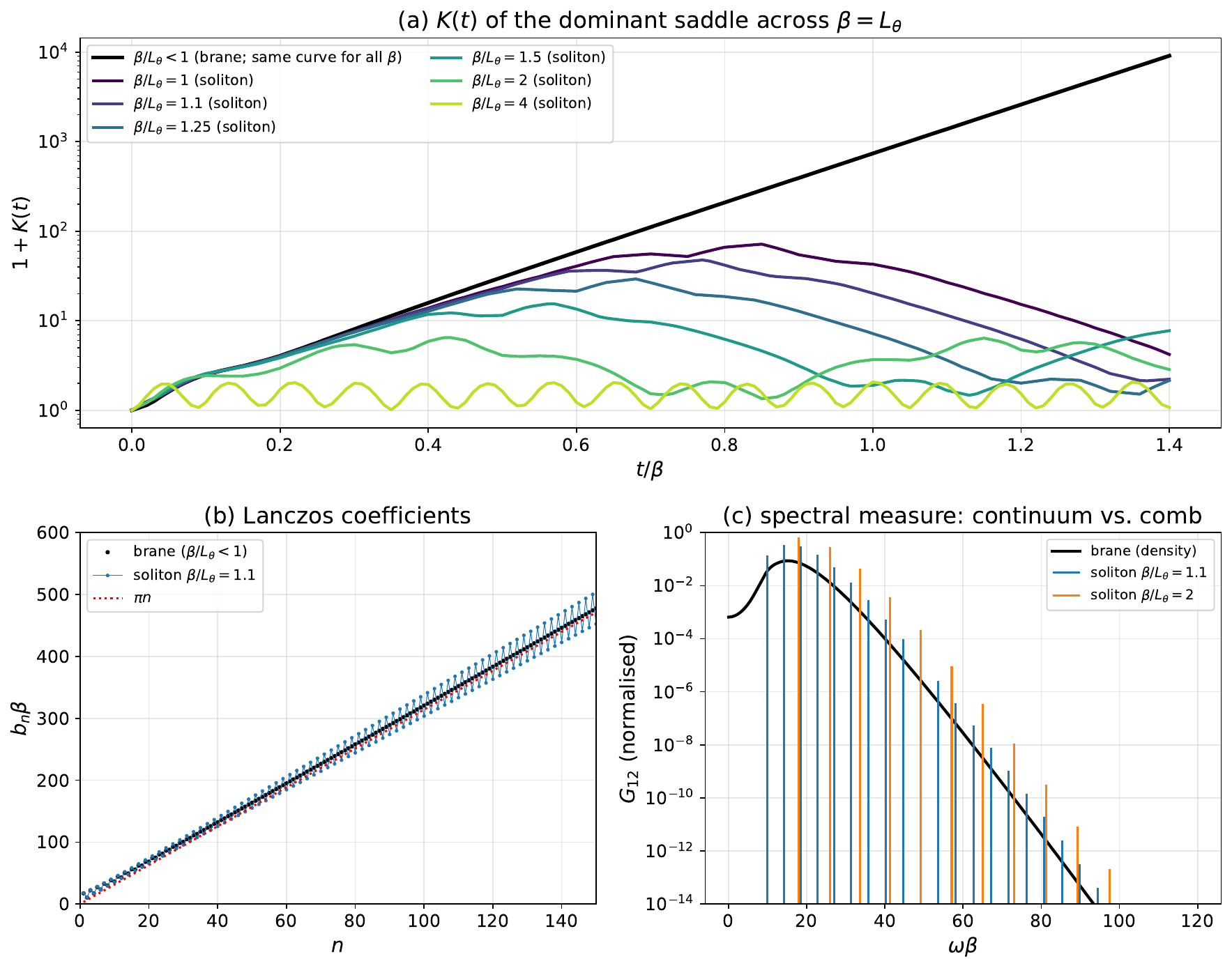}
\caption{Krylov dynamics on both sides of the exchange
($a=-0.004$). (a) $K(t)$ of the dominant saddle against
$t/\beta$: the brane (a single curve for all $\beta<L_\theta$,
from a chain of $64000$ sites, converged up to $t=1.4\beta$)
and the soliton at $\beta/L_\theta=1$--$4$. (b) Lanczos
coefficients in units of $\beta$ for the brane and for the
soliton at $\beta/L_\theta=1.1$, with $\pi n$ for reference.
(c) The thermal spectral measure in units of $\beta$:
continuous on one side, discrete on the other.}
\label{fig:across}
\end{figure}

\begin{figure}[t]\centering
\includegraphics[width=\linewidth]{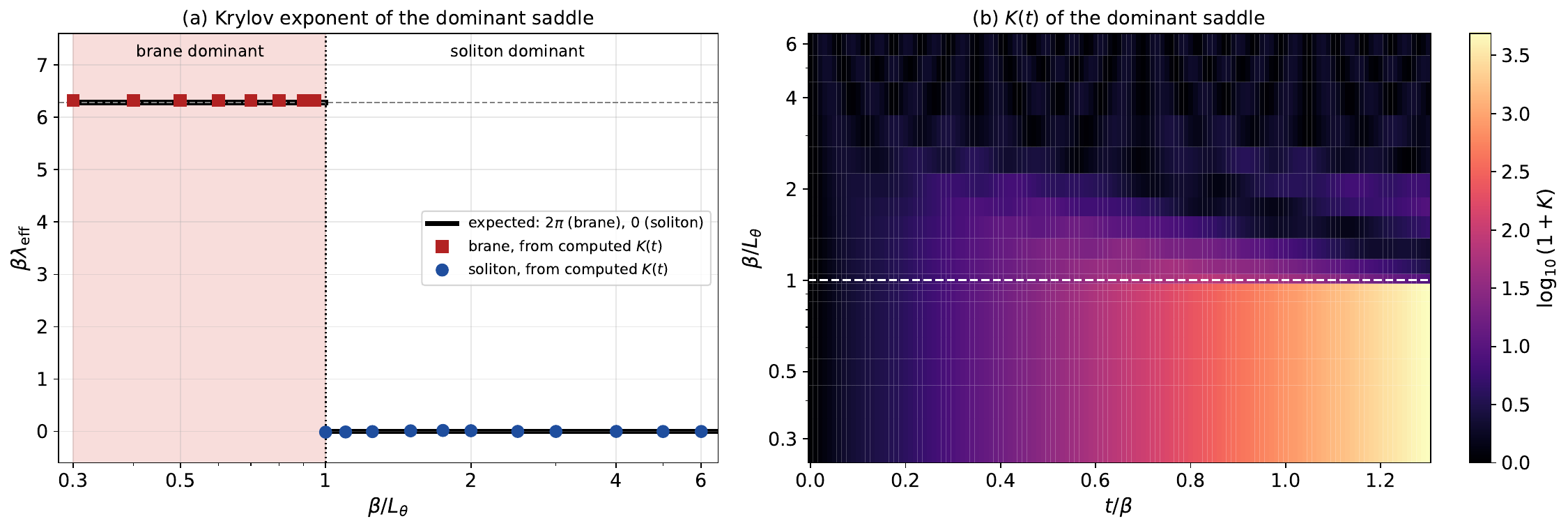}
\caption{The dominant saddle across the exchange ($a=-0.004$). (a) Krylov exponent: points are the effective exponent extracted from the computed $K(t)$ with the same estimator on both saddles, shown only where each saddle dominates; the brane gives $\beta\lambda_{\mathrm{eff}}=6.32$ and the soliton $|\beta\lambda_{\mathrm{eff}}|\leq0.02$. The thick line is the expected exponent, $2\pi$ (dashed) on the brane and zero on the soliton. (b) $\log_{10}(1+K)$ in the $(t/\beta,\beta/L_\theta)$ plane: the brane below the dashed line (from a chain of $64000$ sites, converged up to $t=1.3\beta$) and the soliton above it. For $t\lesssim0.3\beta$ the two saddles are not distinguished by the value of the complexity.}
\label{fig:phaseT}
\end{figure}

It is instructive to compare $K(t)$ itself on the two sides
of the crossing (Fig.~\ref{fig:across}). At early times the
two saddles cannot be distinguished. By
\eqref{eq:early-K}, every Krylov complexity begins as
$K\simeq b_1^2t^2$, and $b_1^2$ is nearly the same on the two sides for $\beta=L_{\theta}$. 
Accordingly,
the two complexities agree to within $10\%$ up to
$t\simeq0.3\beta$. The difference emerges once the discreteness of the tensor
spectrum is resolved. The brane complexity continues to grow
approximately as $e^{2\pi t/\beta}$, whereas the soliton
complexity turns over. It peaks around
$t\simeq0.75\beta$ near the crossing and at $\beta=2L_\theta$ it turns over
already near $t\simeq0.3\beta$. The ratio of brane to
soliton complexity increases with increasing $t/\beta$. The
quantities that distinguish the saddles are therefore
late-time quantities. Figure~\ref{fig:phaseT}(b) shows how the
distinction develops in time across the full range of
temperatures.

\subsection{The exponent and the time average from the data}
\label{sec:from-data}

We extract the exponent directly from the computed
$K(t)$ of both saddles with a single estimator: the slope of
$\log(1+K)$ averaged over all windows of length $\beta/2$ that
begin between $t=0.6\beta$ and the longest reliable time. On
the brane this time is fixed by the convergence of the chain
propagation (Sec.~\ref{sec:brane-krylov}); on the soliton it
is the certified range $t\leq60L_\theta$. Averaging over many
windows removes the quasi-periodic oscillations of the
soliton. The result is $\beta\lambda_{\mathrm{eff}}=6.32$ on
the brane and $|\beta\lambda_{\mathrm{eff}}|\leq0.02$ on the
soliton at every temperature considered
(Fig.~\ref{fig:phaseT}(a)). The brane value differs slightly from the direct fit $\beta\lambda_K=6.35$ of Sec.~\ref{sec:brane-krylov}, because the window-averaged estimator weights the fitting interval differently.

The late-time average can be followed through the running average
$\overline K(t)=\frac1t\int_0^tK\,ds$. On the soliton, it settles within
a few thermal times to a finite value, from $21.4$ at $\beta=L_\theta$
to the single-mode value $0.5$ at low temperature. On the brane, the
directly computed range ends at $t\simeq1.1\beta$, where
$\overline K=198$. Within the numerically resolved interval, the
running average increases,
which demonstrates sustained growth over the
computed time range but does not establish
the existence or divergence of the
infinite-time average. Across $\beta=L_\theta$, the brane running average at $t\simeq1.1\beta$ already exceeds the converged soliton late-time average, by an order of magnitude.

\begin{figure}[t]\centering
\includegraphics[width=0.85\linewidth]{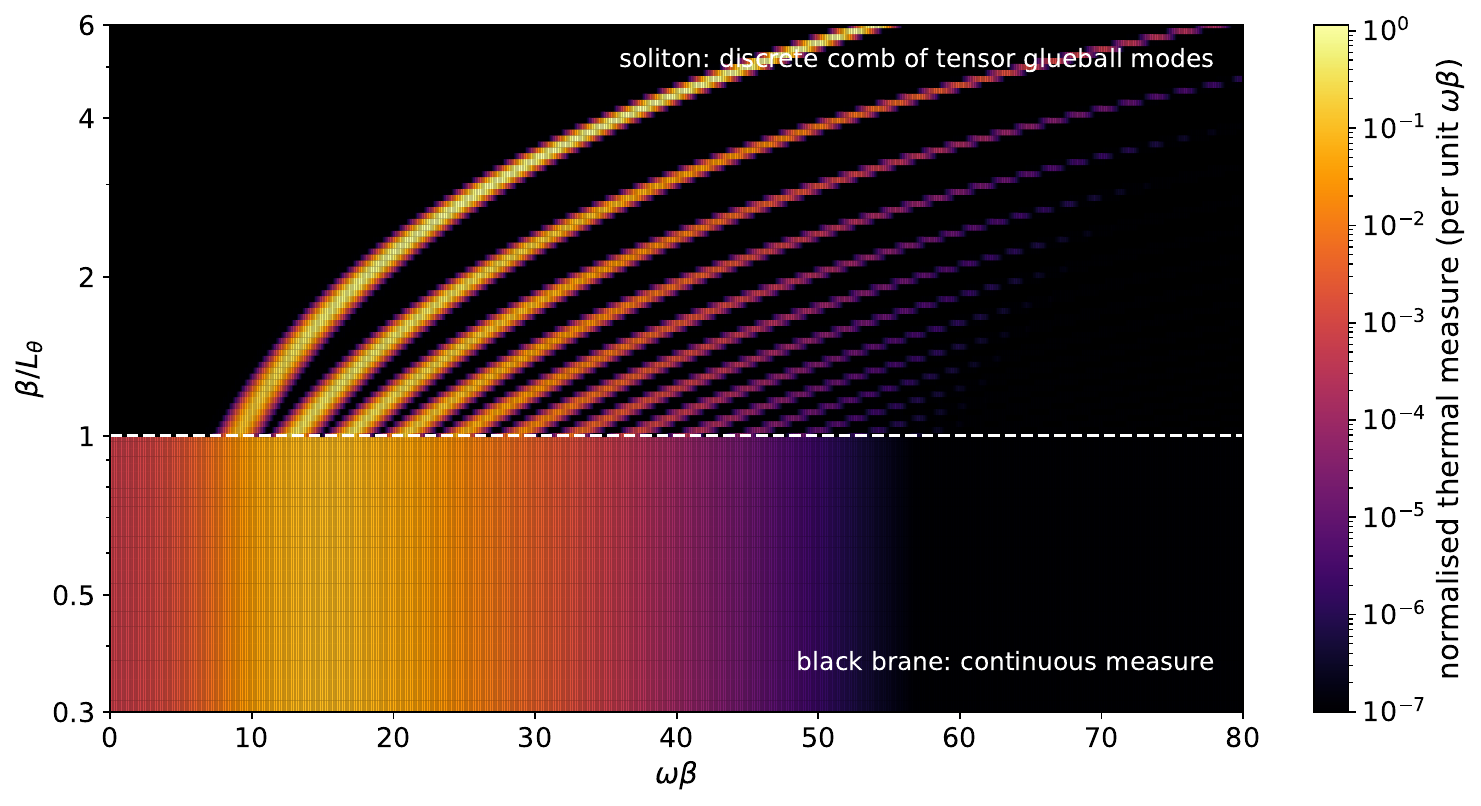}
\caption{The normalised thermal spectral measure of the dominant saddle in the $(\omega\beta,\beta/L_\theta)$ plane ($a=-0.004$). For $\beta<L_\theta$ every row is the same continuous brane measure $\rho(\omega)/\sinh(\beta\omega/2)$, by the scale symmetry. For $\beta>L_\theta$ the rows are the soliton comb of tensor glueball modes, with weights \eqref{eq:thermal-mode-weight}; each delta function is broadened to a Gaussian of width $0.35$ in $\omega\beta$ for visibility, preserving its weight. As $\beta$ grows, the lines move apart, since their spacing is $\beta\delta\omega$, and the weight concentrates on the lowest mode.}
\label{fig:measuremap}
\end{figure}

The origin of all these differences is the thermal spectral measure
itself, which we display in Fig.~\ref{fig:measuremap}. Note that,
unlike the complexity, this measure involves no truncation of the
Krylov chain, and its rows are computed directly on both sides. Below
$\beta=L_\theta$, the measure is a single continuum, identical for
every $\beta$ in units of the temperature, whose exponential tail
produces the linear growth of the Lanczos coefficients. Above
$\beta=L_\theta$, it is a comb whose lines separate as $\beta$
increases, since their spacing in units of the temperature is
$\beta\delta\omega$. At the crossing, several lines carry appreciable
weight, which is why the confined complexity is largest there. Deep in
the confined phase, only the lowest mode survives, and $K(t)$ reduces
to the single-mode form given in \eqref{eq:single-mode-K}.

\subsection{Dependence on the hair}
\label{sec:hair}

The location of the exchange, the jump of the exponent and the
large-order behaviour on the brane side are independent of
$a$. What depends on the hair is the size of the signal on the
soliton side. Section~\ref{sec:confined} identifies the
relevant data: the thermal distribution over tensor modes at
the crossing, controlled by $\beta\delta\omega$ at
$\beta=L_\theta$ together with the low-lying residues. Since
$\beta=L_\theta$ there, the relevant number is the asymptotic
spacing \eqref{eq:WKB-spacing} in units of the circle,
$\delta\omega L_\theta$. It increases monotonically as the geometry becomes balder and 
approaches the bald value $7.53$. A larger spacing
implies fewer appreciably populated modes at the crossing, a
more concentrated measure, and hence a smaller confined
complexity.

\begin{figure}[t]\centering
\includegraphics[width=\linewidth]{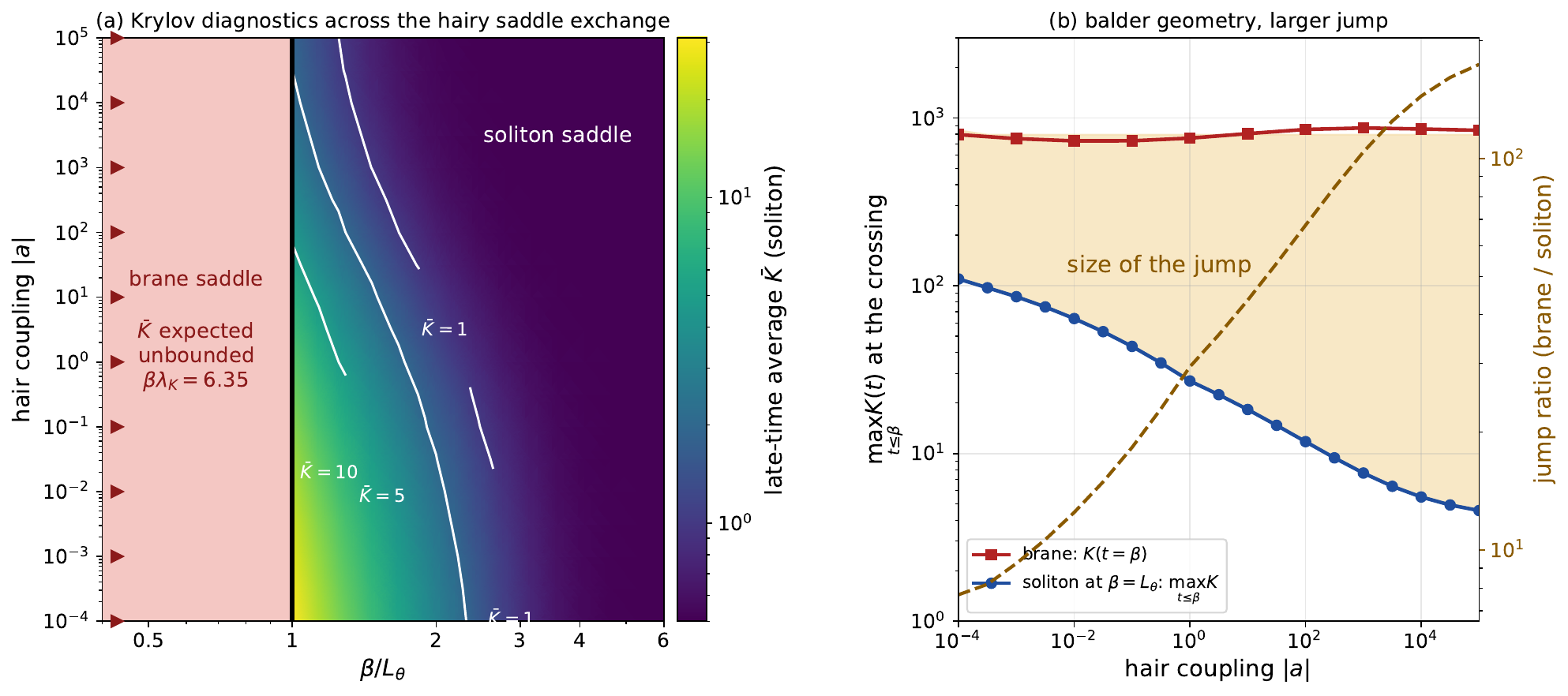}
\caption{Krylov diagnostics of $T_{x_2x_3}$ across the hairy saddle exchange. The line $\beta=L_\theta$ is the free-energy crossing of the hairy pair, and the plotted quantities come from finite-time, finite-depth calculations. (a) Soliton side:
late-time average $\overline K$ over the resolved window (19 theories $\times$ 15
temperatures, certified to $0.3\%$), with contours. Brane side (shaded): $\overline K$ expected to be unbounded, computed in the theories
marked by triangles. (b) Size of the jump at $\beta=L_\theta$
against the hair coupling, and the ratio of the two sides
(right axis).}
\label{fig:phasemap}
\end{figure}

The complete picture is collected in
Fig.~\ref{fig:phasemap}. The figure
displays the saddle-resolved dynamical diagnostic. The line $\beta=L_\theta$ separating the
two regimes is the free-energy crossing.
The plotted quantities are obtained from finite-time, finite-depth
calculations. On the brane side, $\overline K$ is expected to be unbounded while $K(t)$ grows exponentially over the resolved interval with $\beta\lambda_K=6.35$ throughout. On the soliton side,
$\overline K$ decreases smoothly with both $\beta/L_\theta$ and
$|a|$. The ratio of the two sides at the crossing, measured by the largest
complexity reached up to $t=\beta$, grows from about $8$ to about $175$.
The jump is therefore largest as the geometry approaches the bald limit,
$|a|\to\infty$ (Sec.~\ref{sec:hairy-bald}).
\footnote{Note that the size of the jump is
defined only relative to a chosen diagnostic, such as $K(t=\beta)$,
$\max_{t\leq\beta}K$ or the late-time average. These give different
numbers, but the same monotonic trend with $|a|$. The mechanism through
the participation number is supported by this correlation across the
family.}

As anticipated in Sec.~\ref{sec:operators}, $T_{x_2x_3}$ does
not sense the exchange as a dynamical event. The
complexity distinguishes the saddles because its value differs
for the structural and spectral reasons.
At strict large $N$, the thermal correlator is
computed on the dominant saddle alone, so the spectral measure that
feeds the Lanczos construction switches abruptly at $\beta=L_\theta$,
from the continuous brane measure to the soliton comb. Neither saddle's
own Krylov data has a feature at $\beta=L_\theta$. In units of $\beta$,
the brane data are the same at every temperature, while the soliton
data vary smoothly with $\beta\delta\omega$, through the crossing and
beyond. The jump in
the Krylov data is therefore entirely a consequence of saddle
selection. 

Two qualifications are in order. First, the sharpness of the
distinction relies on taking $N\to\infty$ before
$t\to\infty$. At finite $N$, the sharp semiclassical
distinction between the saddle-resolved
spectral measures receives perturbative
and nonperturbative corrections.
A weighted combination of saddle
contributions also need not have Krylov
data equal to a weighted combination of
the individual Krylov data, because the
Lanczos construction is nonlinear in
the spectral measure. Determining the
late-time behaviour requires control
beyond the leading classical saddle
approximation. Second, as discussed in Sec.~\ref{sec:hairy-bald},
the hairy pair exchange studied here is a restricted hairy-saddle exchange. Neither point affects the saddle-resolved Krylov characterisation of the hairy saddles themselves, but both mean that it should not be identified with the equilibrium Krylov observables of the full theory.

\section{Summary and Discussions}
\label{sec:discussion}

We have investigated the Krylov dynamics of the
zero-momentum stress-tensor component $T_{x_2x_3}$
in five-dimensional Einstein--scalar theories
admitting exact hairy black-brane and AdS-soliton
solutions. 
Within the matched hairy pair, the Euclidean
black-brane and soliton free energies cross
at $\beta=L_\theta$, independently of the
hair coupling. The corresponding tensor
spectral measures nevertheless have
qualitatively different structures. On the
soliton, regularity at the smooth cap gives
a self-adjoint radial problem with isolated
real normal modes. Their asymptotic spacing
is determined by the finite optical length,
while the ultraviolet growth of their
residues follows from the dimension-four
stress-tensor correlator. On the black
brane, the infalling horizon condition
instead produces a continuous absorptive
spectral density, obtainable directly
from a conserved radial flux.

These spectral differences lead to distinct
finite-time Krylov dynamics. The soliton
measure produces structured Lanczos
coefficients and oscillatory complexity,
while the black-brane measure has the conformal
thermal ultraviolet tail and exhibits
asymptotically linear Lanczos coefficients.
Its numerically resolved Krylov complexity
grows approximately exponentially, with
an effective growth rate close to
$2\pi/\beta$. This exponent characterises
Krylov-space operator spreading and should
not be identified with an out-of-time-order
Lyapunov exponent.

We found that the dependence on scalar hair in the theory is encoded
in the tensor normal-mode frequencies,
their residues, and the black-brane
spectral response. This manifests as a deciding factor in the size of the saddle crossing, as seen by Krylov complexity.
As a caveat, momentum resolution is essential for the
comparison at the Krylov level. At zero spatial momentum,
the soliton tensor spectrum is discrete.
Momentum integration can instead generate
continuous spectral support above the
normal-mode thresholds, even in a
confining background. Further,  the Krylov truncation must be numerically controlled
on both sides, about which we have discussed extensively, in the main text and in the appendices.

Our confined-phase results are consistent with the oscillatory Krylov dynamics found in other confining settings, both holographic \cite{Fatemiabhari:2026goj} and on the lattice \cite{Jiang:2025kcc}; what the present family adds is control over the spectral resolution at the exchange. Several directions along these lines of investigation remain open. The most immediate is the true
scalar glueball channel of the hair itself, which requires the
gauge-invariant treatment of the coupled scalar--metric system
(Appendix~\ref{app:delta3}).
Other members of the AAC family, nonzero momentum and the
hydrodynamic sound channel, and finite-$N$ effects, in
particular the order of limits discussed in
Sec.~\ref{sec:hair}, would all sharpen the picture. Finally, note that as $|a|\to\infty$ the hairy pair approaches the bald pair, whose exchange is the genuinely dominant confinement--deconfinement transition. In this limit the jump in the Krylov data at the exchange is largest (Sec.~\ref{sec:hair}). It would be interesting to quantify the same dependence on the spectral resolution in other confining geometries, including top-down ones \cite{Fatemiabhari:2026goj}.

\section*{Acknowledgements}
AB was supported in part by an OPERA grant from BITS-Pilani, and further an early career research grant ANRF/ECRG/2024/002604/PMS from ANRF India. He also acknowledges financial support from the Asia Pacific Center for Theoretical Physics (APCTP) via an Associate Fellowship. AC would like to thank the Research project supported
by the program “Excellence initiative – research university” for the AGH University under the
project IDUB 501.696.7996 for providing funds to carry out substantial part of this work. SP gratefully acknowledges the support provided by DIT University, Dehradun, India. BS acknowledges financial support from the Ministry of Education (formerly MHRD), Government of India, through an institute research fellowship at the Indian Institute of Technology Kharagpur. BS would like to thank Prof. Arul Lakshminarayan and Prof. Justin R. David for fruitful discussions on earlier versions of this draft.

\appendix

\section{The scalar channel and a $\Delta=3$ spectator}
\label{app:delta3}

In Sec.~\ref{sec:operators} we stated that the fluctuation of the
background scalar cannot be treated as a decoupled probe, which
is why we work with the tensor channel. Here, we will justify this
statement, and then briefly discuss what happens for a genuinely
decoupled operator of dimension $\Delta=3$.

\subsection{Mixing with the metric and a spurious instability}
\label{app:mixing}

We start from the equations of motion \eqref{eq:eom} and linearise them
about the background by writing $g=\bar g+h$ and
$\phi=\phi_0+\delta\phi$. Writing the Einstein equations as $G_{\mu\nu}=T_{\mu\nu}$, the part of the matter stress tensor that is linear in
$\delta\phi$ reads
\begin{equation}
\delta T_{\mu\nu}\big|_{\delta\phi}
=\frac12\Big(\partial_\mu\phi_0\,\partial_\nu\delta\phi
+\partial_\nu\phi_0\,\partial_\mu\delta\phi\Big)
-\frac12\bar g_{\mu\nu}\Big[\bar g^{\rho\sigma}\partial_\rho\phi_0\,
\partial_\sigma\delta\phi+V'(\phi_0)\,\delta\phi\Big].
\label{eq:dT-app}
\end{equation}
The linearised Einstein tensor vanishes identically for unperturbed metric, $h_{\mu\nu}=0$ and every
component of \eqref{eq:dT-app} would have to vanish as well. Consider a
fluctuation $\delta\phi=e^{-i\omega t}\varphi(x)$ on the static
background. Since $\bar g_{tx}=0$ and $\partial_t\phi_0=0$, the $tx$
component, which is the momentum constraint, reduces to $\delta T_{tx}=-\frac{i}{2}\,\omega\,\phi_0'(x)\,\varphi(x)$, with $\phi_0'(x)=6/x$, and must vanish. Since $\phi_0'$ never vanishes, this forces $\varphi=0$ whenever $\omega\neq0$. Thus, for a finite frequency, the corresponding 
 propagating scalar fluctuation is
therefore inconsistent with the field equations, for every finite
value of $a$. Note that this conclusion is not an artefact of a gauge
choice. Under a diffeomorphism generated by $\xi^\mu$, the scalar
fluctuation shifts as $\delta\phi\to\delta\phi+\xi^x\phi_0'$, so that
$\delta\phi$ can be removed at the cost of generating a metric
perturbation, but no gauge removes both.

A coordinate-invariant measure of the strength of this mixing is the
norm of the background gradient. Using $g^{xx}=f/(\Omega\eta^2)$, we
find
\begin{equation}
(\partial\phi_0)^2
=g^{xx}\phi_0'^2
=\frac{36\,F(x)\,(x^5-1)^2}{25\,x^6},
\label{eq:app-dphi2}
\end{equation}
which vanishes both at the boundary and the tip, and is strictly positive
in between. In the bald limit, using $F\simeq1-s^4$ with
$s=(x-1)/(x_s-1)$ and $(x_s-1)^4\simeq288/|a|$, its maximum behaves as
\begin{equation}
\max_x(\partial\phi_0)^2
\simeq
36\,(x_s-1)^2\max_s s^2(1-s^4)
=24\sqrt{\frac{96}{|a|}} ,
\label{eq:app-dphi2-bald}
\end{equation}
so the mixing switches off only as $|a|^{-1/2}$.


Even if the mixing is ignored, the scalar fluctuation does not obey the
equation of a free field. Its mass term is $V''(\phi_0(x))$ on
the background $\phi_0=6\ln x$ and
this equals $-3$ at $x=1$ for every $a$. It further becomes large
and negative in the interior. A probe that retains this mass term while
omitting the mixing satisfies \eqref{eq:soliton-SL} with
$q=\widetilde\Omega^{5/2}\,l^2V''(\phi_0)$. For such a Sturm--Liouville
problem, the lowest eigenvalue is bounded from above by the Rayleigh
quotient of any admissible trial function,
\begin{equation}
\mu^2_{\min}
\leq
\mathcal R[\psi]
=
\frac{\int_1^{x_s}\big(p\,\psi'^2+q\,\psi^2\big)\,dx}
{\int_1^{x_s}w\,\psi^2\,dx},
\label{eq:app-rayleigh}
\end{equation}
since the boundary term $p\psi\psi'$ vanishes at both ends. For the simplest trial function $\psi=(x-1)^3$ compatible with $\Delta=3$, the quotient is then negative for $|a|\lesssim10$. Hence the probe possesses
a tachyonic mode in that range, whereas the same trial function gives a
positive quotient for a free field of mass $m^2l^2=-3$. A positive quotient is only an upper bound on the lowest eigenvalue and does not by itself establish stability. Since the two problems differ only in the mass term, the negative quotient is due to the interior profile of $V''(\phi_0)$. 

One might hope that the bald limit restores a free field, since
$\phi_0\to0$ there. This is not the case. Expanding the
$\alpha$-dependent part of the potential,
and using
$\phi_0\simeq6y$ with $y=x-1=s(x_s-1)$, we find
effective mass $l^2V''\to-3-5s^4$ along the soliton. This tells that the mixing switches off in the bald
limit, but the mass profile does not. There is consequently no limit of
the family in which the fluctuation of the background scalar reduces
to a free $m^2l^2=-3$ field.

\subsection{A decoupled $\Delta=3$ spectator}
\label{app:spectator}

A decoupled operator of dimension three can nevertheless be studied, by
adding to the theory a second scalar,
\begin{equation}
S_\chi=-\frac12\int d^5x\,\sqrt{-g}\,\Big[(\partial\chi)^2+m^2\chi^2\Big],
\qquad m^2l^2=-3,
\label{eq:app-spectator}
\end{equation}
with no coupling to $\phi$ and with vanishing background value. Since
its stress tensor is quadratic in $\chi$, the hairy geometry is
unchanged, and $\delta\chi$ is exactly decoupled at linear order. Its
dual is a $\Delta=3$ operator in standard quantisation. Note, however,
that this operator is postulated: it is not part of the original
theory.

Repeating the analysis of the main text for this field, the radial
problem \eqref{eq:soliton-SL} demands $q=-3\widetilde\Omega^{5/2}$. The
frequency enters exactly as for the tensor, so the optical length, and
hence the asymptotic spacing \eqref{eq:WKB-spacing}, is the same. The
endpoint index changes to $\nu=1$ so that the residues grow as
$\omega_n^{2\Delta-3}=\omega_n^3$. On the brane, the ultraviolet tail
becomes
\begin{equation}
\rho(\widehat\omega)
=C_1\widehat\omega^2\left[1-\frac{12}{\widehat\omega^2}+\dots\right],
\qquad C_1=\frac\pi2,
\label{eq:app-spectator-UV}
\end{equation}
while the Lanczos slope and the Krylov rate are again $\pi/\beta$ and
$2\pi/\beta$. The saddle exchange is resolved in the same way, with the
same dependence on the hair through $\beta\delta\omega$. The size of
the jump differs from that of the tensor channel by less than a factor
of two. As a further check, on the bald soliton the spectrum of this
field satisfies $\mu_nR=\pi(n+1)$ to $10^{-4}$, in agreement with the bald-limit
benchmark.

\section{The transverse-traceless identity}
\label{app:tt}

In this appendix we derive the decoupled equation \eqref{eq:tensor-wave}
for the tensor perturbation. We consider a general diagonal background,
\begin{equation}
ds^2=-A\,dt^2+B\,dx^2+D\,d\theta^2+C\left(dx_2^2+dx_3^2\right),
\label{eq:app-tt-background}
\end{equation}
where $A,B,C,D$ depend only on $x$; the black brane has $D=C$, and the
soliton has $D\neq C$. The perturbation is
\begin{equation}
h_{x_2x_3}=h_{x_3x_2}=C\,H(t,x),
\label{eq:app-tt-perturbation}
\end{equation}
with all other components vanishing. The perturbation is traceless, $h\equiv\bar g^{\mu\nu}h_{\mu\nu}=0$. At zero momentum, $h_{x_2x_3}$
belongs to the helicity-two representation of the $SO(2)$ rotating the
$(x_2,x_3)$ plane. Hence, the scalar fluctuation $\delta\phi$ and the metric
components of helicity zero or one cannot mix with $H$ at
linear order, and we may set $\delta\phi=0$ consistently. The other
helicity-two component is discussed at the end of this appendix. 
 
To first order, the variation of the connection is
\begin{equation}
\delta\Gamma^\lambda_{\mu\nu}
=\frac12\bar g^{\lambda\rho}\left(\partial_\mu h_{\nu\rho}
+\partial_\nu h_{\mu\rho}-\partial_\rho h_{\mu\nu}\right)
-\bar g^{\lambda\sigma}h_{\sigma\kappa}\bar\Gamma^\kappa_{\mu\nu}.
\label{eq:app-tt-dGamma}
\end{equation}
For \eqref{eq:app-tt-perturbation}, the independent nonvanishing
components are
\begin{equation}
\delta\Gamma^t_{x_2x_3}=\frac{C}{2A}\,\dot H,
\qquad
\delta\Gamma^x_{x_2x_3}=-\frac{(CH)'}{2B},
\qquad
\delta\Gamma^{x_3}_{x_2t}=\frac12\dot H,
\qquad
\delta\Gamma^{x_3}_{x_2x}=\frac12H',
\label{eq:app-tt-components}
\end{equation}
together with those obtained by $x_2\leftrightarrow x_3$ and the symmetry
of the lower indices. Note that the terms proportional to $C'H$ cancel
between the two pieces of \eqref{eq:app-tt-dGamma} in the mixed
components, but not in $\delta\Gamma^x_{x_2x_3}$.
 
The Ricci tensor varies according to the Palatini identity,
\begin{equation}
\delta R_{\mu\nu}
=\bar\nabla_\alpha\delta\Gamma^\alpha_{\mu\nu}
-\bar\nabla_\nu\delta\Gamma^\alpha_{\mu\alpha}.
\label{eq:app-tt-palatini}
\end{equation}
The contraction in the second term is
$\delta\Gamma^\alpha_{\mu\alpha}=\frac12\partial_\mu h$, which vanishes
for every $\mu$ because the perturbation is traceless. Evaluating the first term with
\eqref{eq:app-tt-components}, all terms proportional to $H'$ that do not
combine into a d'Alembertian cancel, and we find
\begin{equation}
\delta R_{x_2x_3}
=-\frac C2\,\Box H+H\,\bar R_{x_2x_2},
\qquad
\bar R_{x_2x_2}
=-\frac{1}{2\sqrt{-\bar g}}\left(\sqrt{-\bar g}\,\frac{C'}{B}\right)'
+\frac{C'^2}{2BC},
\label{eq:identity}
\end{equation}
where $\Box H=\frac{1}{\sqrt{-\bar g}}\partial_\mu\big(\sqrt{-\bar g}\,
\bar g^{\mu\nu}\partial_\nu H\big)$ is the scalar d'Alembertian and
$\sqrt{-\bar g}=\sqrt{ABD}\,C$.
 
We now impose the trace-reversed Einstein equations \eqref{eq:eom}.
The linearised
equation $\delta R_{x_2x_3}=\frac13VCH$ then gives, using
\eqref{eq:identity},
\begin{equation}
-\frac C2\,\Box H+\frac13VC\,H=\frac13VC\,H,
\qquad\text{i.e.}\qquad
\Box H=0 .
\label{eq:tensor-wave}
\end{equation}Here, we use $\bar R_{x_2x_2}=\frac13VC$ for $x$-dependent scalar and $\frac13V\,h_{x_2x_3}=\frac13VC\,H$ as the scalar gradient
terms do not contribute to the $(x_2,x_3)$ component of the source.
The potential drops out identically. The tensor amplitude obeys the
massless wave equation in both saddles, and the scalar hair enters only
through the background metric.
 
Let us comment on the scope of this result. The same derivation applies
to the other real component of the helicity-two doublet,
$h_{x_2x_2}=-h_{x_3x_3}=C\,K(t,x)$, which obeys
$\delta R_{x_2x_2}=-\frac C2\Box K+K\bar R_{x_2x_2}$ and hence
$\Box K=0$. What fails generically is the extension of this decoupling to
the scalar-type and shear-type sectors, where the scalar gradient
contributes to the source and the perturbations mix. We have verified
\eqref{eq:app-tt-components}, \eqref{eq:identity} and the corresponding
identity for $K$ symbolically, for arbitrary functions $A,B,C,D$.

\label{app:algorithms}

\tikzset{
  fc/.style={rectangle, rounded corners=2pt, draw=black, text width=6.3cm,
    align=flush center, font=\footnotesize, inner sep=3pt, minimum height=0.8cm},
  fcin/.style={fc, fill=blue!12},
  fcgeo/.style={fc, fill=orange!10},
  fcsol/.style={fc, fill=green!10},
  fcout/.style={fc, fill=yellow!18},
  fcarr/.style={-{Stealth[length=1.8mm]}, thick}
}

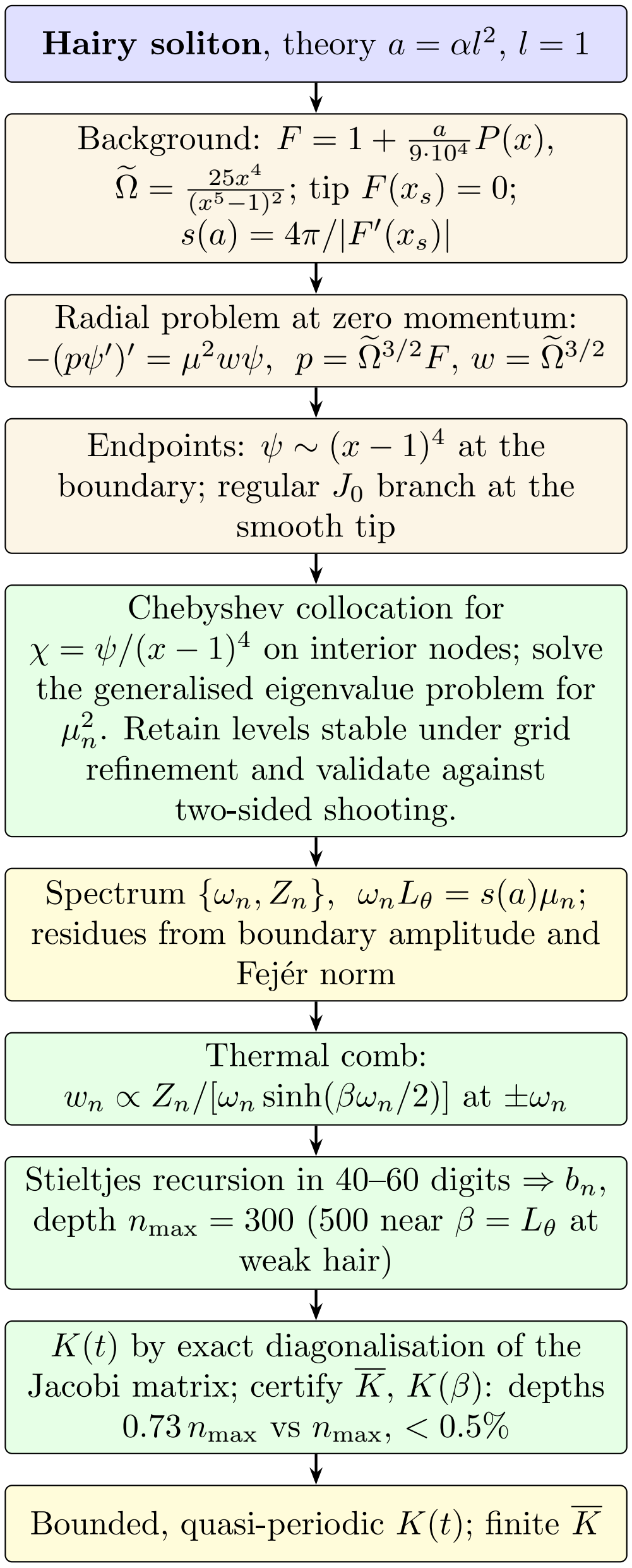
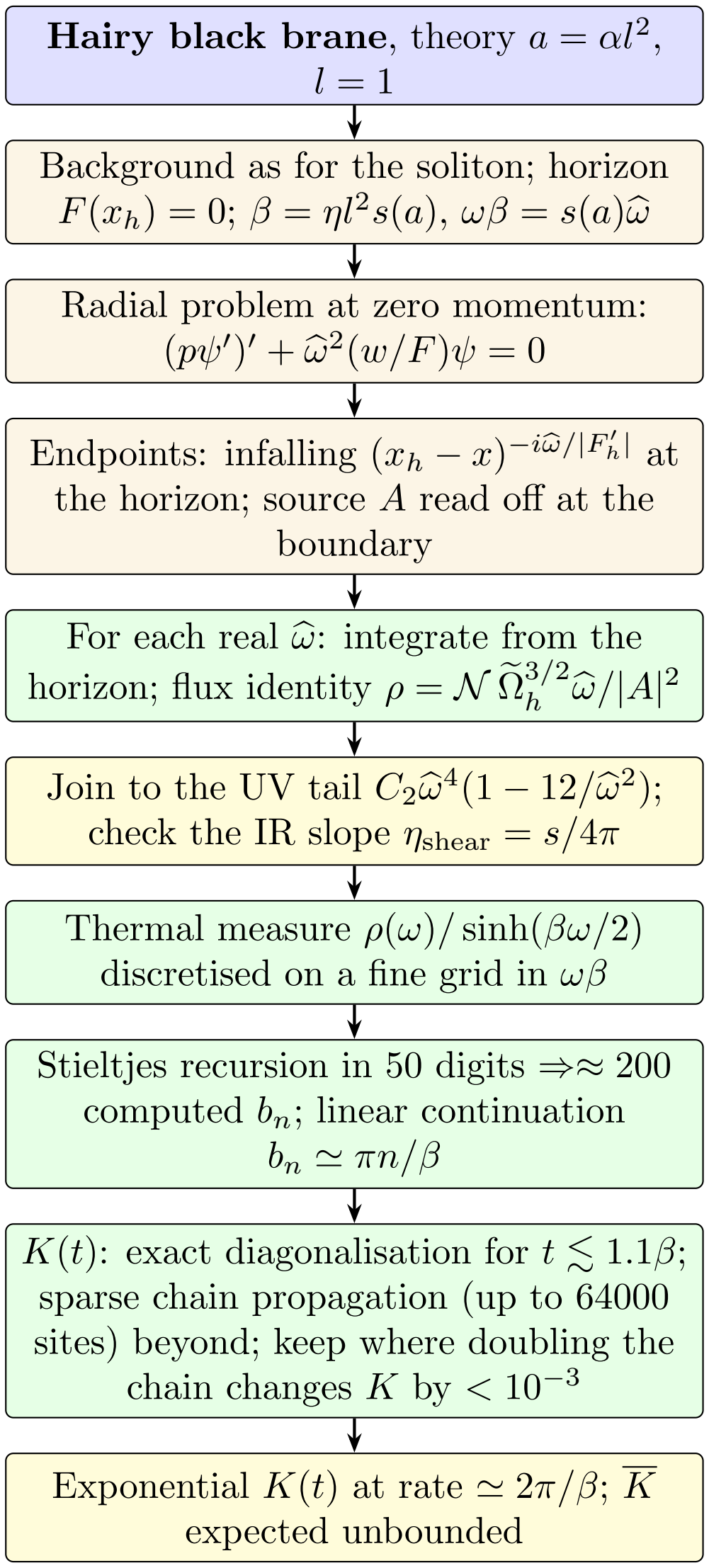
\begin{figure}[htbp]
\centering
\begin{minipage}[t]{0.49\textwidth}\centering
\begin{tikzpicture}[node distance=0.32cm, baseline=(current bounding box.north)]
\node (s1) [fcin] {\textbf{Hairy soliton}, theory $a=\alpha l^2$, $l=1$};
\node (s2) [fcgeo, below=of s1] {Background: $F=1+\frac{a}{9\cdot10^4}P(x)$,
  $\widetilde\Omega=\frac{25x^4}{(x^5-1)^2}$; tip $F(x_s)=0$; $s(a)=4\pi/|F'(x_s)|$};
\node (s3) [fcgeo, below=of s2] {Radial problem at zero momentum:
  $-(p\psi')'=\mu^2w\psi$, \ $p=\widetilde\Omega^{3/2}F$, $w=\widetilde\Omega^{3/2}$};
\node (s4) [fcgeo, below=of s3] {Endpoints: $\psi\sim(x-1)^4$ at the boundary;
  regular $J_0$ branch at the smooth tip};
\node (s5) [fcsol, below=of s4] {Chebyshev collocation for $\chi=\psi/(x-1)^4$
on interior nodes; solve the generalised eigenvalue
problem for $\mu_n^2$. Retain levels stable under
grid refinement and validate against two-sided shooting.};
\node (s6) [fcout, below=of s5] {Spectrum $\{\omega_n,Z_n\}$, \ $\omega_nL_\theta=s(a)\mu_n$;
  residues from boundary amplitude and Fej\'er norm};
\node (s7) [fcsol, below=of s6] {Thermal comb:
  $w_n\propto Z_n/[\omega_n\sinh(\beta\omega_n/2)]$ at $\pm\omega_n$};
\node (s8) [fcsol, below=of s7] {Stieltjes recursion in 40--60 digits
  $\Rightarrow b_n$, depth $n_{\max}=300$ (500 near $\beta=L_\theta$ at weak hair)};
\node (s9) [fcsol, below=of s8] {$K(t)$ by exact diagonalisation of the Jacobi matrix;
  certify $\overline K$, $K(\beta)$: depths $0.73\,n_{\max}$ vs $n_{\max}$, $<0.5\%$};
\node (s10) [fcout, below=of s9] {Bounded, quasi-periodic $K(t)$; finite $\overline K$};
\foreach \i/\j in {s1/s2,s2/s3,s3/s4,s4/s5,s5/s6,s6/s7,s7/s8,s8/s9,s9/s10} \draw[fcarr] (\i) -- (\j);
\end{tikzpicture}
\subcaption{Hairy soliton (confined saddle).}
\end{minipage}\hfill
\begin{minipage}[t]{0.49\textwidth}\centering
\begin{tikzpicture}[node distance=0.32cm, baseline=(current bounding box.north)]
\node (b1) [fcin] {\textbf{Hairy black brane}, theory $a=\alpha l^2$, $l=1$};
\node (b2) [fcgeo, below=of b1] {Background as for the soliton; horizon $F(x_h)=0$;
  $\beta=\eta l^2s(a)$, $\omega\beta=s(a)\widehat\omega$};
\node (b3) [fcgeo, below=of b2] {Radial problem at zero momentum:
  $(p\psi')'+\widehat\omega^2(w/F)\psi=0$};
\node (b4) [fcgeo, below=of b3] {Endpoints: infalling $(x_h-x)^{-i\widehat\omega/|F'_h|}$ at the horizon;
  source $A$ read off at the boundary};
\node (b5) [fcsol, below=of b4] {For each real $\widehat\omega$: integrate from the horizon;
  flux identity $\rho=\mathcal N\,\widetilde\Omega_h^{3/2}\widehat\omega/|A|^2$};
\node (b6) [fcout, below=of b5] {Join to the UV tail $C_2\widehat\omega^4(1-12/\widehat\omega^2)$;
  check the IR slope $\eta_{\mathrm{shear}}=s/4\pi$};
\node (b7) [fcsol, below=of b6] {Thermal measure $\rho(\omega)/\sinh(\beta\omega/2)$
  discretised on a fine grid in $\omega\beta$};
\node (b8) [fcsol, below=of b7] {Stieltjes recursion in 50 digits $\Rightarrow\approx200$ computed $b_n$;
  linear continuation $b_n\simeq\pi n/\beta$};
\node (b9) [fcsol, below=of b8] {$K(t)$: exact diagonalisation for $t\lesssim1.1\beta$; sparse chain
  propagation (up to $64000$ sites) beyond; keep where doubling the chain changes $K$ by $<10^{-3}$};
\node (b10) [fcout, below=of b9] {Exponential $K(t)$ at rate $\simeq2\pi/\beta$; $\overline K$ expected unbounded};
\foreach \i/\j in {b1/b2,b2/b3,b3/b4,b4/b5,b5/b6,b6/b7,b7/b8,b8/b9,b9/b10} \draw[fcarr] (\i) -- (\j);
\end{tikzpicture}
\subcaption{Hairy black brane (deconfined saddle).}
\end{minipage}
\caption{Computational pipelines for the Krylov complexity of $T_{x_2x_3}$ on the two saddles. The two share the background and the Lanczos and Krylov stages, but differ in the spectral problem.}
\label{fig:flowchart}
\end{figure}

\section{Algorithms, Numerical methods and convergence}
\label{app:numerics}

Let us describe in some detail the numerical procedures behind the
results of the main text, together with the tests we have used to
establish their reliability. Every Krylov quantity quoted in this work
depends on three distinct truncations: the resolution of the radial
spectral problem on the soliton, the representation of the spectral
function on the black brane, and the depth of the Lanczos recursion.
We discuss these in turn, starting with the soliton spectrum.

\subsection{Spectral collocation for the soliton and spectral residues}
\label{app:collocation}

Recall that the normal modes solve the Sturm--Liouville problem. With the field redefinition
\eqref{eq:tensor-regularised-field}, $\psi=(x-1)^\Delta\chi$ with
$\Delta=4$, and writing $y=x-1$, the radial equation becomes
\begin{equation}
\chi''
+\left(\frac{2\Delta}{y}+\frac{p'}{p}\right)\chi'
+\left(\frac{\Delta(\Delta-1)}{y^2}+\frac{\Delta}{y}\frac{p'}{p}\right)\chi
+\frac{\mu^2}{F}\chi=0,
\label{eq:app-chi-eq}
\end{equation}
where
\begin{equation}
\frac{p'}{p}
=
\frac32\left(\frac4x-\frac{10x^4}{x^5-1}\right)
+\frac{F'}{F}.
\label{eq:app-pprime}
\end{equation}
Note that the coefficients of \eqref{eq:app-chi-eq} are singular at
both endpoints: $p'/p$ behaves as $-3/y$ near the boundary, and $F$
vanishes linearly at the tip. We therefore multiply the equation by
$F\,y$, which renders every coefficient finite on the closed interval,
and obtain
\begin{equation}
-\Big[F\,y\,\chi''+F\Big(2\Delta+y\frac{p'}{p}\Big)\chi'
+F\Big(\frac{\Delta(\Delta-1)}{y}+\Delta\frac{p'}{p}\Big)\chi\Big]
=\mu^2\,y\,\chi .
\label{eq:app-chi-multiplied}
\end{equation}
The combination $\Delta(\Delta-1)/y+\Delta\,p'/p$ is itself finite at
$y=0$, since the leading singularities cancel for the normalisable
exponent. \eqref{eq:app-chi-multiplied} is a generalised
eigenvalue problem, with a positive weight $y$ on the right-hand side.

We discretise it on the Chebyshev nodes of the first kind,
\begin{equation}
t_k=\cos\frac{(2k+1)\pi}{2N},
\qquad k=0,\dots,N-1,
\qquad
x_k=1+\frac{x_s-1}{2}(t_k+1),
\label{eq:app-nodes}
\end{equation}
which lie strictly inside the interval. This is a deliberate choice:
the coefficients of \eqref{eq:app-chi-multiplied} are never evaluated
at $x=1$ or $x=x_s$, where they degenerate. Derivatives are represented
by the barycentric differentiation matrices of
\cite{BerrutTrefethen,Boyd,Trefethen}. With barycentric weights
\begin{equation}
v_k=(-1)^k\sin\frac{(2k+1)\pi}{2N},
\label{eq:app-bary-weights}
\end{equation}
the first-derivative matrix on $[-1,1]$ has off-diagonal entries
\begin{equation}
D_{jk}=\frac{v_k/v_j}{t_j-t_k},
\qquad j\neq k,
\qquad
D_{jj}=-\sum_{k\neq j}D_{jk},
\label{eq:app-D1}
\end{equation}
and the second-derivative matrix is
\begin{equation}
D^{(2)}_{jk}=2D_{jk}\left(D_{jj}-\frac{1}{t_j-t_k}\right),
\qquad j\neq k,
\qquad
D^{(2)}_{jj}=-\sum_{k\neq j}D^{(2)}_{jk}.
\label{eq:app-D2}
\end{equation}
The diagonal entries are fixed by requiring that constants are
differentiated exactly, which improves the numerical stability of
both matrices. On the physical interval the matrices are rescaled by
$2/(x_s-1)$ and $4/(x_s-1)^2$.

Inserting these matrices into \eqref{eq:app-chi-multiplied} gives the
matrix pencil
\begin{equation}
\mathsf A\,\boldsymbol\chi=\mu^2\,\mathsf B\,\boldsymbol\chi,
\qquad
\mathsf B=\mathrm{diag}(y_k),
\label{eq:app-pencil}
\end{equation}
which we solve with a standard QZ algorithm. Let us comment on the
boundary conditions, since none are imposed as separate rows of
$\mathsf A$. The discretised operator acts on polynomial interpolants
of $\chi$. Such interpolants represent the regular branches at both ends with
spectral accuracy. The singular  nonnormalisable branches which diverges as $y^{-4}$ in $\chi$, and the logarithmic branch
at the tip cannot be represented exactly by polynomials. However, this alone
does not exclude them rigorously~\cite{Boyd}. The physical endpoint
realisation is therefore selected by requiring convergence, under
refinement of the grid, to solutions satisfying the regular Frobenius
conditions \eqref{eq:tensor-numerical-boundary} and
\eqref{eq:tensor-numerical-tip}, which we check a posteriori. It is
supported independently by the two-sided shooting described below,
which imposes these conditions explicitly.

Not every eigenvalue of \eqref{eq:app-pencil} is physical. A
discretisation with $N$ nodes resolves only the lower part of the
spectrum, and the remaining eigenvalues are artefacts of the
truncation, some of them complex or negative. We retain only real,
positive eigenvalues that are stable
under refinement. Concretely, we solve the problem with $N$ and
$1.4N$ nodes, and keep the levels whose eigenvalues agree to better
than $10^{-8}$. For $N=420$ this certifies about $220$ levels, roughly
half the number of nodes, as expected for a spectral discretisation of
an oscillatory problem.

\begin{figure}[t]
\centering
\begin{tikzpicture}[font=\footnotesize, >={Stealth[length=1.8mm]}]
\begin{scope}
\node[font=\small\bfseries] at (3.2,3.35) {(a) Spectral collocation};
\draw[thick] (0,0) -- (6.4,0);
\draw[very thick,blue!60!black] (0,-0.22) -- (0,0.22);
\fill[blue!60!black] (6.4,0) circle (2.2pt);
\node[below] at (0,-0.25) {$x=1$};
\node[below] at (6.4,-0.25) {$x_s$};
\foreach \k in {0,...,11} {
  \pgfmathsetmacro{\t}{cos((2*\k+1)*180/24)}
  \pgfmathsetmacro{\xx}{3.2*(1-\t)}
  \fill[red!70!black] (\xx,0) circle (1.6pt);
}
\draw[blue!70!black, thick, domain=0.02:6.38, samples=80, smooth]
  plot (\x, {0.9+0.55*sin(deg(1.35*\x))*exp(-0.05*\x)});
\node[blue!70!black, align=center] at (3.2,1.95) {one global polynomial for $\chi$\\[-1pt] on all nodes at once};
\node[align=center, red!70!black] at (3.2,-1.05) {first-kind nodes: interior only,\\[-1pt] clustered towards both ends};
\node[draw, rounded corners=2pt, fill=green!10, align=center, inner sep=4pt] at (3.2,-2.2)
  {$\mathsf A\,\boldsymbol\chi=\mu^2\,\mathsf B\,\boldsymbol\chi$: all levels from one\\ generalised eigenproblem};
\node[align=center] at (3.2,-3.45)
  {singular branches ($y^{-4}$, $\log$) not imposed as rows:\\ regular solutions selected by convergence,\\ checked by shooting};
\end{scope}
\begin{scope}[xshift=7.6cm]
\node[font=\small\bfseries] at (3.2,3.35) {(b) Two-sided shooting};
\draw[thick] (0,0) -- (6.4,0);
\draw[very thick,blue!60!black] (0,-0.22) -- (0,0.22);
\fill[blue!60!black] (6.4,0) circle (2.2pt);
\node[below] at (0,-0.25) {$x=1$};
\node[below] at (6.4,-0.25) {$x_s$};
\draw[dashed, gray] (3.6,-0.3) -- (3.6,2.5); \node[gray] at (3.6,2.7) {$x_m$};
\draw[->, thick, orange!80!black, domain=0.05:3.6, samples=60, smooth]
  plot (\x, {0.9+0.5*sin(deg(1.4*\x-0.3))});
\draw[->, thick, teal!70!black, domain=6.35:3.6, samples=60, smooth]
  plot (\x, {1.05+0.45*sin(deg(1.2*\x+0.4))});
\node[orange!80!black, align=center] at (1.3,2.0) {from boundary:\\[-1pt] $\psi\sim(x-1)^4$};
\node[teal!70!black, align=center] at (5.2,2.0) {from tip:\\[-1pt] regular $J_0$ data};
\node[align=center] at (3.2,-1.05) {endpoint conditions imposed explicitly;\\[-1pt] adaptive ODE integration};
\begin{scope}[shift={(0.4,-2.75)}]
\draw[->] (0,0) -- (5.4,0) node[right] {$\mu$};
\draw[->] (0,-0.55) -- (0,0.65) node[above] {$W(\mu)$};
\draw[thick, purple!70!black, domain=0.1:5.2, samples=80, smooth] plot (\x, {0.45*sin(deg(2.1*\x))});
\foreach \m in {1.496,2.992,4.488} \fill[purple!70!black] (\m,0) circle (1.6pt);
\node[align=center] at (3.3,-0.95) {levels: zeros of the Wronskian,\\[-1pt] one at a time};
\end{scope}
\end{scope}
\end{tikzpicture}
\caption{The two methods used to compute the soliton spectrum. (a) Collocation represents the regularised field $\chi=\psi/(x-1)^4$ by a single global interpolant on first-kind Chebyshev nodes, which avoid the degenerate endpoints, and obtains all levels at once from one generalised eigenvalue problem. The physical endpoint behaviour is selected by requiring convergence to solutions satisfying the regular Frobenius conditions. (b) Two-sided shooting integrates the boundary solution and the regular tip solution towards an interior matching point $x_m$, and identifies each level as a zero of their Wronskian $W(\mu)$; here the endpoint conditions are imposed explicitly. The two methods agree to $1.5\times10^{-11}$ for the lowest levels at $a=-0.004$.}
\label{fig:colloc-vs-shooting}
\end{figure}
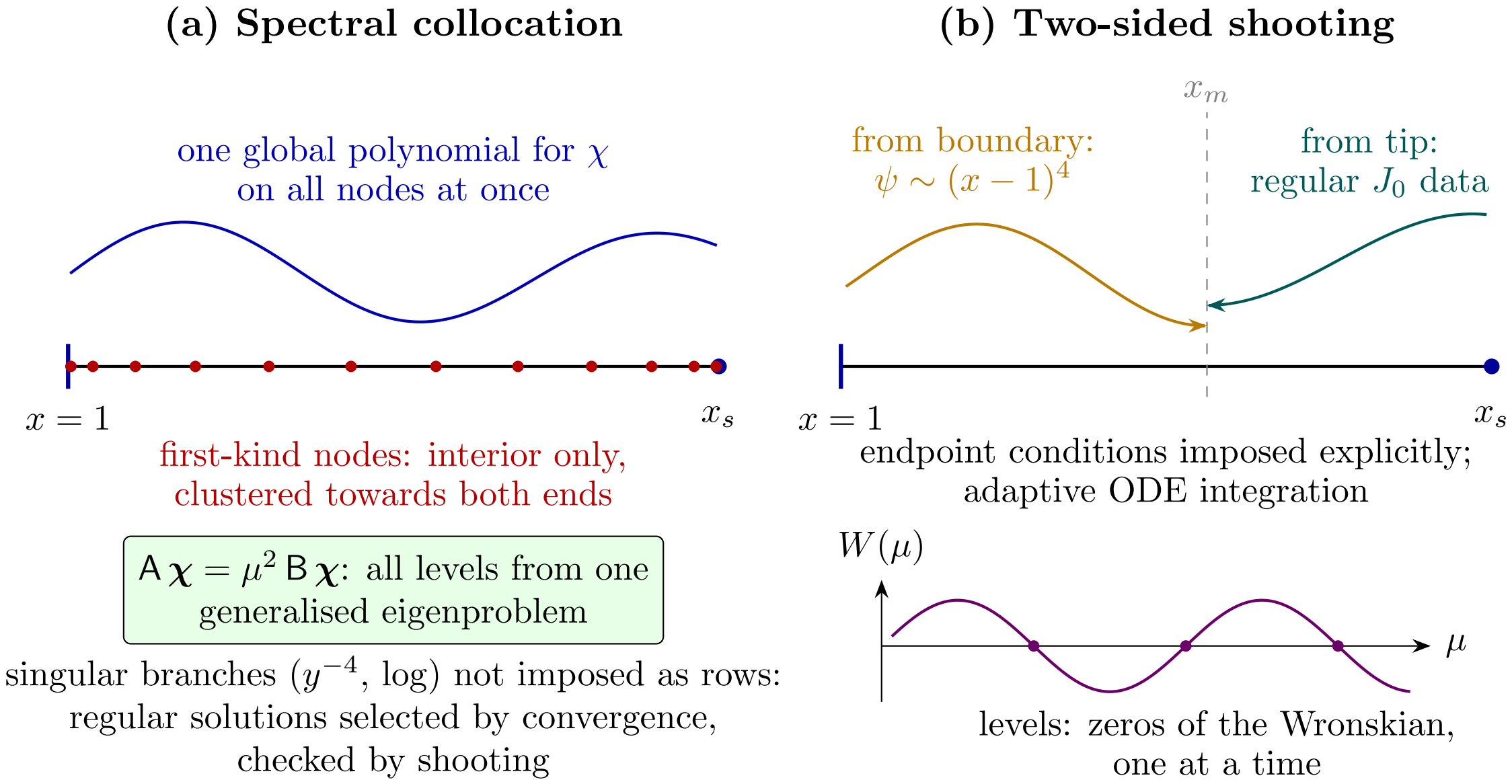

As an independent check of the collocation, we integrate the radial
equation both from the boundary with the normalisable
falloff and from the tip with the regular Frobenius data. We then locate the zeros of the
Wronskian of the two solutions at an interior matching point. Unlike
the collocation, this procedure imposes the endpoint conditions
explicitly. For $a=-0.004$, the lowest five eigenvalues obtained in
this way agree with the collocation values to $1.5\times10^{-11}$. The two procedures are compared schematically in Fig.~\ref{fig:colloc-vs-shooting}. The first is global and treats the endpoints implicitly, through the function space, while the second is local and imposes them explicitly, so that their agreement tests the treatment of both singular endpoints.

 In addition to the eigenvalues, the residues require the boundary
amplitude and the norm of each eigenfunction. Since the first-kind
nodes exclude the endpoint, the boundary amplitude
$\chi_n(x=1)$  is
obtained by barycentric interpolation to $t=-1$,
\begin{equation}
\chi_n(t=-1)
=
\frac{\sum_kv_k\,\chi_n(t_k)/(-1-t_k)}{\sum_kv_k/(-1-t_k)} .
\label{eq:app-bary-interp}
\end{equation}
The Sturm--Liouville norm \eqref{eq:numerical-mode-norm} is evaluated
with Fej\'er's first quadrature rule on the same nodes,
\begin{equation}
\mathcal I_n
\simeq
\frac{x_s-1}{2}
\sum_k\varpi_k\,w(x_k)\,y_k^{2\Delta}\,\chi_n(t_k)^2,
\qquad
\varpi_k=\frac2N\left[1-2\sum_{j=1}^{\lfloor N/2\rfloor}
\frac{\cos(2j\theta_k)}{4j^2-1}\right],
\label{eq:app-fejer}
\end{equation}
with $\theta_k=(2k+1)\pi/(2N)$. The residues then follow as
$Z_n\propto|A_n|^2/\mathcal I_n$, in the convention of
\eqref{eq:confined-rho}. Note that both the interpolation and the
quadrature inherit the spectral accuracy of the eigenfunctions, so the
residues converge at the same rate as the eigenvalues.


On the brane there is no eigenvalue problem. For each frequency, we
initialise the infalling solution $10^{-6}$--$10^{-7}$ away from the
horizon, using its leading behaviour \eqref{eq:brane-infalling}, and
integrate it to $x-1\simeq2\times10^{-5}$ with relative tolerance
$10^{-10}$. The source coefficient $A(\widehat\omega)$ is extracted at
this small but finite distance, with the next order of the boundary
expansion removed, and the spectral density follows from
\eqref{eq:flux}. The resulting function is computed directly up to
$\widehat\omega\simeq40$--$80$ and joined to the ultraviolet
expansion \eqref{eq:rhoUV}, whose subleading coefficients are fitted
to the numerical data. Both analytic limits of Sec.~\ref{sec:IR-UV} are
reproduced. The ratio of the infrared slope to the ultraviolet
coefficient to five digits, and the coefficient $\nu u_0=12$ of the
first ultraviolet correction to $10^{-3}$.

\subsection{Lanczos recursion and certification}
\label{app:lanczos-cert}

The thermal weights of the soliton comb span many hundreds of orders of
magnitude, so the Stieltjes recursion is carried out in
multiple-precision arithmetic. At the crossing, where the dynamic range
is largest, the coefficients obtained with $40$ and $60$ significant
digits agree to all digits retained in double precision, and the
late-time average is unchanged ($\overline K=22.05199$ in both cases).

\begin{figure}[t]\centering
\includegraphics[width=0.95\linewidth]{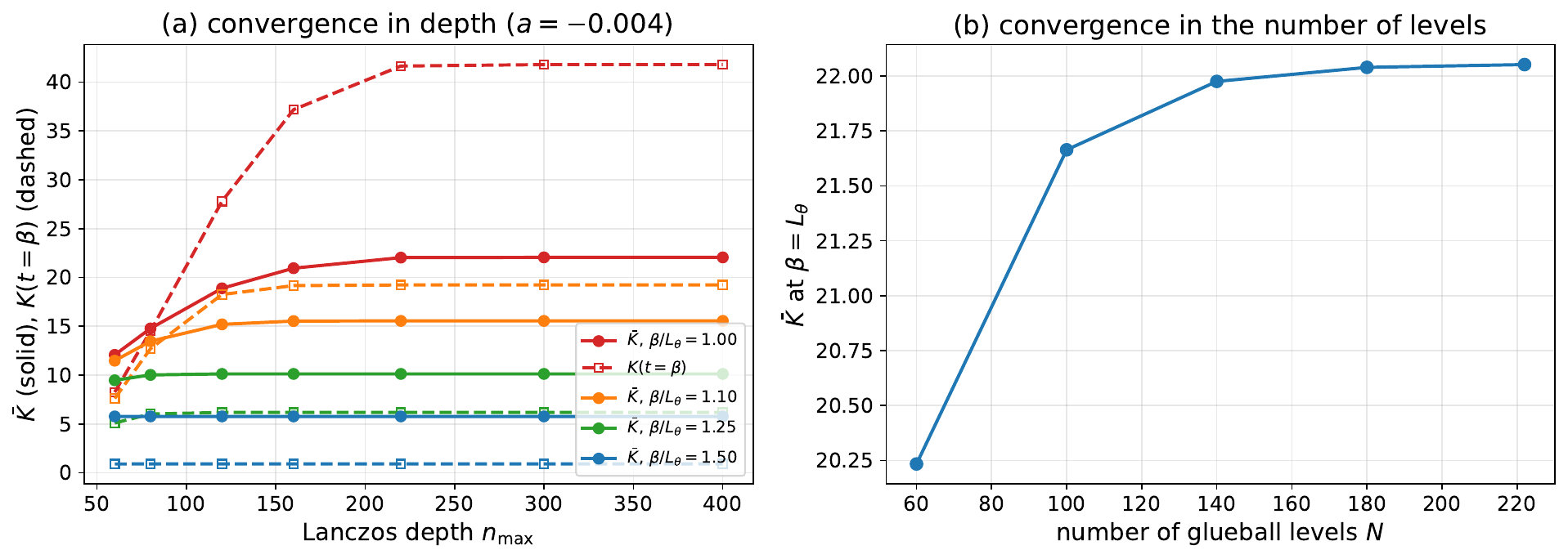}
\caption{Convergence near the crossing ($a=-0.004$). (a)
$\overline K$ (solid) and $K(t=\beta)$ (dashed) against the Lanczos
depth at four temperatures. (b) Convergence in the number of tensor
modes at $\beta=L_\theta$.}
\label{fig:conv}
\end{figure}

The decisive truncation is the Lanczos depth $n_{\max}$, and the
crossing $\beta=L_\theta$ is the most demanding point. Note that here
the comb is only marginally resolved on the thermal scale,
$\beta\delta\omega\approx4$. The coefficients are then only weakly
staggered at moderate $n$, and the Krylov amplitude propagates far
along the chain before the discreteness of the spectrum reverses it.
The late-time average therefore depends on coefficients deep in the
chain. We regard a value as certified if both $\overline K$ and
$K(t=\beta)$ change by less than $0.5\%$ between the depths
$0.73\,n_{\max}$ and $n_{\max}$. Production runs use $n_{\max}=300$
with $222$ levels. For the theories with the weakest hair, at
$\beta=L_\theta$, this criterion requires $280$ levels and
$n_{\max}=500$. Across the grid of Fig.~\ref{fig:phasemap},
the largest residual is $0.30\%$. Table~\ref{tab:certified} lists the
certified values for $a=-0.004$, and Fig.~\ref{fig:conv} illustrates
the approach to convergence near the crossing. This criterion controls
the truncation of the recursion; it does not by itself bound the
complexity at times longer than those displayed.

\begin{table}[h]\centering\small
\begin{tabular}{ccccc}
\toprule
$\beta/L_\theta$ & $\overline K$ & $K(t=\beta)$ & $\mathcal S$ & residual\\
\midrule
1.00 & 22.05 & 41.80 & 0.037 & 0.05\%\\
1.10 & 15.55 & 19.23 & 0.054 & $<0.01\%$\\
1.25 & 10.12 & 6.17 & 0.090 & $<0.01\%$\\
1.50 & 5.77 & 0.90 & 0.168 & $<0.01\%$\\
2.00 & 2.45 & 2.68 & 0.360 & $<0.01\%$\\
3.00 & 0.79 & 0.99 & 0.700 & $<0.01\%$\\
5.00 & 0.51 & 0.70 & 0.712 & $<0.01\%$\\
\bottomrule
\end{tabular}
\caption{Certified soliton values of $T_{x_2x_3}$ at $a=-0.004$
($222$ levels, $n_{\max}=300$). The residual is the larger of the
relative changes of $\overline K$ and $K(t=\beta)$ between depths
$0.73\,n_{\max}$ and $n_{\max}$. The corresponding brane values, which
hold for every $\beta<L_\theta$, are $K(t=\beta)=737$ and
$\mathcal S\simeq0.009$.}
\label{tab:certified}
\end{table}

When the soliton comb is continued to $\beta<L_\theta$, its spacing is
so small on the thermal scale that the measure appears continuous at
every depth we can reach, and $K(t)$ grows until it reaches the Krylov
wall of the truncated chain. These subdominant continuations do not converge
with depth. They are not shown in the figures, and no value derived
from them is quoted.

\section{The shooting prescription}
\label{app:ain}

A different treatment of the confined spectrum was used in
\cite{Anegawa:2024wov}. There, the radial equation is integrated
from the boundary with the normalisable falloff, and the eigenvalues
are identified with the zeros of $\psi(x_s-\epsilon)$ for small
$\epsilon$. This amounts to a Dirichlet-type condition imposed just
short of the tip. In addition, the thermal weights are taken as
$e^{-\beta|\omega_n|/2}$, without the residues. Note that the
computations of \cite{Anegawa:2024wov} concern a heavy scalar on
a different background. What we examine here is the effect of these
two ingredients when they are applied to the present tensor problem,
where both can be compared with the regular spectrum and the residue-weighted measure.

\subsection{The levels and the weights}
\label{app:ain-levels}

Near the tip, the general solution of the radial equation is a
combination of the two Bessel branches of
\eqref{eq:soliton-tip-equation},
\begin{equation}
\psi\simeq c_1J_0\!\left(2\mu\sqrt{v/q_s}\right)
+c_2Y_0\!\left(2\mu\sqrt{v/q_s}\right),
\qquad v=x_s-x .
\label{eq:app-ain-tip}
\end{equation}
The regular solution has $c_2=0$. Imposing instead $\psi=0$ at
$v=\epsilon$, and using $Y_0(z)\simeq\frac2\pi\ln z$ at small
argument, gives
\begin{equation}
\frac{c_2}{c_1}
\simeq
\frac{\pi}{\ln(1/\epsilon)}
\left[1+O\!\left(\frac{1}{\ln(1/\epsilon)}\right)\right].
\label{eq:app-ain-admixture}
\end{equation}
The Dirichlet-type condition therefore admixes the logarithmic branch
with a weight that decreases only logarithmically in $\epsilon$, and
the levels inherit this behaviour. The relative error of the $n$-th
level behaves as
\begin{equation}
\frac{\omega_n^{(\epsilon)}-\omega_n}{\omega_n}
\simeq
\frac{\kappa_n}{\ln(1/\epsilon)},
\label{eq:app-ain-error}
\end{equation}
which we confirm over seven decades of $\epsilon$. At
$\epsilon=10^{-4}$, the
lowest tensor mode is $5.0\%$ too heavy. Even at $\epsilon=10^{-6}$,
the error is still $3.3\%$. The regular condition
\eqref{eq:confined-tip-regularity}, by contrast, removes the
logarithmic admixture exactly.

\begin{figure}[t]\centering
\includegraphics[width=0.92\linewidth]{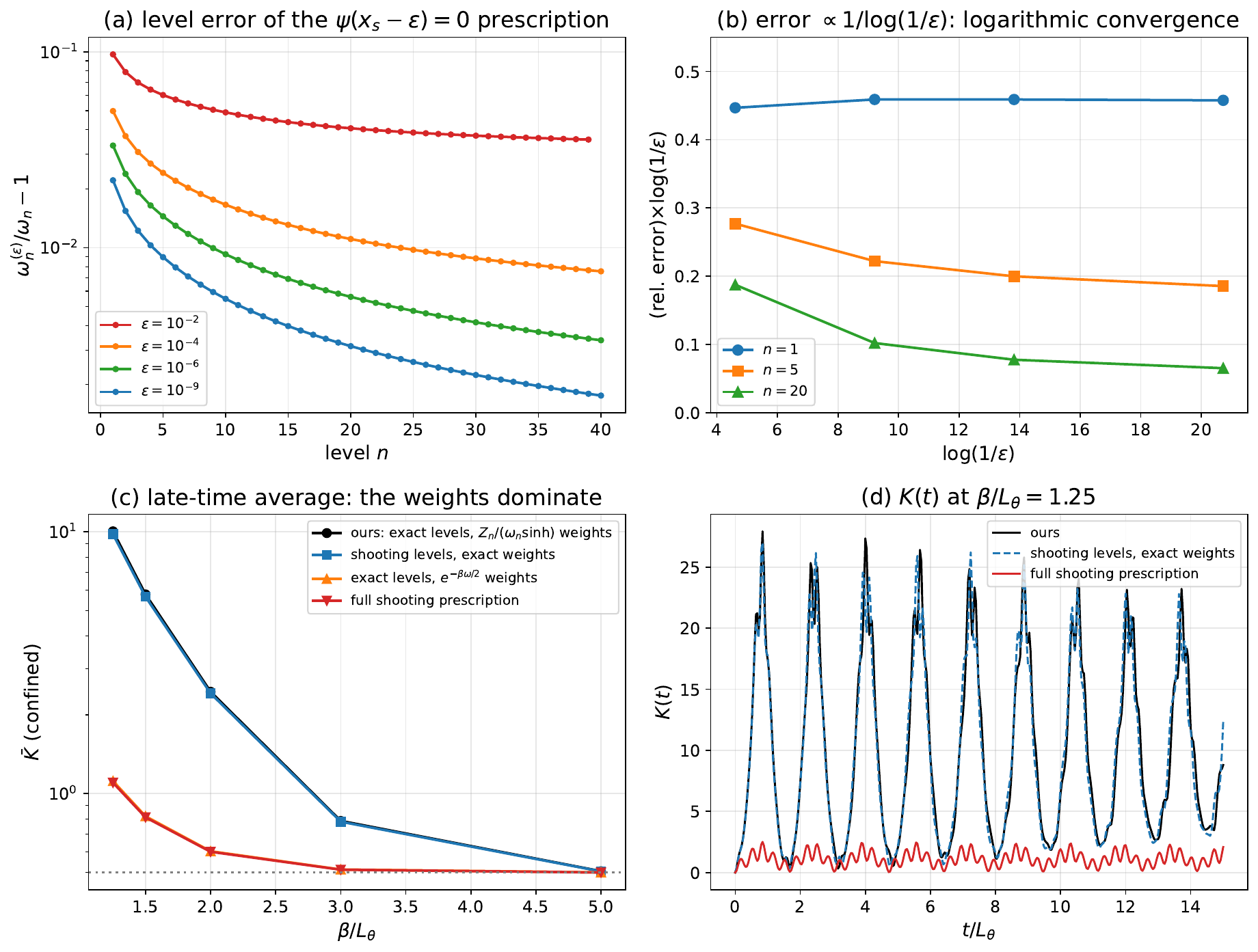}
\caption{The prescription $\psi(x_s-\epsilon)=0$ with thermal
weights $e^{-\beta\omega/2}$, compared with the regular spectrum and
the residue-weighted measure for the tensor channel ($a=-0.004$).
(a) Relative error of the levels. (b) Logarithmic convergence in
$\epsilon$. (c) Late-time average, showing that the weights dominate
the error. (d) $K(t)$ at $\beta/L_\theta=1.25$.}
\label{fig:ain}
\end{figure}

The weights have a considerably larger effect. Comparing the two
prescriptions at large $\beta\omega_n$,
\begin{equation}
w_n=\frac{Z_n}{\omega_n\sinh(\beta\omega_n/2)}
\simeq\frac{2Z_n}{\omega_n}\,e^{-\beta\omega_n/2},
\qquad
w_n^{(\epsilon)}=e^{-\beta\omega_n/2},
\label{eq:app-ain-weights}
\end{equation}
we see that the latter omits the factor $Z_n/\omega_n$. By
\eqref{eq:Z-asymptotic}, this factor grows as $\omega_n^4$, so
omitting it concentrates the measure on the lowest levels. Near the
crossing, this underestimates the confined late-time average by about
an order of magnitude, whereas the level errors alone change it by
only a few percent (Fig.~\ref{fig:ain}). Note that on the brane, the
corresponding heavy-operator approximation differs from the numerically computed
result mainly by a constant normalisation (Sec.~\ref{sec:FL}). For the
present tensor problem, therefore, the qualitative conclusion of
\cite{Anegawa:2024wov}, namely bounded complexity in the confined
saddle, is unaffected. The quantitative confined-phase values, however,
are not reproduced.

\section{The normalisation of the large-$\nu$ WKB}
\label{app:FL}

In this appendix we derive the ratio of the large-$\nu$
approximation of the spectral density to the numerical result step by step.
The derivation has three parts. We first construct the large-$\nu$ WKB
solution of the brane equation and read off its source and response
coefficients. We then compute the exact conformal result in the same
normalisation. Finally, we evaluate the tunnelling action in closed
form and compare the two.

\subsection{The WKB solution}
\label{app:FL-wkb}

We work with the brane Schr\"odinger problem
\eqref{eq:brane-Schrodinger},
with $\nu=\Delta-2$ and $\chi=\widetilde\Omega^{3/4}\psi$. The exact
solutions behave as $r^{1/2\pm\nu}$ near the boundary. A naive WKB
solution would instead behave as
$r^{1/2\pm\sqrt{\nu^2-1/4}}$, which has the wrong exponents. The
standard remedy is the Langer replacement \cite{Langer:1937qr} $\nu^2-\frac14\to\nu^2$,
in the WKB potential, which we denote $U_{\mathrm{FL}}$.
This yields WKB solutions with the exponents
$\frac12\pm\nu$ exactly as we verify below. Note that, at large $\nu$,
the difference between $\nu^2$ and $\nu^2-\frac14$ is subleading, so
the replacement does not change the order of approximation.

Let us define
\begin{equation}
Q(r)=\widehat\omega^2-U_{\mathrm{FL}}(r).
\label{eq:app-FL-Q}
\end{equation}
At zero momentum and real $\widehat\omega$, $Q<0$ near the boundary,
where the centrifugal term dominates, and $Q>0$ in the interior,
since $U_{\mathrm{FL}}\to0$ towards the horizon in the tortoise
coordinate. Eventually, for the frequencies relevant here, and exactly for the conformal potential below, there is a single turning point $r_t$, defined by
$Q(r_t)=0$, that separates a classically forbidden region $r<r_t$ from an
allowed region $r>r_t$.

In the allowed region the solution must be infalling. With the
convention $e^{-i\omega t}$, this is the wave travelling towards
larger $r$,
\begin{equation}
\chi\simeq Q^{-1/4}\exp\left(i\int_{r_t}^{r}\sqrt{Q}\,dr'-\frac{i\pi}{4}\right),
\qquad r>r_t .
\label{eq:app-FL-allowed}
\end{equation}
Since the horizon absorbs, no reflected wave is present. In the
forbidden region, the two WKB solutions are
$|Q|^{-1/4}e^{\pm S(r)}$ with
\begin{equation}
S(r)=\int_r^{r_t}\sqrt{|Q(r')|}\,dr'
=\int_r^{r_t}\sqrt{U_{\mathrm{FL}}-\widehat\omega^2}\,dr',
\label{eq:app-FL-S}
\end{equation}
which grows towards the boundary. Near the turning point, $Q$ is
linear in $r-r_t$, and both WKB forms fail. The exact local solution is
an Airy function. Matching the asymptotic forms of the Airy functions
on the two sides of $r_t$ gives the standard connection rule for a
wave transmitted out of a barrier: the purely outgoing solution
\eqref{eq:app-FL-allowed} continues into the forbidden region as
\begin{equation}
\chi\simeq|Q|^{-1/4}\Big[e^{S(r)}-\frac i2\,e^{-S(r)}\Big],
\qquad r<r_t .
\label{eq:FLconn}
\end{equation}
The growing solution $e^{S}$ carries the incoming amplitude, while the
decaying solution $e^{-S}$, with relative coefficient $-\frac i2$, is
required to produce a purely outgoing wave beyond the turning point.

\subsection{Source and response}
\label{app:FL-AB}

We now expand \eqref{eq:FLconn} near the boundary. For $r\to0$,
the action diverges logarithmically. We separate such
divergence by writing
\begin{equation}
S(r)
=\int_r^{r_t}\Big[\sqrt{U_{\mathrm{FL}}-\widehat\omega^2}-\frac{\nu}{r'}\Big]dr'
+\nu\ln\frac{r_t}{r}.
\end{equation}
The first integral converges as $r\to0$. Hence
\begin{equation}
S(r)=S_{\mathrm{reg}}(\widehat\omega)-\nu\ln r+O(r^2),
\qquad
S_{\mathrm{reg}}(\widehat\omega)
=\lim_{\epsilon\to0}\Big[\int_\epsilon^{r_t}\sqrt{U_{\mathrm{FL}}-\widehat\omega^2}\,dr
+\nu\ln\epsilon\Big],
\label{eq:app-Sreg}
\end{equation}
where $S_{\mathrm{reg}}$ is the tunnelling action with its logarithmic
divergence removed. Similarly, the prefactor becomes
$|Q|^{-1/4}=\frac{r^{1/2}}{\sqrt\nu}\big[1+O(r^2)\big]$.
Substituting into \eqref{eq:FLconn}, we find
\begin{equation}
\chi\simeq\frac{1}{\sqrt\nu}\Big[e^{S_{\mathrm{reg}}}\,r^{\frac12-\nu}
-\frac i2\,e^{-S_{\mathrm{reg}}}\,r^{\frac12+\nu}\Big],
\qquad r\to0,
\label{eq:app-FL-chi-bdy}
\end{equation}
which indeed has the exact exponents $\frac12\pm\nu$, as promised. To identify the source and response, we return to the original field.
Near the boundary $\widetilde\Omega^{3/4}\simeq r^{-3/2}$ and $r\simeq x-1$,
so that $\psi=\widetilde\Omega^{-3/4}\chi\simeq r^{3/2}\chi$, and
\begin{equation}
\psi\simeq\frac{1}{\sqrt\nu}\Big[e^{S_{\mathrm{reg}}}\,r^{2-\nu}
-\frac i2\,e^{-S_{\mathrm{reg}}}\,r^{2+\nu}\Big].
\label{eq:app-FL-psi-bdy}
\end{equation}
For the tensor, $\nu=2$, the two powers are $r^0$ and $r^4$, the source
and response branches of Sec.~\ref{sec:flux}. Reading off the
coefficients,
\begin{equation}
A=\frac{e^{S_{\mathrm{reg}}}}{\sqrt\nu},
\qquad
B=-\frac{i}{2}\,\frac{e^{-S_{\mathrm{reg}}}}{\sqrt\nu},
\qquad
\frac BA=-\frac i2\,e^{-2S_{\mathrm{reg}}}.
\label{eq:app-FL-AB}
\end{equation}

\subsection{The spectral function and its normalisation}
\label{app:FL-norm}

The retarded correlator is proportional to $B/A$. To fix the
proportionality consistently for both the WKB and the exact
solutions, note that the Wronskian of the two branches is $2\nu$,
using $p\simeq r^{-3}$. This reduces to the value $4$ used in
Sec.~\ref{sec:flux} for $\nu=2$. Inserting
\eqref{eq:app-FL-AB} in the corresponding spectral density gives
\begin{equation}
\rho_{\mathrm{FL}}(\omega)=\mathcal N\,\nu\,e^{-2S_{\mathrm{reg}}(\widehat\omega)}.
\label{eq:rhoFL}
\end{equation}

The exact conformal and infalling solution for $\chi$ is
$\chi=\sqrt r\,H^{(1)}_\nu(\widehat\omega r)$, which behaves as
$e^{i\widehat\omega r}$ at large $r$. At small argument,
\begin{equation}
H^{(1)}_\nu(z)
\simeq
-\frac{i}{\pi}\,\Gamma(\nu)\left(\frac2z\right)^{\nu}
+\frac{1}{\Gamma(\nu+1)}\left(\frac z2\right)^{\nu}+\dots,
\end{equation}
where we have kept the leading terms of the two branches. The
remaining terms are either subleading or real at real frequency, and do
not contribute to the imaginary part. The ratio of the response to the
source is therefore
\begin{equation}
\frac BA
=\frac{(\widehat\omega/2)^\nu/\Gamma(\nu+1)}
{-\frac i\pi\,\Gamma(\nu)\,(2/\widehat\omega)^\nu}
=\frac{i\pi}{\Gamma(\nu)\Gamma(\nu+1)}\left(\frac{\widehat\omega}{2}\right)^{2\nu},
\end{equation}
and 
\begin{equation}
\rho_{\mathrm{exact}}
=\mathcal N\,2\nu\,\frac{\pi}{\nu\,\Gamma(\nu)^2}\,
\frac{\widehat\omega^{2\nu}}{2^{2\nu}}
=\mathcal N\,\frac{\pi}{2^{2\nu-1}\Gamma(\nu)^2}\,\widehat\omega^{2\nu}
=\mathcal N\,C_\nu\,\widehat\omega^{2\nu},
\label{eq:app-FL-exact}
\end{equation}
which reproduces the coefficient $C_\nu$ of \eqref{eq:rhoUV}. Both
results are thus expressed in the same normalisation.

\subsection{The tunnelling action and the ratio}
\label{app:FL-ratio}

For the conformal potential $U_{\mathrm{FL}}=\nu^2/r^2$, the turning
point is $r_t=\nu/\widehat\omega$, and the integral in
\eqref{eq:app-Sreg} can be done in closed form. 
At the upper limit, $r=r_t$, the square root vanishes and the
right-hand side equals $-\nu\ln\widehat\omega$. At the lower limit,
$r=\epsilon\to0$, it equals $\nu-\nu\ln(2\nu/\epsilon)+O(\epsilon^2)$.
Hence
\begin{equation}
\int_\epsilon^{r_t}\sqrt{\frac{\nu^2}{r^2}-\widehat\omega^2}\;dr
=\nu\ln\frac{2\nu}{\widehat\omega\,\epsilon}-\nu+O(\epsilon^2),
\end{equation}
and adding $\nu\ln\epsilon$ as in \eqref{eq:app-Sreg} gives
\begin{equation}
S_{\mathrm{reg}}=\nu\left[\ln\frac{2\nu}{\widehat\omega}-1\right],
\qquad
e^{-2S_{\mathrm{reg}}}=\left(\frac{e\,\widehat\omega}{2\nu}\right)^{2\nu}.
\label{eq:app-Sreg-conformal}
\end{equation}
Inserting this into \eqref{eq:rhoFL} and dividing by
\eqref{eq:app-FL-exact}, we obtain
\begin{equation}
\frac{\rho_{\mathrm{FL}}}{\rho_{\mathrm{exact}}}
=\frac{\nu\,(e/2\nu)^{2\nu}}{\pi/\big(2^{2\nu-1}\Gamma(\nu)^2\big)}
=\frac{\nu}{2\pi}\left(\frac e\nu\right)^{2\nu}\Gamma(\nu)^2 .
\label{eq:app-stirling}
\end{equation}
Note that Stirling's formula,
$\Gamma(\nu)\simeq\sqrt{2\pi/\nu}\,(\nu/e)^{\nu}$, gives
$\Gamma(\nu)^2\simeq(2\pi/\nu)(\nu/e)^{2\nu}$, so the ratio
\eqref{eq:app-stirling} is precisely the ratio of $\Gamma(\nu)^2$ to
its Stirling approximation. It therefore tends to unity as
$\nu\to\infty$, but at finite $\nu$ it does not. For the tensor
channel, $\nu=2$ and $\Gamma(2)=1$, it equals $2(e/2)^4/(2\pi)=1.086$;
for $\nu=1$ it would be $e^2/(2\pi)=1.176$.

Finally, let us include the constant term of the potential,
$U_{\mathrm{FL}}=\nu^2/r^2+u_0$. Since
$\nu^2/r^2+u_0-\widehat\omega^2=\nu^2/r^2-k^2$ with
$k^2=\widehat\omega^2-u_0$, the computation above goes through with
$\widehat\omega$ replaced by $k$, and
\begin{equation}
\rho_{\mathrm{FL}}\propto k^{2\nu}
=\widehat\omega^{2\nu}\left[1-\frac{\nu u_0}{\widehat\omega^2}
+O(\widehat\omega^{-4})\right].
\end{equation}
The large-$\nu$ WKB therefore reproduces the first correction of
\eqref{eq:rhoUV} as well, while its normalisation is off by the
constant \eqref{eq:app-stirling}. What it does not capture are the
finite-$\nu$ corrections to the WKB approximation itself, which become
important at low frequency, where the barrier extends into the hairy
interior. For the hairy brane, the ratio of \eqref{eq:rhoFL} to the
numerically evaluated flux approaches the Stirling value at large frequency, as shown
in Fig.~\ref{fig:fl}, while at lower frequencies the discrepancy is
frequency dependent.

\bibliographystyle{JHEP}
\bibliography{main_corrected}
\end{document}